\documentclass{lmcs}
\usepackage{graphicx}
\usepackage{xspace}
\usepackage{mathrsfs}
\usepackage{needspace}
\usepackage{mathtools}
\usepackage{fancyvrb}
\usepackage{textcomp}
\usepackage{amsfonts}
\usepackage{stmaryrd}
\usepackage[subnum]{cases}
\usepackage[vlined,linesnumbered,algonl]{algorithm2e}

\makeatletter
\let\c@table\c@figure
\makeatother
\makeatletter
\@addtoreset{algocf}{subsection}
\makeatother
\SetKwComment{css}{// }{}
\usepackage{tabularx}
\usepackage{booktabs}
\usepackage{xparse}
\usepackage{tikz}
\usetikzlibrary{automata, positioning, arrows.meta, bending, shapes.misc}
\tikzstyle{automaton}=[shorten >=1pt, >={Stealth[bend,round]}, initial text=]

\usepackage{caption}
\usepackage{framed}
\usepackage{svg}

\usepackage{color,colortbl}

\definecolor{greeny}{rgb}{0.1, 0.6, 0.2}
\definecolor{blueye}{rgb}{0, 0.2, 0.5}
\definecolor{coltypes}{rgb}{0.1, 0.5, 0.5}
\definecolor{surblueye}{rgb}{0, 0.2, 0.5}
\definecolor{dark-cyan}{rgb}{0.0, 0.55, 0.55}
\definecolor{goldenrod}{rgb}{0.85, 0.65, 0.13}
\definecolor{lavender}{rgb}{0.55,0.55,0.80}
\definecolor{light-blue}{rgb}{0.68, 0.85, 0.9}
\definecolor{lemon}{rgb}{1.0, 1.0, 0.4} %
\definecolor{blush}{rgb}{0.87, 0.36, 0.51}
\definecolor{code}{rgb}{ 0,0,0}
\definecolor{dkgreen}{rgb}{0,0.6,0}
\definecolor{gray}{rgb}{0.5,0.5,0.5}
\definecolor{mauve}{rgb}{0.58,0,0.82}
\definecolor{forrest}{rgb}{0.13, 0.55, 0.13}
\definecolor{authordraft}{rgb}{0.65, 0.0, 0.55}

\usepackage{listings}
\usepackage{parcolumns}

\lstdefinestyle{myScalastyle}{
  language=scala,
  aboveskip=3mm,
  belowskip=3mm,
  numbers=none,
  showstringspaces=false,
  columns=flexible,
  basicstyle={\footnotesize\ttfamily},
  numberstyle=\tiny\color{gray},
  keywordstyle=\color{black},
  commentstyle=\color{dkgreen},
  stringstyle=\color{mauve},
  showspaces=false,
  showtabs=false,
  breaklines=true,
  breakatwhitespace=true,
  tabsize=3,
  moredelim=**[is][\color{red}]{~~}{~~}
 }

\lstdefinestyle{lisp}
{
  language=Lisp,
  morekeywords={defn,destructuring-case,dsdefn,println,satisfies,Long},
  aboveskip=3mm,
  belowskip=3mm,
  numbers=left,
  showstringspaces=false,
  columns=flexible,
  basicstyle={\small\ttfamily},
  numberstyle=\tiny\color{gray},
  keywordstyle=\color{black},
  commentstyle=\color{dkgreen},
  stringstyle=\color{mauve},
  showspaces=false,
  showtabs=false,
  frame=single,
  keepspaces=true,
  upquote=true   %
}

\usepackage{fancybox}
\newcommand*\nodecirc[1]{%
  \begin{tikzpicture}[baseline=(X.base)]
      \node[draw,circle,inner sep=1pt](X){\smaller \ensuremath{#1}};
   \end{tikzpicture}}

\usepackage{amstext} %
\usepackage{array}   %
\newcolumntype{L}{>{$}l<{$}} %

\newcommand*\cl{Common Lisp\xspace}
\newcommand*\csharp{C\#\xspace}
\newcommand\Ie{\textit{I.e.}\xspace}
\newcommand\SigmaStar{\Sigma^{*}}
\newcommand\tyuniv{\mathcal{T}}
\newcommand\tyempty{\mathcal{B}}
\newcommand\qgoal{q_{\textsc{g}}}
\newcommand\code[1]{\textcolor{code}{\texttt{#1}}\xspace}
\newcommand\eg{\textit{e.g.}\xspace}
\newcommand\eqclassvar{\kappa}
\newcommand\etal{\textit{et al.}\xspace}
\newcommand\exiting{\xi\xspace}
\newcommand\false{\textit{false}\xspace}
\newcommand\ie{\textit{i.e.}\xspace}
\newcommand\sdfa{$\sigma$DFA\xspace}
\newcommand\scdfa{$\sigma$CDFA\xspace}
\newcommand\scdfas{$\sigma$CDFAs\xspace}
\newcommand\sfa{$\sigma$FA\xspace}
\newcommand\sfas{$\sigma$FAs\xspace}
\newcommand{\floor}[1]{\lfloor #1 \rfloor}
\newcommand\singleton[1]{\floor{#1}}
\newcommand\true{\textit{true}\xspace}
\newcommand\types{\Upsilon}
\newcommand\typevar{\nu}
\newcommand\typevart{\mu}
\newcommand{\firsttypes}[1]{1^{st}(#1)}
\newcommand{\powerset}[1]{2^{#1}}
\newcommand{\transition}[3]{\ensuremath{{\nodecirc{#1} \xrightarrow{#2} \nodecirc{#3}}}}
\newcommand{\Sat}[1]{\mathit{Sat}({#1})}
\DeclareRobustCommand{\compl}[1]{{\vphantom{{\overline{#1}}^{2}}}{\overline{\,#1\,}}}
\newcommand{\deriv}[2]{\partial_{#1\,}{#2}}
\newcommand{\cons}[2]{{#1}\mathbin{::}{#2}}
\newcommand\jleft{\mathopen{}\mathclose\bgroup\left}
\newcommand\jright{\aftergroup\egroup\right}
\newcommand\jparen[1]{\jleft(#1\jright)}
\newcommand\abs[1]{\lvert{#1}\rvert}
\DeclarePairedDelimiter{\sem}{\llbracket}{\rrbracket}
\newcommand\renot[1]{{!}#1}
\newcommand\tynot[1]{\compl{#1}}
\newcommand\reand{\mathop{\&}}
\newcommand\setand{\cap}
\newcommand\tyand{\cap}
\newcommand\reor{+}
\newcommand\setor{\cup}
\newcommand\tysem[1]{\sem{#1}}
\newcommand\resem[1]{\sem{#1}}
\newcommand\N{\mathbb{N}}

\newcommand\lang[1]{\mathcal{L}\{#1\}}
\newcommand\tedhat[1]{\widehat{#1}}
\DeclareRobustCommand\rightfa[2]{\overrightarrow{#1}_{#2}}

\newcommand\weight{\mathrm{w}}
\newcommand\Astar{A^{-}}
\newcommand\Aover{A^{+}}

\newcommand\DD{\mathit{DD}}

\makeatletter
\newcommand{\lmcsassert}[2]{%
  \pgfmathparse{#1}%
  \ifdim\pgfmathresult pt=0pt
    \PackageError{lmcs-data}{The data no longer supports a claim of the paper: #2}%
      {The generated data has changed enough to contradict a sentence of the paper.\MessageBreak
       The claim: #2\MessageBreak
       The assertion which failed: #1\MessageBreak
       Read the passage next to this assertion in the LaTeX source (see the DATA-DEPENDENT CLAIM comment),
       decide what the data now shows, and reword it.}%
  \fi}
\makeatother

\newcommand\lmcsnumsamples{500}
\newcommand\lmcsminsize{2}
\newcommand\lmcsmaxsize{49}
\newcommand\lmcssizemu{23.15}
\newcommand\lmcssizesigma{13.93}
\newcommand\lmcsmintransitions{2}
\newcommand\lmcsmaxtransitions{131}
\newcommand\lmcstransitionsmu{44.50}

\newcommand\lmcspercentsubset{1.20}
\newcommand\lmcspercentnotsubset{27.60}
\newcommand\lmcspercentdontknowsubset{71.20}
\newcommand\lmcspercentdisjoint{62.60}

\newcommand\lmcspercentdontknowdisjoint{32.20}
\newcommand\lmcsnumtimeouts{81}

\newcommand{\lmcsPathSeededSizePercentGE}{82.0}%
\newcommand{\lmcsPathSeededAttempts}{611}%
\newcommand{\lmcsPathSeededPass}{500}%
\newcommand{\lmcsPathSeededIndeterminate}{0}%
\newcommand{\lmcsPathSeededDisagreement}{0}%
\newcommand{\lmcsPathSeededTimeoutOrError}{111}%
\newcommand{\lmcsPathSeededHabFalse}{0}%
\newcommand{\lmcsPathSeededHabDontKnow}{328}%
\newcommand{\lmcsTreeSplitLinearSizePercentGE}{7.5}%
\newcommand{\lmcsTreeSplitLinearAttempts}{507}%
\newcommand{\lmcsTreeSplitLinearIndeterminate}{0}%
\newcommand{\lmcsTreeSplitLinearDisagreement}{0}%
\newcommand{\lmcsTreeSplitLinearHabFalse}{144}%
\newcommand{\lmcsTreeSplitLinearHabDontKnow}{0}%
\newcommand{\lmcsTreeSplitGaussSizePercentGE}{9.8}%
\newcommand{\lmcsTreeSplitGaussAttempts}{509}%
\newcommand{\lmcsTreeSplitGaussIndeterminate}{0}%
\newcommand{\lmcsTreeSplitGaussDisagreement}{0}%
\newcommand{\lmcsTreeSplitGaussHabFalse}{157}%
\newcommand{\lmcsTreeSplitGaussHabDontKnow}{0}%
\newcommand{\lmcsTreeSplitInvGaussSizePercentGE}{8.3}%
\newcommand{\lmcsTreeSplitInvGaussAttempts}{503}%
\newcommand{\lmcsTreeSplitInvGaussIndeterminate}{0}%
\newcommand{\lmcsTreeSplitInvGaussDisagreement}{0}%
\newcommand{\lmcsTreeSplitInvGaussHabFalse}{125}%
\newcommand{\lmcsTreeSplitInvGaussHabDontKnow}{0}%
\newcommand{\lmcsFlajoletSizeMedian}{3}%
\newcommand{\lmcsFlajoletSizePercentGE}{17.1}%
\newcommand{\lmcsFlajoletAttempts}{509}%
\newcommand{\lmcsFlajoletIndeterminate}{0}%
\newcommand{\lmcsFlajoletDisagreement}{0}%
\newcommand{\lmcsFlajoletHabFalse}{165}%
\newcommand{\lmcsFlajoletHabDontKnow}{0}%
\newcommand{\lmcsRootAverseSizeNotMeasured}{27}%
\newcommand{\lmcsRootAverseSizeMean}{85.0}%
\newcommand{\lmcsRootAverseSizeMedian}{26}%
\newcommand{\lmcsRootAverseSizePercentGE}{75.7}%
\newcommand{\lmcsRootAverseAttempts}{690}%
\newcommand{\lmcsRootAverseIndeterminate}{0}%
\newcommand{\lmcsRootAverseDisagreement}{0}%
\newcommand{\lmcsRootAverseTimeoutOrError}{190}%
\newcommand{\lmcsRootAverseHabFalse}{15}%
\newcommand{\lmcsRootAverseHabDontKnow}{0}%
\newcommand{\lmcsCombSizePercentGE}{5.8}%
\newcommand{\lmcsCombAttempts}{504}%
\newcommand{\lmcsCombIndeterminate}{0}%
\newcommand{\lmcsCombDisagreement}{0}%
\newcommand{\lmcsCombHabFalse}{112}%
\newcommand{\lmcsCombHabDontKnow}{0}%
\newcommand{\lmcsOracleAttempts}{3833}%
\newcommand{\lmcsOracleCompleted}{3500}%

\newcommand{\lmcsDivN}{500}%
\newcommand{\lmcsDivShortestMedian}{6}%
\newcommand{\lmcsDivPMean}{0.33}%
\newcommand{\lmcsDivPMin}{0.02}%
\newcommand{\lmcsDivPMax}{0.64}%
\newcommand{\lmcsDivBandLowN}{99}%
\newcommand{\lmcsDivBandLowPercent}{54}%
\newcommand{\lmcsDivBandMidN}{231}%
\newcommand{\lmcsDivBandMidPercent}{25}%
\newcommand{\lmcsDivBandHighN}{170}%
\newcommand{\lmcsDivBandHighPercent}{9}%
\newcommand{\lmcsDivMergedStates}{0}%
\newcommand{\lmcsDivMergedTransitions}{266}%
\newcommand{\lmcsDivHabited}{125}%
\newcommand{\lmcsDivHabitedIndeterminate}{375}%
\newcommand{\lmcsDivInfinite}{472}%
\newcommand{\lmcsDivWithIndeterminate}{477}%
\newcommand{\lmcsDivExtractedRte}{500}%
\newcommand{\lmcsDivDistinctRte}{500}%

\newcommand{\lmcsMinGainN}{1050}%
\newcommand{\lmcsMinGainGenerators}{7}%
\newcommand{\lmcsMinGainShrunk}{0}%
\newcommand{\lmcsMinGainTimeRatio}{2.8}%

\usepackage{refcount}
\newcounter{prefcnt}
\newif\ifprefnear
\newcommand{\prefsetnear}[2]{%
  \prefneartrue
  \ifnum\numexpr\getpagerefnumber{#1}-\getpagerefnumber{#2}\relax>1 \prefnearfalse\fi
  \ifnum\numexpr\getpagerefnumber{#2}-\getpagerefnumber{#1}\relax>1 \prefnearfalse\fi}
\DeclareRobustCommand{\pref}[1]{%
  \ref{#1}\stepcounter{prefcnt}\label{prefsite:\theprefcnt}%
  \prefsetnear{#1}{prefsite:\theprefcnt}%
  \ifprefnear\else\ (p.\,\pageref{#1})\fi}
\DeclareRobustCommand{\prefc}[1]{%
  \ref{#1}\stepcounter{prefcnt}\label{prefsite:\theprefcnt}%
  \prefsetnear{#1}{prefsite:\theprefcnt}%
  \ifprefnear\else,~p.\,\pageref{#1}\fi}
\newcommand{\vacthm}{the Habitation Theorem\xspace}
\newcommand{\Vacthm}{The Habitation Theorem\xspace}
\newcommand{\vacthmref}{the Habitation Theorem (Theorem~\prefc{thm.habitation.reduction})\xspace}

\begin{document}
\bibliographystyle{alphaurl}

\title[Habitation Checks in \scdfas]{Type-Theoretic Habitation Checks in Symbolic Finite Automata under Three-Valued Subtyping}
\author{Jim Newton\lmcsorcid{0000-0002-1595-8655}}
\address{EPITA Research Laboratory (LRE), F-94270 Le Kremlin-Bic\^etre, France}
\email{jnewton@lrde.epita.fr}

\begin{abstract}
In classical automata theory, questions of language inclusion and overlap reduce to the vacuity or
habitation of an automaton's language, which are decidable.  Over symbolic automata whose
transition labels are type designators, and whose subtype predicates are semi-Boolean (answering true,
false, or \code{dont-know}), as in ordinary dynamic-language code, satisfiability may be undecided.  Nevertheless every definite
verdict remains correct, given a sound subtype procedure.  We show
which classical results survive without a decidability assumption (the correspondence with
classical automata, completion, determinization, complementation, and the XOR criterion for
equivalence), and what is lost: the ability always to compute the label classes or the minimal
automaton, and a two-valued answer to habitation and equivalence.  We
also show that the three-valued habitation question for a complete deterministic symbolic
automaton reduces to a single shortest-path search on a weighted graph (the Habitation Theorem).
The verdict is vacuous; inhabited, with a shortest determined accepting computation; or
indeterminate, with an accepting computation having the fewest indeterminate transitions.  The same search detects unreachable
clauses in pattern-dispatch macros, and differential testing of symbolic-automata libraries relies
on its verdict.  We apply two oracles, a round-trip check
and a check of each operation against its specification, to three implementations (Clojure,
Scala, Python).  The check against the specification exposes a
defect, present in one implementation, that a single-implementation round trip cannot see.  We
also introduce a spine-first generator of random automata whose labels include opaque predicates,
so that it exercises the three-valued case.
\end{abstract}

\maketitle

\section{Introduction}
\label{sec.introduction}

Symbolic finite automata extend classical finite automata to infinite (or very large)
alphabets: each transition is labeled, not with a letter, but with a description of a set of
values.  When it is decidable whether such a label designates the empty set, many core results of
the classical theory continue to hold~\cite{d39antoni2017the}.  For example, nondeterministic
automata can be determinized, and Boolean combinations of languages correspond to Boolean
combinations of automata.

However, new questions arise when the satisfiability of a label need not be decidable, as
happens when subtype predicates are semi-Boolean (true/false/\code{dont-know}).  We ask what
then becomes of the theory.  Some results are unchanged, because their proofs never ask
whether a label is empty: completion, complementation, the XOR criterion, and the existence of
an underlying classical automaton, hence of a deterministic one.  Some objects still exist, but
can no longer always be computed, such as the label classes and the minimal automaton.  And
some answers change: habitation, and hence equivalence, acquires a third verdict
(Section~\ref{sec.habitation}).  We report results of all three kinds.  Even a short proof that a
result is unchanged is informative, since it shows that the result does not depend on
decidability, and so helps to locate the boundary between the three.  Habitation asks whether a language is non-empty;
the same question, asked as whether the language is empty, is called \emph{vacuity}.

While much of this paper is theoretical, its
formulation depends on a careful adaptation of concepts from classical
automata theory to the symbolic setting. For this reason, a
significant portion of 
Section~\ref{sec.symbolic.finite.automata} is devoted to revisiting
foundational constructs in the context of symbolic finite
automata. Although these aspects are well-understood in the classical
theory, their symbolic analogs introduce subtle complexities that must
be addressed explicitly in order to make our main result both
meaningful and verifiable.

\subsection{A Motivating Example}
\label{sec.motivation}

Consider a Lisp macro that dispatches on an argument list matched
against several regular patterns over types rather than a fixed
arity: Clojure's \code{destructuring-case} and its relatives
(\code{dsdefn}, \code{rte-case}), which choose the first clause whose
pattern matches the call~\cite[\textcolor{code}{\texttt{src/rte/case.clj}}]{newton.reclojure.2025,clojure-rte.lmcs}.  For example, the function \code{classify} of
Figure~\ref{fig.classify.three} dispatches on
shape and type of its arguments.
\begin{figure}[t]
\begin{lstlisting}[style=lisp,numbers=none,upquote=false,basicstyle=\footnotesize\ttfamily,aboveskip=0pt,belowskip=0pt]
(defn classify [& args]
  (destructuring-case args
    [[a b]      {a Long, b Long}]    :two-integers
    [[a [b]]    {a Long, b String}]  :integer-then-string
    [[a & more] {a String}]          :string-first))
\end{lstlisting}
\vspace*{-2mm}
\caption{Dispatching on the shape and types of arguments.}
\label{fig.classify.three}
\end{figure}
  At macro-expansion time, before any run-time call is made, the macro must reason about the patterns given~by~its~clauses:
\begin{itemize}
\item \textbf{Validity.}  Can a clause ever match?  One containing
  contradictory types is dead code.
\item \textbf{Reachability.} Is a clause reachable, or subsumed by
  earlier clauses?
\item \textbf{Non-overlap.}  Can one call match two patterns?
  If so, dispatch is ambiguous.
\item \textbf{Equivalence.}  Does a hand-simplified pattern denote the
  same language as the original?
\end{itemize}
Each reduces to a vacuity check.  Validity is habitation of one
\scdfa\ (Definition~\prefc{def.sdfa}).
Reachability is habitation of the intersection of a pattern and the complement of the union of the preceding clauses.
Non-overlap is vacuity of an intersection.  Equivalence is vacuity
of a symmetric difference (Proposition~\prefc{prop.xor}).

When it is decidable whether a Boolean combination of types is empty,
these checks are routine in principle, although they may be costly.  They cease to be
routine as soon as such a question can be indeterminate, which can happen
for many possible reasons, some of which we describe in
Section~\ref{sec.sources.indeterminacy}.  The situation is not exotic: any dynamic language
whose types include user-supplied predicates or open class hierarchies produces it.  The subtype procedure must
simply be allowed to answer \code{dont-know} whenever it meets any such
case, and every construction that rests on
it (determinization, minimization, the difference automaton, the
vacuity check itself) inherits a third outcome.  This possibility is not merely
hypothetical: Figure~\pref{fig.strange.overlap},
in Section~\ref{sec.rand.results}, shows a pair of \scdfas ($A$ and $B$)
whose only accepting computation passes through
a transition combining \code{(satisfies positive?)} with a numeric
subtype.  The checker can neither prove that computation to be dead nor
certify it; it can
only fail to find a witness, and must report \code{dont-know} rather
than a false assurance.  Figure~\pref{fig.odd.even},
in Section~\ref{sec.habitation.problem}, shows a minimal example of the same situation.

Carrying that third outcome faithfully through the theory
(Sections~\ref{sec.symbolic.finite.automata}
and~\ref{sec.habitation}), and testing the libraries that implement
it~\cite{scala-rte.lmcs,python-rte.lmcs,clojure-rte.lmcs,newton.padl.2025}
(Section~\ref{sec.library.testing}), is the subject of this paper.  We
maintain three implementations of this theory, in
Scala~\cite{odersky2004scala,odersky.1103845.1094815} and
Clojure~\cite{hickey2008clojure}, both of which run on the JVM, and in
Python~\cite{Rossum:1995:PRM:869369}, chosen deliberately as a
non-JVM implementation.  A fourth, earlier implementation
in \cl~\cite{bib:ansi.94.cl,cl-rte} predates the semi-Boolean
extension this paper studies and implements only the classical,
two-valued regular-type-expression theory; it is not counted among
the three above, but its host language's own \code{SUBTYPEP} function
(Section~\ref{sec.habitation}) is the historical origin of the
semi-Boolean predicate idea developed here.

\subsection{Our Contribution}

The contributions of this paper are:
\begin{enumerate}
\item A systematic treatment of symbolic finite automata over semi-Boolean predicates, as found in ordinary dynamic-language code, with no decidability assumption on label satisfiability (Section~\ref{sec.symbolic.finite.automata}).
\item A reduction of the three-valued habitation question for a \scdfa to a single shortest-path search, which also returns an accepting computation: a shortest determined path whenever inhabitation can be certified (the Habitation Theorem, Section~\ref{sec.habitation}).
\item Two differential test oracles for \scdfa libraries, the weaker of which is shown to be only a smoke test, and the bugs which the stronger oracle exposes, one present in only one of the three implementations (Section~\ref{sec.library.testing}).
\item A finite-automata proof of the derivative-of-complement identity
  $\deriv{\typevar}{\renot{r}} = \renot{\deriv{\typevar}{r}}$,
  clarifying a sketch from~\cite{newton.padl.2025}
  (Section~\ref{sec.not.deriv}).
\item An explicit statement and proof of the correspondence between a \sfa\ and
  a classical finite automaton over the equivalence classes of its labels (the Correspondence
  Theorem, Theorem~\pref{prop.classical.correspondence}).  D'Antoni and Veanes state it for
  deterministic complete automata~\cite{D'Antoni:2014:MSA:2578855.2535849} and use it, for
  formulas, to reduce S-M2L-STR to M2L-STR~\cite{dantoni2017mso}; ours holds for every
  \sfa, and yields determinization of \sfas as a corollary.
\item A spine-first generator of random \scdfas, \code{path-seeded}, whose
  labels, unlike those of the RTE-first generators we compare it with, include
  opaque predicates, so that it exercises the three-valued case
  (Sections~\ref{sec.rand.sdfa}--\ref{sec.rand.comparison}).
\end{enumerate}

Why does this paper combine a shortest-path reduction with a testing
methodology, rather than presenting either alone?  Either alone would invite an obvious objection.  A theory-only account of
\vacthm would need to explain why three-valued vacuity matters in the first
place: checking whether a round trip through a symbolic
automata library preserves the language reduces to exactly this vacuity check,
on the difference automaton (Proposition~\prefc{prop.xor}).  A
testing-only account of Section~\ref{sec.library.testing}'s oracles,
conversely, would need to explain why deciding vacuity of the
difference automaton is hard or interesting in the first place: under
semi-Boolean predicates it is no longer the
decidable question with a definite answer that it is for ordinary
automata.  Making the reduction precise, with a shortest
determined computation, is what makes automated shrinking of a failing test case
tractable.  Each half motivates the other.

The theorem is not restricted to testing: the dispatch-macro
scenario of Section~\ref{sec.motivation} needs the same reduction, with no reference to testing.
We present the theorem through its testing motivation, because testing is where we discovered it, and because
testing uses its full three-way verdict and shortest determined computation, whereas dispatch-clause
reachability needs only a binary answer.

\subsection{Previous Work}
\label{sec.previous.work}

Brzozowski~\cite{brzozowski.64.jacm} introduced the derivative
in 1964.  Owens \etal~\cite{owens.2009.jfp} \emph{modernized}
the algorithm and applied it to regular pattern recognition for
sequences of characters, noting that iterating over every character of a large
alphabet such as Unicode, with over a million code points, is impractical;
their remedy is to label transitions with sets of characters.  Symbolic automata
also label transitions with sets, and so serve infinite alphabets and such
large ones alike.

The theory which we generalize is that of symbolic automata over an
\emph{effective Boolean algebra}: a domain and a set of predicates closed under
the Boolean connectives, whose satisfiability is required to be decidable, as Fisman,
Frenkel, and Zilles~\cite{fisman.frenkel.zilles.2020} formalize the setting in which Keil and
Thiemann~\cite{keil_et_al:LIPIcs.FSTTCS.2014.175} solve symbolic
\emph{containment}, of which emptiness is a special case, directly for extended
regular expressions.  In this setting, D'Antoni and Veanes~\cite{d39antoni2017the} and
Newton~\cite{newton.padl.2025} argue that a symbolic automaton, whose infinite (or very large)
alphabet is partitioned into finitely many equivalence classes, retains many
\emph{good properties} of its finite-alphabet counterpart; we make
this correspondence precise as the Correspondence Theorem (Theorem~\pref{prop.classical.correspondence}).
Such automata are closed under the Boolean operations and have decidable
equivalence~\cite{dantoni.veanes.2017.tacas}: D'Antoni and Veanes give a
difference-based decision procedure for extended symbolic finite
transducers~\cite{dantoni.veanes.2013.cav} and an alternative,
bisimulation-based one for nondeterministic symbolic finite
automata~\cite{dantoni.veanes.2017.tacas}, and they
lift classical automaton minimization to the symbolic tree-automaton
setting~\cite{dantoni.veanes.2016.lics}.  Our semi-Boolean predicates
(Section~\ref{sec.semi.boolean.predicates}) have exactly the shape of an effective Boolean algebra
except for the decidability requirement: an effective
Boolean algebra is the special case of a semi-Boolean predicate
structure in which \code{dont-know} never occurs.  Over semi-Boolean predicates the
constructions behind the Boolean operations remain available
(Section~\ref{sec.automata.constructions}), but equivalence becomes three-valued:
the XOR Criterion (Proposition~\pref{prop.xor}) reduces it to the vacuity of the difference automaton,
which the Habitation Theorem answers as vacuous (equivalent), inhabited
(inequivalent: a witness exists), or indeterminate.

A different, older kind of transition-relation incompleteness comes
from digital-logic design: an \emph{incompletely specified finite-state
machine} leaves some transitions as ``don't care,'' free for the
designer to resolve however is convenient.  Minimizing such a machine
is already NP-complete~\cite{pfleeger.1973}, and the difficulty
persists in more recent settings~\cite{loding.stachon.2023}.  The resemblance to our own
setting is only partial.  A don't-care
entry is a \emph{design freedom}: the machine's builder chooses it,
and nothing is actually unknown.  Our semi-Boolean
\code{dont-know} is \emph{epistemic}: the true satisfiability of a
predicate is fixed and well defined, but we cannot always compute it.

Grigore~\cite{DBLP:journals/corr/Grigore16}, as well as
Kennedy and Pierce~\cite{kennedy2007on},
discuss subtype decidability in Java~\cite{Gosling:2014:JLS:2636997},
Scala~\cite{odersky2004scala,odersky.1103845.1094815}, \csharp, and
.NET Intermediate Language.
Newton~\cite{newton.21.els} introduced SETS to
\emph{designate} types with set semantics in Python~\cite{Rossum:1995:PRM:869369},
Clojure~\cite{hickey2008clojure}, and Scala~\cite{odersky2004scala},
inspired by the \cl~\cite{bib:ansi.94.cl} type system (Section~\ref{sec.sets}).
Frisch~\cite{Frisch:2008:SSD:1391289.1391293} \etal discuss set-based
type semantics in non-dynamic languages (\emph{semantic subtyping}), arguing that treating
types as sets leads to cardinality contradictions in such systems.  We
avert this pitfall, because no dynamic language that we use supports
run-time membership checks of non-trivial function types: $f\!\in\!X\!\to\!Y$.  \cl~\cite[Section
  TYPEP]{bib:ansi.94.cl} explicitly forbids this runtime check, for
the same reason \code{SUBTYPEP} may decline to answer at all
(Section~\ref{sec.semi.boolean.predicates}): deciding~$f\!\in\!X\!\to\!Y$ needs exactly the subtype
reasoning \code{SUBTYPEP} is not always able to complete, so rather
than let that indeterminacy surface as a silent answer, \code{TYPEP} is required to signal an error.

On the pattern-recognition side, Newton~\cite{newton.18.phd} used deterministic finite automata
(DFA) and RTEs to recognize heterogeneous \cl~\cite{bib:ansi.94.cl}
sequences based on type patterns; Newton and
Verna~\cite{newton.18.meta} addressed certain meta programming aspects
of RTEs; and Newton~\cite{newton.padl.2025} generalized RTEs to a wider
range of programming languages.  Newton's earlier work on types represented as binary decision
diagrams~\cite{newton.18.phd,newton.17.els} met the same three-way verdict in habitation checks, without settling it.
Clojure Spec~\cite{specguide,hickey2008clojure},
Malli~\cite{metosin}, and \code{seqexp}~\cite{grande.sexp}
support forms of type pattern recognition.  Spec's regular-expression
operators are implemented with derivatives~\cite{owens.2009.jfp}, but its
\code{s/\&} operator applies an arbitrary predicate to the conformed value of a
match, so Spec patterns can be non-regular (for example, $a^nb^n$).
As far as we can tell, \code{seqexp} does not use a
finite automata approach.

\section{Symbolic Finite Automata}
\label{sec.symbolic.finite.automata}

In this section we develop the theoretical and practical construction
of symbolic finite automata (\sfa).  The automaton-theoretic
machinery (determinization, complementation, the correspondence to
classical automata) follows familiar patterns from classical finite
automata theory, adapted to the fact that transition labels are
set-valued rather than single symbols; a reader already fluent in that
theory can skim Sections~\ref{sec.sfa.basics} and~\ref{sec.automata.constructions}
for the shape of the definitions
without much loss.  What has no classical-automata-theory
counterpart, however, is the type layer underneath the labels:
Sections~\ref{sec.what.is.a.type}, \ref{sec.sets},
\ref{sec.semi.boolean.predicates},
\ref{sec.sources.indeterminacy}, and~\ref{sec.predicate.recognition}
present the type system (SETS) from which transition labels are drawn, and establish that basic questions
about it (Is this type inhabited? Is one type a subtype of another?) need not be decidable.  This indeterminacy, not the
automaton structure itself, is the source of the paper's central
technical difficulty, so we encourage even a reader expert in
classical automata theory to read those subsections closely.
The remaining subsections build an automaton from a rational type expression:
Section~\ref{sec.rat.type.expr} defines the expressions, Section~\ref{sec.brzozowski.construction}
gives the Brzozowski derivative construction that turns one into a \scdfa, and
Section~\ref{sec.not.deriv} proves the two derivative rules, for complement and intersection,
that are not routine.
The table of notation before the references lists the symbols used in the paper.

\subsection{What is a Type?}
\label{sec.what.is.a.type}

\begin{defi}[complemented type space, type designator, type]\label{def.complemented.type.space}
  Let $\Sigma$ be a possibly infinite set of
  distinguishable\footnote{Section~\ref{sec.predicate.recognition} discusses what
  distinguishable means for the values of a host language.}
  values.
  A \emph{type} is a subset of $\Sigma$.  Let $\types$ be a recursively
  defined set of \emph{type designators}: each $\typevar\in\types$
  designates the type $\sem{\typevar}\subseteq\Sigma$.
  $\jparen{\Sigma,\types}$ is called a \emph{complemented type space}
  if:
  \begin{enumerate}
  \item \textbf{Terminal}: There are type designators $\tyuniv,\tyempty \in \types$,
    with $\sem{\tyuniv} = \Sigma$ and $\sem{\tyempty} = \emptyset$.
  \item \textbf{Complement}: $\typevar \in \types \implies \exists\, \compl{\typevar}\in\types$ with
    $\sem{\compl{\typevar}} = \compl{\sem{\typevar}}
    \subseteq \Sigma$.
  \item \textbf{Intersection}:
    $\typevar,\typevart \in \types \implies \exists (\typevar\cap\typevart)\in\types$ with
    $\sem{\typevar\cap\typevart} = \tysem{\typevar}\cap\tysem{\typevart} \subseteq \Sigma$.
    Hence every finite intersection of designators is a designator, the intersection of none being $\tyuniv$.
  \item \textbf{Union}:
    $\typevar,\typevart \in \types \implies \exists (\typevar\cup\typevart)\in\types$ with
    $\sem{\typevar\cup\typevart} = \tysem{\typevar}\cup\tysem{\typevart} \subseteq \Sigma$.
  \end{enumerate}
\end{defi}

We avoid conflating the universal type with its designator by using distinct
notation,~$\Sigma$ and~$\tyuniv$, and analogously~$\emptyset$ and~$\tyempty$ for
the empty type and its designator.  The distinction matters, as designators other than
$\tyuniv$ and $\tyempty$ can also designate the universal and the empty type: for
every $\typevar\in\types$, $\sem{\typevar\cup\compl{\typevar}}=\Sigma$ and
$\sem{\typevar\cap\compl{\typevar}}=\emptyset$ (see
Definition~\ref{def.unsat.trans} for the empty case).

To avoid possible confusion, we elaborate on what we mean by \emph{type} and
\emph{type designator}.  Many host programming languages have a notion of type and
a syntax for designating a type, and the notion and the notation may differ from
ours.  Here a type designator is an ordinary datum of the host language
(\code{integer} in \cl, \code{Long} in Clojure, \code{int} in Python,
and \code{classOf[Int]} in Scala), and the type it designates is a set of host
values, as Section~\ref{sec.sets} makes precise; the definition never consults the
host's static type checker.

The definition above is agnostic to how $\types$ is actually
represented when being implemented in a chosen programming language, and our own three differ:
each uses whatever representation is idiomatic for building a tree of expressions in its host language, not a single shared design.
In Clojure, a type designator is a plain, homoiconic s-expression.  It is
a class or symbol (\code{Long}), a keyword for one of the two terminal types
(\code{:sigma}, \code{:empty-set}), or a tagged list (\code{(and A
B)}, \code{(satisfies f)}, \code{(member a b c)}).  Every
operation (\code{typep}, \code{canonicalize-type}, \code{subtype?},
\code{inhabited?}) is a multimethod dispatching on the list's head
symbol; there is no dedicated data type at all.  This design is more than a
common Lisp idiom: it is closely modeled on
\cl's built-in \emph{type specifiers}~\cite[Section~4.2.3]{bib:ansi.94.cl}.
Atomic type specifiers are symbols, and compound ones are lists whose head
names the specifier, drawn from a fixed vocabulary including \code{and},
\code{eql}, \code{member}, \code{not}, \code{or}, and \code{satisfies}.  The
\code{genus} library dispatches on the same names.  In \cl\ the type
specifiers are part of the language specification; ours reproduce the
convention in the library's own data.  In
Scala, by
contrast, a type designator is an object tree: an abstract
class \code{SimpleTypeD} at the root, with case classes at the leaves
(\code{SAtomic}, \code{SAnd}, \code{SOr}, \code{SNot}, \code{SMember},
\code{SEql}, \code{SSatisfies}, \code{STop}, \code{SEmpty}) dispatched
through ordinary virtual methods.
Python's implementation is a direct, self-acknowledged structural port
of the Scala one, down to the same class names, using the Python object system.

That three implementations disagree about how to represent a type
designator at all, yet compute identical subtype, inhabitation, and
canonicalization results throughout, is itself evidence for the
host-language-agnosticism this paper claims (Section~\ref{sec.sets}): the
algebra, not any particular representation, is what travels.

The s-expression representation, however, comes with a cost an
algebraic data type does not share: it is difficult to confirm that a
given value is actually a well-formed type designator, whether
supplied directly by a user as already invalid, or constructed,
incorrectly, by a buggy simplification rule.  In Scala,
\code{SAnd(1, 2)} triggers a compile error, since \code{SAnd}'s constructor
requires \code{SimpleTypeD} arguments; in Clojure, \code{(and 1 2)} is,
structurally, just as valid a piece of data as \code{(and integer
string)}.  Nothing about the representation itself distinguishes a
well-formed designator from arbitrary data shaped like one.  Our
Clojure implementation answers this with a separate \code{valid-type?}
multimethod, invoked both at the public type constructors and at the
entry to canonicalization, that recursively checks exactly this well-formedness, and
it is enough to catch \code{(and 1 2)}.  But \code{valid-type?}'s own
documentation is explicit that it checks only \emph{syntactic}
correctness: no validity check, of a syntax tree or of an algebraic
data type alike, can catch a simplification rule that produces a
syntactically well-formed designator which simply designates the wrong
type.  That residual gap is a real reason for the
differential-testing methodology of Section~\ref{sec.library.testing},
independent of any argument for it given there: a validator is
necessary but not sufficient, and testing against independent oracles
is what the gap actually needs.

The compensating advantage is homoiconicity: what you see is what you
get.  A type designator can be printed, read back, pattern-matched,
and transformed with the host language's own ordinary
data-manipulation tools.  No separate parser or pretty-printer needs to be
kept in sync with the representation.  The predicate-inlining
heuristic of Section~\ref{sec.predicate.recognition} is itself an example: it inspects a
predicate's own source and constructs the inlined designator directly as
data, with no dedicated API.

\begin{defi}[partition]
 A \emph{partition} of a set $S$ is a set of non-empty, mutually disjoint subsets of $S$ whose union is~$S$.
\end{defi}

\begin{defi}[disjoint symbolic decomposition]\label{def.dsd}
  Let $\jparen{\Sigma,\types}$ be a complemented type space.
  If ${S=\{\typevart_1, \typevart_2, \ldots, \typevart_m\}\subseteq\types}$,
  then the set $\Delta=\{\typevar_1, \typevar_2, \ldots, \typevar_n\}\subseteq\types$ is called a
  \emph{disjoint symbolic decomposition} of $S$ if
  \begin{enumerate}
  \item $1\leq i \leq n$, $1\leq j \leq m \implies \jparen{\sem{\typevar_i}\subseteq \sem{\typevart_j}} \vee \jparen{\sem{\typevar_i}\subseteq \compl{\sem{\typevart_j}}}$.
  \item $\left\{\sem{\typevar_1},\sem{\typevar_2}, \ldots \sem{\typevar_n}\right\}\setminus\{\emptyset\}$ is a partition of $\Sigma$.
  \end{enumerate}
\end{defi}

\begin{exa}\label{exa.dsd}
  In Clojure, let $S=\{\code{Long},\code{Number}\}$.  Every \code{Long} is a \code{Number},
  so $\sem{\code{Long}}\cup\sem{\code{Number}}$ is only the numbers, not all of $\Sigma$.
  The set
  \begin{align*}
    \Delta=\{&\code{Long},\ \code{(and Number (not Long))},\\
             &\code{(and Long (not Number))},\ \code{(not Number)}\}
  \end{align*}
  is a disjoint symbolic decomposition of $S$.  Its four designators designate the longs, the numbers which are not longs, the empty set, and everything which is not a number.  The four sets are mutually disjoint and their union is $\Sigma$, even though the union of $S$ is not.  Each lies inside or outside each of \code{Long} and \code{Number}.  The third is empty, so it is not a member of the partition.
\end{exa}

\begin{defi}[default decomposition]\label{def.default.decomposition}
  Let $\jparen{\Sigma,\types}$ be a complemented type space.
  Given distinct $\typevar, \typevar_1, \typevar_2, \ldots, \typevar_n \in\types$, the \emph{default decomposition} $\DD:\powerset{\types}\!\to\!\powerset{\types}$
  (here $\powerset{X}$ is the power set of $X$; we write $\DD(\typevar_1,\ldots,\typevar_n)$ for $\DD(\{\typevar_1,\ldots,\typevar_n\})$) is defined as
  \begin{align}
    \DD(\typevar) &= \left\{\typevar, \compl{\typevar}\right\}\label{eq.2.364}\\
    \DD\jparen{\typevar_1, \typevar_2, \ldots, \typevar_n} &= \smashoperator{\bigcup_{\typevart \in \DD\jparen{\typevar_2, \ldots, \typevar_n}}} \left\{\typevar_1\cap\typevart, \compl{\typevar_1}\cap\typevart\right\}&&(n\geq 2)\label{dd.vararg}
  \end{align}
\end{defi}

The default decomposition of $n$ designators contains $2^n$ distinct designators, four for two designators, $\typevar$ and $\typevart$.  However, depending on the relation of the corresponding sets,~$\sem{\typevar}$ and~$\sem{\typevart}$, some of the sets which the designators designate may be empty or may coincide, so fewer than $2^n$ different sets are designated; for example, if $\sem{\typevar}=\sem{\typevart}$, $\sem{\typevar}\subseteq\sem{\typevart}$, or $\sem{\typevar}\subseteq\compl{\sem{\typevart}}$.

\begin{exa}[Example~\ref{exa.dsd}, continued]
  For $S=\{\code{Long},\code{Number}\}$, the default decomposition
  $\DD(\code{Long},\code{Number})$ consists of the four unreduced
  intersections
  \begin{align*}
    &\code{(and Long Number)},\ \code{(and (not Long) Number)},\\
    &\code{(and Long (not Number))},\ \code{(and (not Long) (not Number))}.
  \end{align*}
  They designate the same four sets as the designators of $\Delta$ in
  Example~\ref{exa.dsd}; $\Delta$ is a simplified form of $\DD$.  The designator \code{(and Long (not Number))} designates no value, because $\sem{\code{Long}}\subseteq\sem{\code{Number}}$; the other three designate the longs, the numbers which are not longs, and the non-numbers.
\end{exa}

\subsection{\sfa\ and \scdfa}
\label{sec.sfa.basics}

Recall that a classical finite automaton~\cite{Hopcroft:2006:IAT:1196416} over a finite alphabet $\Pi$ is a
tuple $\jparen{Q,\Pi,q_0,F,T'}$ with a finite non-empty set $Q$ of states, $q_0\in Q$, $F\subseteq Q$, and
$T'\subseteq Q\times\Pi\times Q$.  It is
\emph{deterministic} if, for each state and each letter, at most one transition leaves the state on that letter,
and \emph{complete} if at least one does.

\begin{defi}[symbolic finite automaton, \sfa]\label{def.sfa}

  A \emph{symbolic finite automaton}, \sfa, is a tuple:
  ${A = \jparen{\Sigma, \types, Q, q_0, F, T}}$
  where:
  \begin{enumerate}
  \item $\jparen{\Sigma,\types}$ is a complemented type space.
  \item $Q$ is a non-empty, finite set of so-called \emph{states}.
  \item $q_0\in Q$ is the so-called \emph{initial} state.
  \item $F \subseteq Q$ is the set of so-called \emph{accepting} states.
  \item $T\subseteq Q\times \types \times Q$ is a finite set of so-called \emph{transitions}.
  \end{enumerate}

 A transition, $(q,\typevar,r)\in T$, is also denoted
  \transition{q}{\typevar}{r}.  We refer to $q\in Q$ as the \emph{origin}
  of the transition, $r\in Q$ as the \emph{target}, and $\typevar\in \types$ as the
  \emph{label}.
\end{defi}

A \sfa\ is \emph{symbolic} because its transitions are labeled with type designators, finite expressions
which designate possibly infinite sets of values, instead of with individual values.

Often, in the literature, a nondeterministic finite automaton is defined as having a
\emph{set} of initial states. We have no need for this generalization,
as the main purpose of Definition~\pref{def.sfa} is to later define
\scdfa in Definition~\pref{def.sdfa}.

\begin{figure}
  \begin{tabular}{cc}
  \raisebox{-4mm}{\begin{tikzpicture}[automaton, auto, thick]
  \node[state,initial,rounded rectangle] (a0) {$q_0$};
  \node[state,rounded rectangle] (a1) [right=10mm of a0] {$q_1$};
  \node[state,accepting,rounded rectangle] (a2) [right=10mm of a1] {$q_2$};
  \node[state,rounded rectangle,draw=none] (sink) [below=10mm of a1] {};
  \path[->] (a0) edge[bend left=25] node {$\typevar_1$} (a1);
  \path[->] (a1) edge[loop, swap] node {$\typevar_2$} (a1);
  \path[->] (a1) edge[bend left=25] node {$\typevar_3$} (a2);
\end{tikzpicture}} &  \begin{tikzpicture}[automaton, auto, thick]
  \node[state,initial,rounded rectangle] (a0) {$q_0$};
  \node[state,rounded rectangle] (a1) [right=10mm of a0] {$q_1$};
  \node[state,accepting,rounded rectangle] (a2) [right=10mm of a1] {$q_2$};
  \node[state,rounded rectangle] (sink) [below=6mm of a1] {$\bot$};
  \path[->] (a0) edge[bend left=25] node {$\typevar_1$} (a1);
  \path[->] (a1) edge[loop, swap] node {$\typevar_2$} (a1);
  \path[->] (a1) edge[bend left=25] node {$\typevar_3$} (a2);

  \path[->] (sink) edge[loop right] node {$\tyuniv$} (sink);
  \path[->] (a0) edge[swap] node {$\typevar_4$} (sink);
  \path[->] (a1) edge node {$\typevar_5$} (sink);
  \path[->] (a2) edge node {$\tyuniv$} (sink);
\end{tikzpicture}
  \end{tabular}
\vspace*{-6mm}
  \caption{Symbolic Finite Automata \sfa: (left) incomplete, (right) complete assuming
    $\typevar_4 = \compl{\typevar_1}$, and $\typevar_5 = \compl{(\typevar_2 \cup \typevar_3)}$.
    The additional state, $\bot$, called the sink state, is explained in Proposition~\pref{def.sink}.}
  \label{fig.incomplete.fa}
\end{figure}

\begin{defi}[un/satisfiable transition]\label{def.unsat.trans}
  A label $\typevar\in\types$ is called
  \emph{unsatisfiable} if $\sem{\typevar}\!=\!\emptyset$, and \emph{satisfiable} otherwise.  A transition
  $\transition{q}{\typevar}{r}$ is \emph{satisfiable} exactly when its label $\typevar$ is.
\end{defi}

Note that it is possible that $\sem{\typevar}=\emptyset\subseteq\Sigma$
without $\typevar=\tyempty\in\types$; \eg, the designator $\typevar \cap
\compl{\typevar}\in\types$ is syntactically distinct from the
designator $\tyempty\in\types$, yet
$\sem{\typevar \cap \compl{\typevar}} = \sem{\typevar} \cap \sem{\tynot{\typevar}} = \emptyset \subseteq \Sigma$.

\begin{defi}[$\exiting_A$, exiting labels]\label{def.exiting}
  Let $A = \jparen{\Sigma, \types, Q, q_0, F, T}$ be a \sfa.
  Define the \emph{exiting labels} function, ${\exiting_A : Q\!\to\!\powerset{\types}}$, by
  $\exiting_A(q) = \left\{\typevar\in\types \mid \exists r\in Q,\, \transition{q}{\typevar}{r}\in T\right\}$.
\end{defi}

\begin{defi}[complete, deterministic, \sdfa, \scdfa]\label{def.sdfa}
  A \sfa, ${A = \jparen{\Sigma, \types, Q, q_0, F, T}}$, is said to be
  \begin{enumerate}
  \item   \emph{complete}, if for each $q\in Q$, the elements of $\exiting_A(q)$ cover $\Sigma$;
  \ie, $\forall q\in Q,
  \smashoperator{\bigcup_{\typevar\in\exiting_A(q)}}\sem{\typevar} = \Sigma$.
\item \emph{deterministic}, \sdfa, if it is \emph{locally deterministic} at each $q\in Q$: each label in $\exiting_A(q)$ belongs to exactly one
  transition leaving $q$, and the elements of $\exiting_A(q)$ are mutually disjoint; \ie, if
  $\forall q\in Q$, $\forall\, \transition{q}{\typevar}{p_1}, \transition{q}{\typevar}{p_2}\in T$, $p_1=p_2$, and
  $\forall \typevar_1, \typevar_2 \in \exiting_A(q), {\typevar_1\neq\typevar_2}\implies \tysem{\typevar_1\cap\typevar_2}=\emptyset$.
  \end{enumerate}
  We denote a complete, deterministic \sfa as \scdfa.
\end{defi}

As examples, the \sfa in
Figure~\ref{fig.incomplete.fa} (left) is nondeterministic if
$\tysem{\typevar_2}\cap\tysem{\typevar_3}\neq \emptyset$, it is
deterministic if $\tysem{\typevar_2}$ and $\tysem{\typevar_3}$ are
disjoint.  It is complete if $\tysem{\typevar_1}=\Sigma$ and
$\tysem{\typevar_2\cup\typevar_3}=\Sigma$, regardless of whether
$\tysem{\typevar_2}$ and $\tysem{\typevar_3}$ are disjoint.

\subsection{SETS}
\label{sec.sets}

We take $\types$ to be an
extension of the set of type designators built-in to the host programming
language. In~\cite{newton.21.els} and~\cite{newton.padl.2025}, this is
called a simple embedded type system (SETS), a pun on the choice to
represent types as sets.

In SETS, we take $\Sigma$ to be the set of all objects in
the programming language, and $\types_0$ to be the set of designators of the language's base types,
such as integers, strings, and floats.  Closing $\types_0$ under the operations of complement,
intersection, and union gives a
complemented type space (Definition~\prefc{def.complemented.type.space}) over $\Sigma$, to which we add the
singleton and predicate types listed below.

A type need not be the explicit type of a value.  Some languages, such as Java and Scala, create no object
``directly'' as an instance of an interface or trait such as \code{Serializable}; others, such as Common Lisp,
cannot in general prohibit it.  In either case we can ask at runtime whether an object is an
instance of such a type, so the set of all values for which \code{typep}
(and the like) returns true is a type in our sense.  Instances of different
interfaces may overlap, which a tree-shaped class hierarchy would not allow, and
that overlap makes subtype and disjointness questions non-trivial
(Section~\ref{sec.sources.indeterminacy}).

Python's \code{typing} module and Scala~3 offer union types and, in Scala~3, intersection types, but, to our
knowledge, neither offers complement, and application code cannot add it, because it must be built
into the language's own type checker and core library.  Those types are also static (in Scala~3, a union is erased to
its least upper bound), whereas our designators must exist as run-time data which a macro or generator can
build and simplify.  SETS is instead an application-level layer over the host's run-time type predicates.

We do not claim that SETS is the only way to give $\types$ a
concrete semantics; we chose it deliberately.  Because $\jparen{\Sigma,\types}$ is closed
under complement, intersection, and union by construction
(Section~\ref{sec.what.is.a.type}), arbitrary Boolean combinations of hosted
types, singleton types, and predicate types are available directly.  No separate
closure step is needed to support the semi-Boolean transition labels
used throughout the rest of the paper.  Restricting $\Sigma$ to
first-order host values, and never asking whether one function type is
a subtype of another, sidesteps the cardinality contradictions Frisch
\etal\ identify in set-based semantics for richer type systems that do
include function types (Section~\ref{sec.previous.work}).  And, most
importantly for what follows, SETS makes the indeterminacy developed
in Section~\ref{sec.sources.indeterminacy} an honest reflection of the
underlying question, not an artifact of the encoding.  A type
designator designates an actual, well-defined subset of $\Sigma$ whether
or not we can compute enough about it to decide a subtype or
habitation query.  So \code{dont-know} means \emph{undecided}, not
\emph{unsupported}.  The same SETS algebra is not tied to
any one host language: our three implementations, in
Clojure, Scala, and Python, share it despite having almost nothing
else in common (Section~\ref{sec.library.testing}).

Besides the complement, intersection, and union of type designators, $\types$ contains:

\begin{enumerate}
\item \textbf{Hosted types}: the set $\types_0 \subseteq \types$ of designators of the host language's
  built-in types.
\item \textbf{Singleton types}: for every $a\in\Sigma$, a designator $\{a\}\in \types$, with $\tysem{\{a\}}\!=\!\{a\}$.
\item \textbf{Predicate types}: for any host-language function $f$ which returns \true\ or \false\
  for every~$x\in\Sigma$, a designator $\Sat{f} \in \types$ with
  $\tysem{\Sat{f}} = \{x\in\Sigma \mid f(x) = \true\}$.
\end{enumerate}

The condition on $f$ is strict: it must accept every host value
(strings, integers, floats, lists, and so on), halt, and raise no
exception.  A host predicate that fails on some input
value does not qualify; to be used, it must return \false\ there instead.
So where our examples use a predicate such as \code{even?}, which raises an exception on a
string, we mean the function which returns \false\ there.  Our Clojure implementation makes
that substitution itself for a predicate given by name; otherwise the programmer must.  More generally, our theory
assumes idealized programs: for example, the constructors and equality functions of the host behave as pure functions.

An important feature of SETS is that the membership query
$x\in\sem{\typevar}$, given a host value $x$ and a designator
$\typevar$, is always decidable, because the function of every predicate
type returns a value for every host value.  The subtype question, however, need
not be decidable.  The two questions serve different purposes: the subtype
question is needed while \emph{constructing} a \scdfa (to decide when
transition labels are disjoint or redundant), while the membership
query is needed while \emph{using} an already-built \scdfa to decide whether it accepts a
sequence of actual host values.  That membership is always
decidable is what lets the acceptance test proceed reliably even when the
automaton's own construction had to tolerate indeterminate
transitions.  Thus the subtype procedure is
semi-Boolean, in the sense defined in Section~\ref{sec.semi.boolean.predicates}. When such type designators are used as labels,
indeterminate transitions may arise, that is, transitions whose satisfiability
we are unable to decide.  This undecidability is the core of
the difficulty in deciding habitation of a \scdfa\ (Section~\ref{sec.habitation}).

\subsection{Semi-Boolean Predicates}
\label{sec.semi.boolean.predicates}

A \emph{semi-Boolean predicate} is a function from types to \true, \false, or \code{dont-know},
answering a question such as whether one type is a subtype of another, whether a type is
inhabited, or whether two types are disjoint.  The
contract is one-sided: \true\ and \false\ are always correct, and
\code{dont-know} may be returned whenever the answer cannot be computed within
reason, but a wrong \true\ or \false\ never is.  Membership of a value in a type
is not semi-Boolean, since it is an ordinary Boolean (Section~\ref{sec.sets}).

The third answer cannot be avoided: deciding whether one predicate type is a
subtype of another is undecidable in general.  Section~\ref{sec.sources.indeterminacy}
gives this reason and others, each of which forces the answer \code{dont-know}
under the contract above.

The contract does not by itself make a predicate useful: a predicate which always
answers \code{dont-know} satisfies it.  A useful predicate also gives a definite
answer, \true\ or \false, whenever it can within reasonable time.  We do not try to
define ``useful'' or ``reasonable'' absolutely; what can be said is a comparison.  A
predicate $P'$ \emph{refines} a predicate $P$ if $P'$ answers \true\ or \false\
wherever $P$ does, with the same answer.  The results of this paper hold for any
sound predicate; how definite its answers are decides only how often a verdict is
indeterminate, which Section~\ref{sec.rand.results} measures.

The idea is not an invention of ours: in Common Lisp, \code{SUBTYPEP} is specified to return
exactly this three-way answer, encoded as two Boolean values, a
result and a ``was this proven'' flag.  The call \code{(subtypep 'integer
'number)} returns \code{T}, \code{T} (proven true);
\code{(subtypep 'number 'integer)} returns \code{NIL}, \code{T}
(proven false); \code{(subtypep '(satisfies oddp) 'integer)} returns
\code{NIL}, \code{NIL}, which is \code{dont-know}, spelled as a pair of
\code{NIL} values rather than a keyword.  Our semi-Boolean predicates
generalize a pattern which the Common Lisp HyperSpec (CLHS)~\cite{bib:clhs} has required since long
before this library existed.

That permission to give up was not always so precisely bounded.  X3J13
cleanup issue SUBTYPEP-TOO-VAGUE\footnote{``Passed, as amended, Jun89.'' \url{https://www.lispworks.com/documentation/HyperSpec/Issues/iss335_w.htm}} records a real portability problem,
not a hypothetical one.  Some implementations ``interpreted [the
original wording] to mean that it is permissible for \code{SUBTYPEP}
to `give up' \ldots\ in \ldots\ cases where it actually would be
possible to determine the relationship.''  The consequence was that portable
code could not depend on subtype relationships.  The committee's fix was not
to remove the permission to give up but to bound it, to the
eight constructors listed in Section~\ref{sec.sources.indeterminacy}, the same boundary this paper's own
\code{dont-know} answers must respect.

One notable attempt to extract accurate answers from this three-valued relation is
Baker's decision procedure for \code{SUBTYPEP}~\cite{journals/lisp/Baker92a}.  It answers every
question which does not involve \code{satisfies}, at worst in exponential time and space, which
Baker argues is rare in practice; with \code{satisfies} the question is
undecidable.  Valais, Newton, and Verna~\cite{valais.19.els} implement part of it, and observe that
some questions remain answerable although \code{satisfies} appears, \eg\
\code{(subtypep 'string '(and number (satisfies evenp)))}.

Anyone implementing SETS in a new language, as we did three times, must be
vigilant: the three outcomes have to stay distinct everywhere an answer is
produced or consumed, in the representation of the answer and in every use of
it.  A single lapse is enough to turn \code{dont-know} silently into \true\ or \false.  The
JVM's own \code{Class.isAssignableFrom}, which our Scala
implementation relies on for atomic host types, returns a plain, two-valued
\code{Boolean}.  Its answer is definite for the question that it is asked, namely
whether one loaded class is a subtype of another.  It does not answer related
questions: if neither of two interfaces is assignable from the other, the two
answers \code{false} do not say whether some class implements both.  A procedure
which builds a disjointness test on such a primitive must supply the missing
answers itself.  Our library's \code{subtypep} returns \code{Option[Boolean]}, so
that \code{None} is a distinguishable, first-class outcome from \code{Some(false)}.

In Scala, that care is partly enforced automatically: since
\code{Option[Boolean]} and \code{Boolean} are different types, the
compiler itself rejects code that uses one where the other is
expected, unless an implicit conversion between them is in scope (implicits are pervasive in Scala code~\cite{krikava.miller.vitek.2019.oopsla}).  Nor can it stop a programmer from collapsing
\code{None} explicitly, for example with \code{getOrElse(false)}.  Our other two implementations have no such backstop, and
each is exposed to a different, host-specific version of the same
risk.  Clojure's \code{genus} library represents the third value as
the keyword \code{:dont-know}, alongside \code{true} and
\code{false}.  In a Clojure conditional, however, every value counts as
Boolean true except \code{false} and \code{nil} themselves, so
\code{:dont-know} counts as Boolean true there too.  Passing a
three-way result directly to \code{if}, \code{and}, or \code{or}
therefore silently treats \code{dont-know} as \emph{yes}, with no type error to
catch the mistake.  Python's implementation represents the same third
value as \code{None}, alongside \code{True} and \code{False}.  In a
Python conditional, however, \code{None} counts as Boolean false, the same as
\code{False} itself, so the identical carelessness in Python collapses
\code{dont-know} into \emph{no} instead.  The error goes in the opposite
direction from Clojure, for the same underlying reason: a dynamically typed host's
own rule for what counts as true in a conditional does not align with
the three-way distinction being represented.  Three implementations,
three different outcomes for the identical mistake: compile-time
rejection, silent \true, and silent \false.

\subsection{Sources of Indeterminacy}
\label{sec.sources.indeterminacy}

A subtype question, or a habitation question, may be indeterminate in
several, sometimes interrelated, ways.  We describe five that we have met in
practice; we do not claim that the list is complete.  Under the contract of
Section~\ref{sec.semi.boolean.predicates}, each forces the answer \code{dont-know},
as may other limitations~\cite{newton.21.els} of the host language.

\begin{itemize}
\item \textbf{Opaque predicate types.}  The most obvious, and this paper's main
  example.  If a designator has a leaf
  \code{(satisfies} $f$\code{)} for some user-supplied
  test $f$, then deciding whether
  \code{(satisfies even?)} is a subtype of \code{(not (satisfies odd?))} is deciding whether one host-language function
  implies another, which is undecidable in general.
\item \textbf{Unrecognized closed value domains.}  Some types have a
  small, statically known set of inhabitants: a boxed
  \code{Boolean} has exactly \true\ and \false, Scala's \code{Unit} has one
  inhabitant, a host \code{enum} has only its declared constants, and a Scala
  \code{sealed trait} whose leaves are all \code{case object} instances has only those
  leaves.  A subtype question about such a type is answerable by exhaustive
  enumeration; for instance,
  \code{SAnd(SAtomic(classOf[Boolean]), SNot(SMember(true, false)))} is empty
  because every Boolean is \true\ or \false.  Unless the procedure recognizes
  this structure, it treats the predicate as opaque and answers
  \code{dont-know}, though a complete answer is available.  (Even then,
  enumerating the leaves of a sealed trait by run-time reflection shares the
  loopholes of the \textbf{Open type hierarchies} case below, whereas the
  compiler's own list is free of them.)
\item \textbf{Deliberate incompleteness.}  The subtype procedure may,
  within reasonable limits, decline to fully decide a relation which it judges
  excessively costly.
  For example, \cl's \code{SUBTYPEP}~\cite[SUBTYPEP]{bib:ansi.94.cl} may answer
  \code{dont-know} only when at least one argument involves
  \code{and}, \code{eql}, \code{function} (list form), \code{member},
  \code{not}, \code{or}, \code{satisfies}, or \code{values}; outside
  that list, a definite answer is required.

  There are numerous commercial and open-source
  implementations of the Common Lisp specification.  We tried four
  of them, all open source, in the versions cited: Steel Bank Common Lisp (SBCL)~2.4.6~\cite{sbcl-2.4.6},
  Embeddable Common-Lisp (ECL)~26.5.5~\cite{ecl-homepage}, GNU
  CLISP~2.49.92~\cite{gnu-clisp}, and Clozure CL (CCL)~1.13~\cite{ccl-homepage}.

  These implementations exercise the latitude of the specification
  differently.  SBCL proves \code{(subtypep '(satisfies integerp) 'integer)},
  where ECL answers \code{dont-know}; conversely, CLISP proves
  \code{(subtypep '(member 1 3 5) '(satisfies oddp))}, where CCL answers
  \code{dont-know}.  Yet SBCL answers \code{dont-know} on the second example
  and CLISP on the first: each of these implementations has loopholes that
  the others do not.
  Closing such loopholes correctly and efficiently is far from trivial.  SBCL's implementation of the
  subtype relation (measured on version 2.4.6, comments included) is about $10{,}000$ lines of Lisp~\cite{sbcl-2.4.6},
  and SBCL is used in production at companies such as ITA Software, whose flight-search engine is now part of Google Flights~\cite{cracauer.2009.sbcl.ita}.
  Yet it still answers \code{dont-know} on the second example.  An industrial-strength implementation cannot
  cover every unlikely case.  Rather than run a more expensive search for a rare event, it gives up, which
  the specification permits so long as every definite answer it does give is correct.
\item \textbf{Open type hierarchies.}  Indeterminacy can arise with no
  predicates at all: if $X$ and~$Y$ are known subtypes of~$Z$, but
  nothing guarantees they are $Z$'s \emph{only} subtypes, then
  \code{(and~Z (not (or X Y)))} may or may not be empty, and no amount
  of reasoning about $X$, $Y$, and $Z$ alone settles which.  This open-world gap is
  not a purely Lisp-flavored concern: on the JVM, a classpath scan can
  enumerate the subclasses present on the classpath, but dynamic class
  loading means a later-loaded class could still introduce a new
  common subtype, the same open-world gap, recurring on an unrelated
  platform for an unrelated reason.  The same open world shows up across successive builds: a class added during development
  can change an earlier answer, so a line once reported unreachable may become reachable after recompilation.
\item \textbf{Simplification erasing evidence.}  A sound,
  denotation-preserving rewrite can still destroy a witness a later
  query depends on.  Since $1$ satisfies \code{odd?}, \code{(member
  1)} is a subtype of \code{(satisfies odd?)}, and a routine
  simplification rule collapses \code{(or (satisfies odd?) (member
  1))} to \code{(satisfies odd?)} alone, the same type,
  denotationally.  But the unsimplified designator is provably
  satisfiable (witness $1$), while the simplified one, checked on its
  own, is \code{dont-know}: the witness lived only in syntax that a
  correct, unrelated~transformation~removed.
\end{itemize}

These five are not all the same kind of gap.  Opaque predicates and open type
hierarchies are genuinely undecidable in general: no amount of computation
resolves an arbitrary predicate implication or certifies an open hierarchy's
completeness.  Unrecognized closed value domains and deliberate incompleteness
are decidable for the specific case at hand, just not resolved by this
particular procedure, for two different reasons: one a missing structural
check, the other a deliberate cost bound.  The predicate-inlining heuristic of
Section~\ref{sec.predicate.recognition}, which recognizes idiomatic predicates like
\code{int?} as secretly decidable hosted-type unions rather than opaque tests,
is a real, shipped instance of closing exactly this decidable kind of
gap, not the genuinely undecidable kind.  Simplification erasing evidence is
different again.  Nothing here was ever undecidable or unresolved, since the
unsimplified designator was already correctly determined satisfiable; the gap
opens only because a sound, denotation-preserving transformation is under no
obligation to preserve the syntactic evidence a later query happens to need.
Whether a type is satisfiable is, in this sense, a property not only of the
type but also of the \emph{designator}: two
designators with $\sem{\typevar_1}=\sem{\typevar_2}$ need not receive~the~same~answer.

A related but structurally different issue arises for
function types, which we leave aside.  There the question is not
whether a subtype relation is hard to \emph{compute}, but whether
\emph{subtype} even has an uncontested \emph{definition} for
function types at all~\cite{Castagna:2016.fresh}.

\subsection{Predicate Recognition and Host Equality}
\label{sec.predicate.recognition}

Not every predicate a programmer reaches for is opaque,
however.  Many idiomatic host-language predicates are themselves
defined as a Boolean combination of hosted-type membership tests,
merely packaged behind a function name.  Clojure's own \code{int?},
for instance, is defined as \code{(or (instance? Long x) (instance?
  Integer x) (instance? Short x) (instance? Byte x))}: already a
union of four hosted types, not an opaque computation.  Our
implementation in Clojure exploits this structure.  Before treating a predicate as
$\Sat{f}$, it inspects the predicate's own source (via
\code{clojure.repl/source-fn}).  If the body is an \code{instance?} test, or an
\code{or} of several, possibly nested one level to catch predicates defined in
terms of other predicates, the implementation inlines the predicate: it replaces $\Sat{f}$ by the
hosted-type designator that the predicate was secretly always computing.  For
example, \code{(satisfies int?)} becomes
\code{(or Long Integer Short Byte)}~\cite{newton.conj.2025}.
We are fortunate that many built-in type-check predicates match this
easily predictable shape: Clojure's core library is remarkably
stable, and despite fourteen incremental releases since we first used
this technique in 2020 (1.10.2 through 1.12.6, spanning the 1.10,
1.11, and 1.12 lines), these core predicate definitions have not
changed.  The result is decidable by construction, not merely hoped to be so.
The technique is necessarily partial: a predicate with no such structure in
its own definition, such as a call to an arbitrary user function,
remains opaque and stays in $\Sat{f}$.  Of the $71$ unary predicates of \code{clojure.core} (Clojure version 1.12)
whose names end in~\code{?}, the library recognizes $39$ as unions of hosted types, as it does \code{int?};
the other $32$, such as \code{even?}, \code{pos?}, and \code{empty?}, test the content of a value, and remain
opaque.  But for the common
case of built-in predicates in heavy idiomatic use, it removes them
from the source of indeterminacy entirely, rather than merely
mitigating its cost.

A distinct, easier-to-miss assumption is also implicit here: that host
equality is a congruence for type membership, i.e.\ that $x = y$ under
the host's default equality implies $x$ and $y$ inhabit exactly the
same types.  That congruence need not hold.  In Python, \code{1==1.0}; in
Clojure, \code{(= '(1 2 3) [1 2 3])}, despite \code{1}/\code{1.0} and
list/vector denoting disjoint types.  \cl's \code{EQL}, by contrast,
never equates objects of disjoint types, and is what \cl's
type-sensitive operations use by default.  Whether the congruence holds matters because type
simplification, used throughout to compute disjointness, subtype
relations, and minimal automata, relies on host equality to detect
and eliminate redundant terms in \code{member} and \code{or} type
designators.  If that equality is too coarse, a member type such as
\code{(member [1 2 (3 4)] [1 2 [3 4]])} can be silently collapsed to the
singleton type \code{(= [1 2 (3 4)])}, discarding a distinct
element; or a disjunct such as \code{(= [1])} in
\code{(or (= [1]) (member (1) (2) (3)))} can be dropped as apparently
redundant, even though the vector \code{[1]} is not actually a member
of a set of lists.

\subsection{Rational Type Expressions}
\label{sec.rat.type.expr}

Once transition labels inherit the indeterminacy of the type layer
(Sections~\ref{sec.sets} to~\ref{sec.predicate.recognition}), how much of the familiar
machinery of classical finite automata theory (regular expressions, determinization,
complementation, and derivatives) continues to work?

\begin{figure}
\setlength{\doublerulesep}{4pt}
\begin{tabular}{L|L||L|L}
\textbf{RTE} ~&~\textbf{Language}&~ \textbf{RTE}~ &~\textbf{Language}\\
\hline
\emptyset   &~ \emptyset                    &~ f\cdot g   &~ \resem{f}\cdot \resem{g}\\
\varepsilon &~  \{()\}                      &~ f\reor g   &~ \resem{f}\setor \resem{g}\\
\singleton{\typevar} & \{(a)\mid a\in \tysem{\typevar}\} &~ f\reand g  &~ \resem{f}\setand \resem{g}\\
f^{*}       &~ \resem{f}^{*}                &~ \renot{f}  &~ \SigmaStar \setminus \resem{f}\! =\! \compl{\resem{f}}
\end{tabular}
  \caption{Semantics of Rational Type Expressions, assuming $f$
and $g$ are RTEs recognizing languages $\resem{f}$ and $\resem{g}$, and $\typevar\in\types$ is a type designator, possibly the universal designator~$\tyuniv$.  The empty sequence is $()$ (Definition~\ref{def.sequence}).}
  \label{fig.def.rte}
\end{figure}

\begin{defi}[rational type expression, RTE]
Let $\jparen{\Sigma,\types}$ be a complemented type space.
A \emph{rational type expression} (RTE) is any expression defined
by Figure~\ref{fig.def.rte}, representing (recognizing) a language on~$\Sigma$.
\end{defi}

Figure~\ref{fig.def.rte} uses the usual notation of regular expressions, with one exception:
$\singleton{\typevar}$ is the RTE which matches the sequences of length one whose only element belongs to the
type~$\tysem{\typevar}$, that is $\{(a)\mid a\in\tysem{\typevar}\}$.  It plays the role of the letter of a classical
regular expression.  When~$\typevar$ designates the universal type, $\singleton{\typevar}$ matches $\Sigma^{1}$,
the set of sequences of length one, which is isomorphic to the set $\Sigma$ of values but not identical to it.
A value $a\in\Sigma$ or a designator $\typevar\in\types$ is not an RTE by itself, unlike a letter in a
classical regular expression, where $a$ stands for the sequence $(a)$ of length one.  Thus $\typevar^{*}$ is not an RTE, but
$\singleton{\typevar}^{*}$ is, and the RTE which matches exactly the sequence $(a)$ is $\singleton{\{a\}}$.
For convenience the implementations read a bare designator in an RTE as $\singleton{\typevar}$, so that
\code{(:* Long)} means $\singleton{\code{Long}}^{*}$.

We use RTEs to recognize mixed-type sequences in a
programming language.  We associate the RTE, $r$, with the
\scdfa, $A=\jparen{\Sigma, \types, Q, q_0, F, T}$, obtained from $r$ by the
Brzozowski derivative construction of
Section~\ref{sec.brzozowski.construction}, so that $\lang{A}=\resem{r}$.
Other \scdfas recognize the same language, but their habitation verdicts can differ
(Section~\ref{sec.sources.indeterminacy}), so we say which one we mean when the verdict is at stake, and
otherwise use the equality $\lang{A}=\resem{r}$.

\subsection{Automata Constructions}
\label{sec.automata.constructions}

Do the familiar constructions of classical automata theory survive when transitions are labeled
by indeterminate type designators instead of letters (Section~\ref{sec.rat.type.expr} poses the
question)?  Completion, determinization, complementation, and the corresponding
language-theoretic constructions remain available (Propositions~\ref{def.sink}
through~\ref{prop.2.504}).

\begin{prop}[sink state]\label{def.sink}
  Any \sfa, $A=\jparen{\Sigma, \types, Q, q_0, F, T}$, deterministic or
  otherwise, can be made complete by adjoining to $Q$ one so-called
  \emph{sink state}, $\nodecirc{\bot}$, whose only transition is
  $(\bot,\tyuniv,\bot)$, and, for each state~$q$, a transition
  $(q,\typevar_q,\bot)$, where
  $\typevar_q = \smashoperator{\bigcap_{\typevar \in \exiting_A(q)}} \tynot{\typevar}$.  That is,
  $A'=\jparen{\Sigma, \types, Q\cup\{\nodecirc{\bot}\}, q_0, F,
  T\cup\{(q,\typevar_q,\bot) \mid q\in Q\}\cup\{(\bot,\tyuniv,\bot)\}}$ is complete.
\end{prop}
\begin{proof}
  Let $q\in Q$ and $a\in\Sigma$.  If $a\in\sem{\typevar}$ for some $\typevar\in\exiting_A(q)$, then a
  transition leaving $q$ in $A$ has a label containing $a$.  Otherwise
  $a\in\sem{\tynot{\typevar}}$ for every $\typevar\in\exiting_A(q)$, so $a\in\sem{\typevar_q}$ and
  $(q,\typevar_q,\bot)$ is such a transition.  The label of $(\bot,\tyuniv,\bot)$ contains every value.
  So the labels leaving every state of $A'$ cover $\Sigma$.  No emptiness question is decided:
  if $\typevar_q$ designates the empty type, the added transition is unsatisfiable and adds no
  accepted sequence, and in any case $\bot$ is not accepting and has no exit but its loop.
\end{proof}

\begin{rem}
  This construction is unconditional: it adjoins
  $\transition{q}{\typevar_q}{\bot}$ to \emph{every} state~$q$, without
  first checking whether~$q$ is already complete
  (\ie, whether $\sem{\typevar_q}=\emptyset$ already).  The check would be
  exactly as hard as the emptiness question which the construction is
  meant to avoid, so skipping it is correct.  The construction is therefore not
  cheaply idempotent.  Applying it a second time to an already-complete
  automaton, without separately tracking that fact, recomputes
  $\typevar_q$ over a now-larger set of exiting labels.  The recomputation
  may add a further redundant transition whenever that leftover
  designator is again only unprovably, rather than provably, unsatisfiable.
  Our Scala implementation's \code{complete} function already
  anticipates this problem.  It attempts a provable-emptiness check
  before falling back to the unconditional transition above.  Its
  own comment records the residual case plainly: ``it may be that
  unnecessary transitions are added in the case that some state is
  locally complete, but we cannot determine it to be
  so''~\cite{scala-rte.complete}.
\end{rem}

It is expedient notationally to omit the clutter of drawing the sink
state and its incoming transitions.  If we claim that the \sfa in
Figure~\ref{fig.incomplete.fa} (left) is complete, then we assume the
transitions leading to $\nodecirc{\bot}$ are implicit.

\begin{defi}[sequence, $\SigmaStar$]\label{def.sequence}
  If $S$ is a set, then $S^n$ (\ie, the Cartesian product of $n$
  copies of $S$) denotes the set of sequences of length
  $n\in\N$. $S^0$ denotes the set containing only the empty sequence;
  \ie, $S^0 = \{()\}$.

  We often refer to $\SigmaStar$, which we define as $\SigmaStar =
  \bigcup_{n=0}^\infty \Sigma^n$; \ie, $\SigmaStar$ is the set
  of all finite, possibly empty, sequences over $\Sigma$.
\end{defi}

\begin{defi}[computation, acceptance, language]\label{def.satisfiable}
  Let ${A = \jparen{\Sigma, \types, Q, q_0, F, T}}$ be a \sfa.
  A sequence ${\big(\,\overbrace{(q_0, \typevar_1, q_1)}^{t_1}, \overbrace{(q_1, \typevar_2, q_2)}^{t_2}, \ldots, \overbrace{(q_{n-1}, \typevar_n, q_n)}^{t_n}\,\big) \in T^n}$ is said to be a \emph{computation} on~$A$.
  \Ie, $(t_1, t_2, \ldots, t_n)$ designates a connected sequence of transitions from
  $q_0$ to $q_n$: the origin of $t_i$ is the target of $t_{i-1}$.
  The computation is called \emph{satisfiable} if all its transitions
  are satisfiable, and is called \emph{unsatisfiable} otherwise.
  The computation (satisfiable or otherwise) is called
  \emph{accepting} if $q_n\in F$, and \emph{rejecting} if $q_n\not\in
  F$.
  Then $A$ is said to \emph{accept} a sequence
  $s=(s_1, s_2, \ldots, s_n)\in\Sigma^*$ if it has an accepting computation for which
  $s_i\in\sem{\typevar_i}$.  The set, $\lang{A}$, of all sequences accepted by $A$ is called the
  \emph{language} of $A$.
  If a \sfa is deterministic, then we can unambiguously designate a
  computation as a sequence of transition labels, $(\typevar_1,\typevar_2,\ldots,\typevar_n)$, because the first
  transition always has source $q_0$, and any state has at most one
  transition with a particular label.
\end{defi}

\begin{figure}
  \centering
  \begin{tabular}{c@{\hspace{6mm}}c}
  \begin{tikzpicture}[automaton, auto, thick, baseline=(a0.base)]
  \node[state,initial,rounded rectangle] (a0) {$q_0$};
  \node[state,rounded rectangle] (a1) [right=11mm of a0] {$q_1$};
  \node[state,accepting,rounded rectangle] (a2) [right=13mm of a1] {$q_2$};
  \path[->, font=\footnotesize, inner sep=1pt] (a0) edge node {\code{Long}} (a1);
  \path[->, font=\footnotesize, inner sep=1pt] (a1) edge[loop above] node {\code{Number}} (a1);
  \path[->, font=\footnotesize, inner sep=1pt] (a1) edge node[above=0.5mm, align=left] {\code{(not}\\\code{\phantom{xx}Long)}} (a2);
\end{tikzpicture} & \begin{tikzpicture}[automaton, auto, thick, baseline=(a0.base)]
  \node[state,initial,rounded rectangle] (a0) {$q_0$};
  \node[state,rounded rectangle] (a1) [right=11mm of a0] {$q_1$};
  \node[state,accepting,rounded rectangle] (a2) [right=28mm of a1] {$q_2$};
  \path[->, font=\footnotesize, inner sep=1pt] (a0) edge node {\code{Long}} (a1);
  \path[->, font=\footnotesize, inner sep=1pt] (a1) edge[loop above] node {\code{Long}} (a1);
  \path[->, font=\footnotesize, inner sep=1pt] (a1) edge[loop below] node {\code{(and Number (not Long))}} (a1);
  \path[->, font=\footnotesize, inner sep=1pt] (a1) edge[bend left=20] node[align=left, pos=0.5] {\code{(and Number}\\\code{\phantom{xx}(not Long))}} (a2);
  \path[->, font=\footnotesize, inner sep=1pt] (a1) edge[bend right=20,swap] node {\code{(not Number)}} (a2);
\end{tikzpicture}
  \end{tabular}
  \caption{\looseness=-1 The \sfa\ of Figure~\ref{fig.incomplete.fa} (left) with $\typevar_1=\code{Long}$,
    $\typevar_2=\code{Number}$, and $\typevar_3=\code{(not Long)}$ (left), and its tedious
    automaton (right), as in Example~\ref{exa.computation}.  Each transition is replaced by a set of parallel
    transitions, whose labels come from the classes inside its label.  The two transitions labeled
    \code{(and Number (not Long))} which leave $q_1$ show that the tedious automaton is nondeterministic.}
  \label{fig.tedious}
\end{figure}
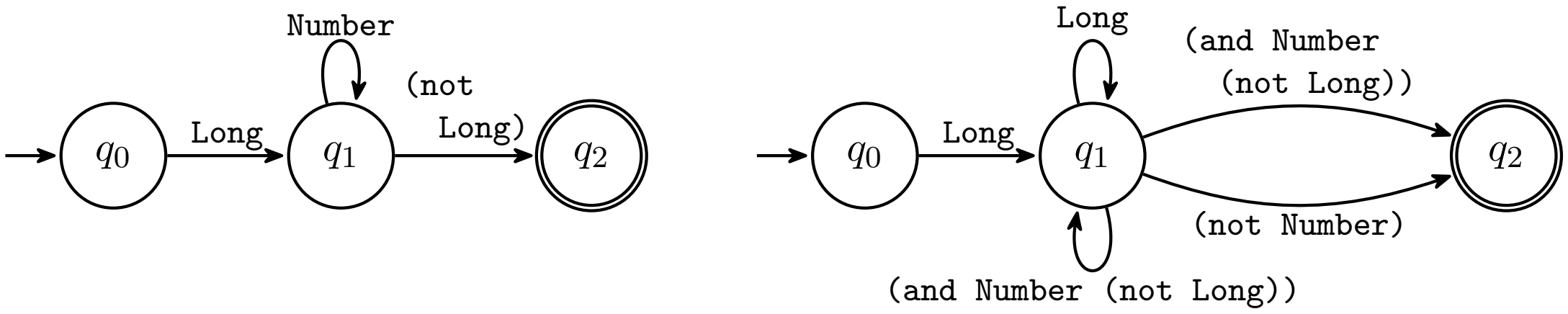

\begin{exa}\label{exa.computation}
  In Clojure, let $A$ be the \sfa\ with $\typevar_1=\code{Long}$, $\typevar_2=\code{Number}$, and
  $\typevar_3=\code{(not Long)}$ (Figure~\ref{fig.tedious}, left; same as
  Figure~\ref{fig.incomplete.fa}, left).  The empty computation ends in $q_0$, which is not accepting,
  so it is rejecting.  The sequence $(3,2.5)$ is accepted by at least one accepting computation,
  namely $\big((q_0,\code{Long},q_1),\allowbreak(q_1,\code{(not Long)},q_2)\big)$, which is satisfiable because
  both its labels are satisfiable.  The
  sequence $(3,4)$ is not accepted, because $4$ is a \code{Long}, so it can only take the loop.  So
  $\lang{A}$ is the set of sequences whose first element is a \code{Long}, whose last element is not
  a \code{Long}, and whose elements in between are all \code{Number}.  If we add a transition
  from $q_1$ to $q_2$ labeled \mbox{\code{(and Long String)}}, the new computation
  $\big((q_0,\code{Long},q_1),\allowbreak(q_1,\code{(and Long String)},q_2)\big)$
  is accepting but unsatisfiable, because no value is both a \code{Long} and a
  \code{String}; it adds no sequence to $\lang{A}$.
\end{exa}

D'Antoni and Veanes~\cite{d39antoni2017the,dantoni2017mso} observe that a
\sfa\ over an infinite (or very large) alphabet corresponds to a classical finite
automaton over the finite alphabet of equivalence classes its labels
can distinguish.  The correspondence explains why symbolic automata admit many of the same
constructions as classical ones: although the alphabet may be infinite (or merely very large), a symbolic
automaton distinguishes only finitely many classes of values.  The next proposition makes it
precise, and identifies the classical automaton implicitly present beneath a symbolic one.

\begin{defi}[label classes of a set of designators]\label{def.label.classes}
  Let $S\subseteq\types$ be a finite set of type designators.  For values $a,b\in\Sigma$, write
  $a\sim_S b$ iff, for every $\typevart\in S$, $a\in\sem{\typevart}\iff b\in\sem{\typevart}$.
  This is an equivalence relation.  Its equivalence classes are the \emph{label classes} of $S$, and
  we write $\Pi_S\subseteq\powerset{\Sigma}$ for the set of them.  They partition $\Sigma$.  We write $[a]_S$ for the class of $a\in\Sigma$, and
  $[s]_S=([s_1]_S,\ldots,[s_k]_S)\in\Pi_S^\ast$ for
  $s=(s_1,\ldots,s_k)\in\SigmaStar$.
\end{defi}

\begin{defi}[label classes of a \sfa]\label{def.label.classes.sfa}
  For a \sfa, $A$, the \emph{label classes of~$A$} are the label classes of its set of transition labels.
  We write $\Pi_A$, $\sim_A$, $[a]_A$, and $[s]_A$ for the corresponding set of classes, relation, and class maps.
\end{defi}

\begin{exa}[Example~\ref{exa.dsd}, continued]
  For $S=\{\code{Long},\code{Number}\}$ the label classes are
  $\Pi_S=\{\sem{\code{Long}},\ \sem{\code{Number}}\setminus\sem{\code{Long}},\
  \Sigma\setminus\sem{\code{Number}}\}$: the longs, the numbers which are not longs, and the
  non-numbers.  Two longs such as $3$ and $7$ lie in the same class, $[3]_S=[7]_S$;
  the number $2.5$ lies in \code{Number} but not in \code{Long}, so $[2.5]_S\neq[3]_S$; and the
  string \code{"a"} lies in neither.  The fourth block of the decomposition of
  Example~\ref{exa.dsd}, \code{(and Long (not Number))}, is empty, so it is not a class:
  $\Pi_S$ has three elements, where the decomposition has four blocks.  For the sequence
  $s=(3,2.5,\code{"a"})$, we have
  $[s]_S=(\sem{\code{Long}},\ \sem{\code{Number}}\setminus\sem{\code{Long}},\
  \Sigma\setminus\sem{\code{Number}})$, a sequence of the three classes, one for each element of~$s$.
  Take $A$ from Example~\ref{exa.computation}.  Its labels have the same three label classes
  as~$S$.  It accepts $s$: the value $3$ takes the first transition, $2.5$ takes the loop, and
  \code{"a"} takes the last.  The classical automaton $A'$ accepts $[s]_A$ in the corresponding
  way, reading $\sem{\code{Long}}$, then $\sem{\code{Number}}\setminus\sem{\code{Long}}$ on the loop, then
  $\Sigma\setminus\sem{\code{Number}}$; the labels \code{Number} and \code{(not Long)} each cover two classes.
\end{exa}

A class is determined by the labels of $S$ whose types contain its values, so
$\Pi_S$ is finite, with at most $2^{\abs{S}}$ elements.

The following \emph{tedious construction} replaces each transition of a given \sfa\ with a set of
parallel transitions whose labels are disjoint and whose union is the original label, in such a way
that any two labels anywhere in the automaton are equal or disjoint.  It is tedious: $\Pi_A$ may have as many as $2^{\abs{S}}$ classes, and each transition of $A$ may be replaced by as
many transitions.  The construction is meant to explain why a symbolic automaton and a classical one
correspond: it builds the classical automaton explicitly.

\begin{defi}[tedious construction]\label{def.tedious}
  Let $A=\jparen{\Sigma,\types,Q,q_0,F,T}$ be a \sfa\ with labels $S$ and
  label classes $\Pi_A$ (Definition~\prefc{def.label.classes.sfa}).  We construct $A^t$ as follows:
  \begin{enumerate}
  \item For $\eqclassvar\in\Pi_A$, let $\typevar_\eqclassvar\in\types$ be the intersection of the labels $\typevart\in S$
    with $\eqclassvar\subseteq\sem{\typevart}$ and of the complements $\tynot{\typevart}$ of the labels $\typevart\in S$
    with $\eqclassvar\not\subseteq\sem{\typevart}$.  The designator $\typevar_\eqclassvar$ exists by
    Definition~\pref{def.complemented.type.space}, and $\sem{\typevar_\eqclassvar}=\eqclassvar$ (Equation~\eqref{eq.nu}).
  \item Let $A'=\jparen{Q,\Pi_A,q_0,F,T'}$ be the classical finite automaton with
    \[
      T' = \left\{(q,\eqclassvar,p)\,\middle|\,(q,\typevart,p)\in T,\ \eqclassvar\in\Pi_A,\ \eqclassvar\subseteq\sem{\typevart}\right\}\,.
    \]
  \item For a classical finite automaton $B=\jparen{R,\Pi_A,r_0,G,U}$, let
    $T_B=\left\{(r,\typevar_\eqclassvar,r')\,\middle|\,(r,\eqclassvar,r')\in U\right\}$, and let
    $\tedhat{B}=\jparen{\Sigma,\types,R,r_0,G,T_B}$ be the \emph{symbolization} of $B$, \ie, $B$ with each
    $\eqclassvar$ replaced by $\typevar_\eqclassvar$.
  \item The \emph{tedious automaton} of $A$ is the \sfa, $A^t$, obtained from $A$ by replacing each
    transition $\transition{q}{\typevart}{p}$ with a set of parallel transitions
    \mbox{$\transition{q}{\typevar_\eqclassvar}{p}$}, one for each class $\eqclassvar$ inside
    $\sem{\typevart}$.  \Ie, $A^t$ is the symbolization, $\tedhat{B}$, of $B=A'$, that is, $A^t=\tedhat{A'}$.
  \end{enumerate}
\end{defi}

Figure~\ref{fig.tedious} illustrates the construction on the \sfa\ of
Example~\ref{exa.computation}.  Where the designators $\typevar_\eqclassvar$ are needed, MDTD of $S$
computes them (Section~\ref{sec.state.and.transition}): for each class $\eqclassvar$,
$\typevar_\eqclassvar$ is, up to simplification, an element of the output of MDTD.  The extra
designators which MDTD may return when emptiness cannot be decided designate the empty set, so they
add~only~dead~transitions.

The tedious automaton, $A^t$, and the classical automaton, $A'$, are isomorphic, differing only in that
the type designators, $\typevar_\eqclassvar$, which label $A^t$ (Figure~\ref{fig.tedious}, right) are replaced
in $A'$ by the types, $\eqclassvar$, which they designate.  As $A$ may fail to be complete, the class of the values which lie in no label of $A$, if there are any, carries no transition in either automaton.

The designators $\typevar_\eqclassvar$, the symbolization $\tedhat{B}$, and part~\ref{corr.fa.to.sfa} of the
Correspondence Theorem below use only the set $S$ of labels.  They hold for any finite set
$S\subseteq\types$, with $\Pi_S$ and $[\cdot]_S$ in place of $\Pi_A$ and $[\cdot]_A$.

\begin{thm}[Correspondence Theorem]\label{prop.classical.correspondence}
  Let $A=\jparen{\Sigma,\types,Q,q_0,F,T}$ be a \sfa, with label classes
  $\Pi_A$ and $[\cdot]_A$ (Definition~\prefc{def.label.classes.sfa}), its classical automaton, $A'$, and
  its tedious automaton, $A^t=\tedhat{A'}$ (Definition~\prefc{def.tedious}).
  \begin{enumerate}
  \item\label{corr.sfa.to.fa}
    $\lang{A}=\left\{s\in\SigmaStar \mid [s]_A\in\lang{A'}\right\}$.
  \item\label{corr.fa.to.sfa}
    For every classical finite automaton~$B$ over $\Pi_A$,
    $\lang{\tedhat{B}}=\left\{s\in\SigmaStar \mid [s]_A\in\lang{B}\right\}$.  If $B$
    is deterministic, so is $\tedhat{B}$; if $B$ is complete, so is $\tedhat{B}$.
  \item\label{corr.tedious}
    $\lang{A^t}=\lang{A}$.
  \end{enumerate}
\end{thm}
\begin{proof}
  Write $S$ for the labels of $A$, and $\Pi$, $[\cdot]$ for $\Pi_A$, $[\cdot]_A$.
  By the definition of $\sim_A$, for every $a\in\Sigma$ and
  $\typevart\in S$,
  \begin{equation}\label{eq.class}
    a\in\sem{\typevart} \iff [a]\subseteq\sem{\typevart}\,.
  \end{equation}
  Moreover, for every $\eqclassvar\in\Pi$,
  \begin{equation}\label{eq.nu}
    \sem{\typevar_\eqclassvar}=\eqclassvar\,.
  \end{equation}
  Indeed, let $b\in\eqclassvar$.  By the definition of $\typevar_\eqclassvar$, $a\in\sem{\typevar_\eqclassvar}$ iff,
  for every $\typevart\in S$, $a\in\sem{\typevart}\iff\eqclassvar\subseteq\sem{\typevart}$, which
  by~\eqref{eq.class} for $b$ says $a\in\sem{\typevart}\iff b\in\sem{\typevart}$.  So
  $a\in\sem{\typevar_\eqclassvar}$ iff $a\sim_A b$ iff $a\in\eqclassvar$.

  \ref{corr.sfa.to.fa}.  By~\eqref{eq.class}, $A$ has a transition from $q$ to $p$ which can read
  $a$ exactly when $(q,[a],p)\in T'$.  Applying this equivalence at each position of
  $s$, $A$ has an accepting computation on $s$ exactly when $A'$ has one
  on $[s]$, through the same states.

  \ref{corr.fa.to.sfa}.  By~\eqref{eq.nu},
  $a\in\sem{\typevar_\eqclassvar}$ iff $[a]=\eqclassvar$, so a transition of
  $\tedhat{B}$ labeled $\typevar_\eqclassvar$ can read $a$ exactly when the corresponding
  transition of $B$ reads $[a]$, which gives the language.  Distinct
  classes are disjoint and non-empty, so distinct letters give distinct,
  disjoint labels: if $B$ has at most one transition per state and letter,
  $\tedhat{B}$ is deterministic (Definition~\prefc{def.sdfa}).  If $B$ has a
  transition from every state on every letter, the labels leaving each
  state of $\tedhat{B}$ cover $\Sigma$, so $\tedhat{B}$ is complete.

  \ref{corr.tedious}.  Part~\ref{corr.fa.to.sfa} with $B=A'$ and part~\ref{corr.sfa.to.fa} give
  $\lang{A^t}=\left\{s\mid[s]_A\in\lang{A'}\right\}=\lang{A}$.
\end{proof}

In words, part~\ref{corr.sfa.to.fa} says that $A$ treats a sequence, $s$, exactly as
$A'$ treats the sequence, $[s]_A$, of classes, and part~\ref{corr.fa.to.sfa} says that the symbolization,
$\tedhat{B}$, treats $s$ exactly as $B$ treats $[s]_A$: symbolization pulls a language over classes back to a language over values.

The classes in $\Pi_A$ are exactly the sets of values which the labels of $A$ cannot distinguish, so $\Pi_A$ is the coarsest alphabet in which
every label of $A$ is a union of letters, which is what part~\ref{corr.sfa.to.fa} needs.  The proposition asserts existence,
and its proof decides nothing: it uses only the sets $\sem{\typevart}$.
What changes in the presence of semi-Boolean predicates is our ability
to compute the correspondence.  The designators $\typevar_\eqclassvar$ of Definition~\pref{def.tedious} are the
non-empty elements of $\DD(S)$ (Equation~\eqref{dd.vararg}), and telling
which elements of $\DD(S)$ are empty may need an emptiness query that
answers \code{dont-know}.  A disjoint symbolic decomposition
(Definition~\pref{def.dsd}) that keeps some empty elements is enough in
practice: such an element is the class of no value, so it adds only a
letter that is never read, and a dead transition to the tedious automaton.  MDTD's output~\cite{newton.padl.2025} is such a decomposition.
It is built algebraically from signed intersections of $S$, and it stays
disjoint even when every subtype query involved answers
\code{dont-know}.  Elsewhere~\cite{newton.23.els} we established exactly this
resilience of MDTD: ``the MDTD algorithm is guaranteed to
compute a set of types which are disjoint; however, they may not be
provably inhabited.''  Keil and
Thiemann~\cite[Section~5.2]{keil_et_al:LIPIcs.FSTTCS.2014.175} give
another, for the derivatives of regular expressions: a set of mutually
disjoint literals covering those that can begin the expression, built
incrementally by a join of two disjoint sets.  Their setting assumes
decidable satisfiability, so it does not address the \code{dont-know}
case.  D'Antoni and Veanes's
\emph{minterms}~\cite{D'Antoni:2014:MSA:2578855.2535849}, the minimal
satisfiable Boolean combinations of the guards of an automaton, are
exactly the classes of $\Pi_A$.  They are generated by refining a binary
tree of predicates, splitting a leaf only when both parts are
satisfiable, so the construction needs a decided satisfiability answer
for each split, and in the worst case it yields exponentially many
minterms.  What semi-Boolean predicates take away, then, is not the
existence of a classical automaton underneath a \sfa (that survives
unconditionally) but the ability to compute the \emph{minimal} one:
without decidable emptiness, the automaton we can build may
have more letters than $\Pi_A$ has classes,~never~fewer.

\looseness=-1\relax The Correspondence Theorem (Theorem~\pref{prop.classical.correspondence}) established that a
symbolic automaton continues to admit a classical finite-automata
interpretation.  The next question is whether the standard
constructions of finite automata theory remain available in this
setting.  Determinization is a particularly important test case,
because it underlies several of the constructions that follow.  The
next proposition shows that symbolic automata retain this property as
well.

\begin{prop}[determinization]\label{def.determinizable}
  Any \sfa can be determinized.

  More explicitly, given a (perhaps nondeterministic) \sfa, ${N = \jparen{\Sigma, \types, Q, q_0, F, T}}$,
  there exists a (deterministic) \sdfa,
  ${D = \jparen{\Sigma, \types, Q', q'_0, F', T'}}$, for which $\lang{N} = \lang{D}$.
\end{prop}
\begin{proof}
  Let $A'$ be the classical finite automaton of Definition~\pref{def.tedious} for $N$, over the
  alphabet $\Pi_N$ of label classes of $N$.  Let $B$ be the classical deterministic automaton
  obtained from~$A'$ by the subset construction~\cite{Hopcroft:2006:IAT:1196416}, so that
  $\lang{B}=\lang{A'}$.  Let $D$ be the symbolization, $\tedhat{B}$, of $B$ (Definition~\ref{def.tedious}).
  By part~\ref{corr.fa.to.sfa} of the Correspondence Theorem, $D$ is deterministic and
  $\lang{D}=\left\{s\mid[s]_N\in\lang{B}\right\}$.  By part~\ref{corr.sfa.to.fa},
  $\left\{s\mid[s]_N\in\lang{A'}\right\}=\lang{N}$.  Hence $\lang{D}=\lang{N}$.
\end{proof}

The proof uses the label classes, which we may be unable to compute, but a deterministic
automaton can always be computed.  Replace $\Pi_N$ by the default decomposition, $\DD(S)$, of
the set, $S$, of labels of $N$ (Definition~\prefc{def.default.decomposition}): each element is a
signed intersection of the labels, whose signs say which labels contain it.  Elements which
designate the empty set add only dead transitions, and no emptiness question is decided.

In terms of the tedious automaton, $N^t$, the construction of the proof has a simple reading.  Since
distinct classes are disjoint, any two labels leaving a state of $N^t$ are equal or disjoint, so
a state of $N^t$ fails to be locally deterministic only through two transitions with the same
label but different targets, such as the two transitions labeled \code{(and Number (not Long))} which leave $q_1$ in
Figure~\ref{fig.tedious}.  Such a pair is also the only source of nondeterminism in a
classical automaton as defined here, with one initial state and no $\varepsilon$-transitions.
The tedious construction has eliminated the problem of non-disjoint labels, so the
only obstacle left to determinism is the one which the classical subset construction already
removes: it replaces such a pair with a single transition to the set of their targets.

\begin{defi}[complement \sdfa]
  Let $A = \jparen{\Sigma, \types, Q, q_0, F, T}$ be a \scdfa. Let
  $\compl{A}$ denote the \emph{complement} \sfa,
  $\compl{A} = \jparen{\Sigma, \types, Q, q_0, Q\setminus F, T}$.
\end{defi}

\begin{prop}\label{prop.2.504}
  If $A$ is a \scdfa, then
  \begin{enumerate}
  \item $\compl{A}$ is complete and deterministic.
  \item $\lang{\compl{A}} = \SigmaStar~\setminus~\lang{A}$, which we
    denote $\compl{\lang{A}}$.
  \end{enumerate}
\end{prop}
\begin{proof}
  $\compl{A}$ is complete and deterministic because it has the same transitions, $T$, as $A$.
  Let $s\in\SigmaStar$.  Since $A$ is complete and deterministic, it has a unique
  computation $t$ on~$s$; let $q$ be the state where $t$ ends.  $\compl{A}$ has the same
  transitions, so $t$ is also its only computation on~$s$, and it also ends in~$q$.  Now $s\in\lang{A}$ iff $q\in F$, and
  $s\in\lang{\compl{A}}$ iff $q\in Q\setminus F$.  Since $F$ and~$Q\setminus F$ are disjoint and their union is~$Q$,
  $s\in\lang{\compl{A}}$ iff $s\notin\lang{A}$.\qedhere
\end{proof}

\begin{defi}[right-automaton]\label{def.right.automaton}
  Let $A = \jparen{\Sigma, \types, Q, q_0, F, T}$ be a
  \scdfa, and let $q_1 \in Q$.  Then the
  \emph{right-automaton}~\cite{BRODA201994} of $A$ at $q_1$ is
  $\rightfa{A}{q_1}=\jparen{\Sigma, \types, Q, q_1, F, T}$.
\end{defi}

\subsection{Brzozowski Derivative Construction of \scdfa}
\label{sec.brzozowski.construction}

\looseness=-1\relax The Brzozowski derivative relates the two objects defined so far, symbolic automata
(Section~\ref{sec.automata.constructions}) and rational type expressions
(Section~\ref{sec.rat.type.expr}): it builds a \scdfa from an RTE, and so it is how the symbolic
automata studied later are obtained from the expressions that describe~their~languages.
We present the construction generalized from Brzozowski and
Owens~\cite{brzozowski.64.jacm,owens.2009.jfp}, who defined $\deriv{a}{r}$ for a letter
$a\in\Sigma$, to the type designators that label a \scdfa: we define $\deriv{\typevar}{r}$ for a
type designator $\typevar\in\types$.  The construction is explained in more detail
in~\cite{newton.padl.2025}.

Write $\cons{h}{s}$ for the sequence obtained by prepending element
$h\!\in\!\Sigma$ to the sequence~$s\!\in\!\SigmaStar$.\looseness=-1

\begin{defi}\label{def.deriv}
  Given a type designator $\typevar\in\types$ and an RTE $r$, a \emph{Brzozowski derivative}, denoted $\deriv{\typevar}{r}$, is
  any RTE such that \[\resem{\deriv{\typevar}{r}} = \left\{ s\in\SigmaStar \mid \exists h\in\tysem{\typevar} ~ \cons{h}{s} \in\resem{r} \right\}\,.\]
\end{defi}

\begin{exa}\label{exa.derivative}
  Let $r=\singleton{\code{Number}}\cdot\singleton{\code{String}}$, the RTE which matches a
  \code{Number} followed by a \code{String}.  Take the derivative with respect to the type designator
  \code{Long}.  Every \code{Long} is a \code{Number}, so
  $\deriv{\code{Long}}{\singleton{\code{Number}}}=\varepsilon$ by
  rule~\eqref{eqn.a.subset.b}, and since $\singleton{\code{Number}}$ does not match the empty
  sequence, rule~\eqref{eqn.concat} gives
  $\deriv{\code{Long}}{r}=\varepsilon\cdot\singleton{\code{String}}=\singleton{\code{String}}$:
  after a \code{Long} has been read, a single \code{String} remains to be matched.  Now take the
  derivative with respect to \code{String}.  No \code{String} is a \code{Number}, so
  $\deriv{\code{String}}{\singleton{\code{Number}}}=\emptyset$ by
  rule~\eqref{eqn.a.disjoint.b}, and $\deriv{\code{String}}{r}=\emptyset$: no sequence matched
  by $r$ begins with a \code{String}.  The derivative is taken with respect to a type, not a single value,
  and the subtype relation between $\sem{\code{Long}}$ (or $\sem{\code{String}}$) and
  $\sem{\code{Number}}$ decides~which~rule~applies.
\end{exa}

\newsavebox\boxa
\begin{lrbox}{\boxa}
  \begin{minipage}{0.38\textwidth}
\begin{align}%
  \deriv{\typevar}{\emptyset}  = \deriv{\typevar}{\varepsilon} &=\emptyset\label{eqn.deriv.empty}\\
  \deriv{\typevar}{(r^{*})}      &= \deriv{\typevar}{r} \cdot r^{*}\label{eqn.star}\\
  \deriv{\typevar}{(r \reor s)}   &= \deriv{\typevar}{r} ~ \reor~ \deriv{\typevar}{s}\label{eq.or}\\
  \deriv{\typevar}{(r \reand s)} &= \deriv{\typevar}{r} ~ \reand~  \deriv{\typevar}{s}\label{eq.and}\\
  \deriv{\typevar}{\!\renot{r}}  &= \renot{\deriv{\typevar}{r}}\label{eq.neg}
\end{align}
  \end{minipage}
\end{lrbox}

\newsavebox\boxb
\begin{lrbox}{\boxb}
  \begin{minipage}{0.54\textwidth}
\begin{align}%
  \deriv{\typevar}{(r\!\cdot\! s)} & =\!\! \begin{cases}
    \!\!(\deriv{\typevar}{r})\cdot s & \text{if $()\!\not\in\!\sem{r}$} \\
    \!\!(\deriv{\typevar}{r})\cdot s \reor \deriv{\typevar}{s} & \text{if $()\!\in\!\sem{r}$}
  \end{cases}\label{eqn.concat}\\
  \deriv{\typevar}{\singleton{\typevart}} &= \varepsilon \quad \text{ if } \sem{\typevar} \subseteq \sem{\typevart} \label{eqn.a.subset.b}\\
  \deriv{\typevar}{\singleton{\typevart}} &= \emptyset \quad \text{ if } \sem{\typevar} \setand \sem{\typevart}=\emptyset  \label{eqn.a.disjoint.b}       \\
  \deriv{\typevar}{\singleton{\typevart}} &\quad   \text{ otherwise, no rule defined}   \label{eqn.rte.not.defined}
\end{align}
  \end{minipage}
\end{lrbox}

\begin{figure}
  \centering
  \begin{tabular}{p{.38\textwidth}||p{0.54\textwidth}}%
    \usebox\boxa & \usebox\boxb
  \end{tabular}  
  \caption{Brzozowski Derivative Rules.  Variables $\typevar$ and
$\typevart$ range over type designators
($\sem{\typevar},\sem{\typevart} \subseteq \Sigma$); $r$ and $s$ range
over RTEs.  Equations~\eqref{eq.neg} and~\eqref{eq.and} do \emph{not} hold for arbitrary
$\typevar$; they hold when $\typevar$ is drawn from a partition of $\Sigma$ adapted to the designators of $r$
(Proposition~\ref{prop.deriv.complement} and Corollary~\ref{cor.deriv.and}, Section~\ref{sec.not.deriv}).
All of the rules assume $\tysem{\typevar}\neq\emptyset$,
which cannot always be proven
(Remark~\ref{rem.unsat.harmless}, Section~\ref{sec.computing.deriv}).}
\label{fig.brz.rules}  
\end{figure}

\subsection{Constructing States and Transitions}
\label{sec.state.and.transition}

Our construction algorithm entails assigning the given RTE, $r$, to
an initial state, called $q_0$, deriving a set of type designators
$\{\typevar_1,\ldots,\typevar_n\}$ using an algorithm called
MDTD~\cite{newton.23.els,newton.padl.2025}, applied to the set $\firsttypes{r}$ of first-position
designators defined in Section~\ref{sec.computing.deriv}.  MDTD produces a disjoint
symbolic decomposition (Definition~\prefc{def.dsd}) but eliminates
designators which provably designate the empty type.  The decomposition may
therefore contain several designators of the empty type, but at most
one designator for each inhabited type.

\begin{rem}[unsatisfiable labels are harmless]\label{rem.unsat.harmless}
  The resulting \scdfa\ may have a state with several exiting transitions whose
  labels are unsatisfiable, because MDTD discards only the designators it can
  prove empty.  Such transitions never affect correctness: since no value satisfies their labels, they affect neither $\lang{A}$ nor which computations are accepting.
  They only increase the number of candidate transitions that a runtime membership
  check must attempt before finding the match, or exhausting them all.  Reducing
  that cost is outside the scope of this paper, because it does not change the
  result of the emptiness check; it can be mitigated by rewriting the sequence of tests
  into a decision tree in which no node repeats a test already decided by an ancestor~\cite{newton.18.els,newton.functionalscala.2024}.
\end{rem}

Next, construct $q_1, \ldots, q_n$ and associate $q_i$ with
$\deriv{\typevar_i}{r}$, computed as prescribed in
Figure~\ref{fig.brz.rules}.  Unify any states whose
associated RTEs are provably equivalent.

For each $\typevar_i$ designating a non-empty type, it is guaranteed by
construction of state $q_i$ that the RTE $\deriv{\typevar_i}{r}$
is an RTE whose language is exactly as in Definition~\pref{def.deriv}
(the rules of Figure~\ref{fig.brz.rules} assume a non-empty type;
see Section~\ref{sec.computing.deriv}).  A $\typevar_i$ which designates
the empty type, without MDTD having been able to prove it, may give a
different RTE for $q_i$.  Since no value satisfies $\typevar_i$, the difference
does not affect $\lang{A}$ (Remark~\prefc{rem.unsat.harmless}).
Therefore, we construct the following
transitions, with common origin
$q_0$: $(q_0,\typevar_1,q_1),(q_0,\typevar_2,q_2), \ldots, (q_0,\typevar_n,q_n)$.
Now repeat the
process on newly discovered states and their RTEs.  Since the labels leaving each
state form a disjoint decomposition, each state is locally deterministic, so the
construction yields a deterministic automaton.  The process
terminates because an RTE has only finitely many dissimilar
derivatives~\cite{brzozowski.64.jacm}, modulo the similarity
rules folded into the~derivative~computation.

\subsection{Computing the Brzozowski Derivative}
\label{sec.computing.deriv}

Let $r$ be an RTE and $\typevar\in\types$ be a type designator.  The
RTE, $\deriv{\typevar}{r}$, is recursively computed as prescribed in
Figure~\ref{fig.brz.rules}.  In~\cite{newton.padl.2025}, we
introduced subtype-based
rules~\eqref{eqn.a.subset.b}, \eqref{eqn.a.disjoint.b}
and~\eqref{eqn.rte.not.defined}, generalizing those of
Owens~\cite{owens.2009.jfp}.

The rules of Figure~\ref{fig.brz.rules} assume that
$\tysem{\typevar}\neq\emptyset$, because they give inconsistent answers
for an empty type.  If $\tysem{\typevar}=\emptyset$,
Definition~\pref{def.deriv} gives $\resem{\deriv{\typevar}{r}}=\emptyset$.
But rules~\eqref{eqn.a.subset.b} and~\eqref{eqn.a.disjoint.b} both apply
and conflict: they give $\varepsilon$ and $\emptyset$.
Rule~\eqref{eq.neg} gives $\Sigma^{*}$ instead of $\emptyset$.  We state the
assumption here once, rather than carry a side condition through every
rule.  The construction of Section~\ref{sec.state.and.transition} may apply
the rules to a label that is unsatisfiable although it cannot be proven so;
Remark~\pref{rem.unsat.harmless} explains why doing so is harmless.

The derivative of an RTE is the RTE-level counterpart of following one
transition of a \scdfa: the language of the right-automaton $\rightfa{A}{q}$
(Definition~\prefc{def.right.automaton}) at the target $q$ of a transition is
the language of the derivative with respect to its label.

\begin{prop}[right-automaton and derivative]\label{prop.right.deriv.identity}
  Let $A=\jparen{\Sigma, \types, Q, q_0, F, T}$ be a \scdfa, let $p\in Q$,
  and let $r$ be an RTE with $\lang{\rightfa{A}{p}}=\resem{r}$; in
  particular, for $p=q_0$, with $\lang{A}=\resem{r}$.  If
  $\transition{p}{\typevar}{q}\in T$ and $\tysem{\typevar}\neq\emptyset$, then
  \begin{equation}\label{eq.right.deriv.identity}
    \lang{\rightfa{A}{q}} = \resem{\deriv{\typevar}{r}}\,.
  \end{equation}
\end{prop}
\begin{proof}
  Fix $h\in\tysem{\typevar}$, which exists because $\tysem{\typevar}\neq\emptyset$, and let $s\in\SigmaStar$.
  Since $A$ is locally deterministic at $p$ (Definition~\prefc{def.sdfa}), the labels leaving $p$ are
  disjoint, so $(p,\typevar,q)$ is the only transition leaving $p$ whose label $\typevar'$
  satisfies $h\in\tysem{\typevar'}$.
  Hence an accepting computation of $\rightfa{A}{p}$ on $\cons{h}{s}$ begins
  with $(p,\typevar,q)$, and the rest of it is an accepting computation of
  $\rightfa{A}{q}$ on~$s$; conversely, prefixing $(p,\typevar,q)$ to an
  accepting computation of $\rightfa{A}{q}$ on~$s$ gives one of
  $\rightfa{A}{p}$ on $\cons{h}{s}$.  So $\cons{h}{s}\in\lang{\rightfa{A}{p}}$
  iff $s\in\lang{\rightfa{A}{q}}$, for every~$h\in\tysem{\typevar}$.  By
  Definition~\pref{def.deriv},
  \[
    \resem{\deriv{\typevar}{r}}
    = \left\{ s\in\SigmaStar \,\middle|\, \exists h'\in\tysem{\typevar}\,
        \cons{h'}{s}\in\lang{\rightfa{A}{p}} \right\}
    = \left\{ s\in\SigmaStar \,\middle|\, \exists h'\in\tysem{\typevar}\,
        s\in\lang{\rightfa{A}{q}} \right\}
    = \lang{\rightfa{A}{q}}\,,
  \]
  the last step because $\tysem{\typevar}$ is non-empty and the condition
  does not depend on $h'$.
\end{proof}

The hypothesis $\tysem{\typevar}\neq\emptyset$ cannot be dropped: if
$\tysem{\typevar}=\emptyset$ then $\resem{\deriv{\typevar}{r}}=\emptyset$
by Definition~\pref{def.deriv}, whereas $\lang{\rightfa{A}{q}}$ may be
non-empty.  Unsatisfiable labels do occur
(Remark~\prefc{rem.unsat.harmless}).

Owens~\cite{owens.2009.jfp} and
Keil~\cite{keil_et_al:LIPIcs.FSTTCS.2014.175} give similar
rules for computing \emph{nullability}, detecting whether
$()\in\resem{r}$, as well as $\firsttypes{r}$, the set of type designators
which appear as first positions in a regular expression, \ie the
designators to which~\eqref{eqn.a.subset.b}
and~\eqref{eqn.a.disjoint.b} will be applied.

\subsection{Derivative of Complement}
\label{sec.not.deriv}

\looseness=-1\relax The derivative rules of Figure~\ref{fig.brz.rules} are the foundation
of the Brzozowski construction described in
Section~\ref{sec.brzozowski.construction}. Most of those rules follow
directly from Definition~\pref{def.deriv}. Equations~\eqref{eq.neg}
and~\eqref{eq.and} are more subtle. Syntactically, both appear sufficiently natural that
one might expect them to hold immediately, yet a direct expansion of
Definition~\pref{def.deriv} does not establish either identity. The
purpose of this subsection is to close that gap: we show that the
identities are valid, and explain why the automata-theoretic structure
developed earlier in this section supplies what the direct argument~does~not.

Equation~\eqref{eq.neg}, $\deriv{\typevar}{\!\renot{r}}  = \renot{\deriv{\typevar}{r}}$, is not immediately evident.  Directly applying the definitions from above, we see that Equations~\eqref{re.not.1} and~\eqref{re.not.2} are not identical.  The same is true of Equation~\eqref{eq.and}, $\deriv{\typevar}{(r\reand s)} = \deriv{\typevar}{r}\reand\deriv{\typevar}{s}$: unwinding it directly from Definition~\pref{def.deriv}, with $t\in\SigmaStar$ for the tail sequence, calls for a single $h\in\tysem{\typevar}$ satisfying both $\cons{h}{t}\in\resem{r}$ and $\cons{h}{t}\in\resem{s}$, whereas the right-hand side only guarantees a witness for each conjunct separately, possibly two different elements of $\tysem{\typevar}$; the two are not obviously the same set.

\begin{align}
  \resem{\deriv{\typevar}{\!\renot{r}}} &= \left\{ s\in\SigmaStar~ \middle |~ \exists h\in\tysem{\typevar} ~ \cons{h}{s} \in\resem{\renot{r}} \right\}&&\text{By Def~\ref{def.deriv}}\nonumber\\
  &= \left\{ s\in\SigmaStar~ \middle |~ \exists h\in\tysem{\typevar} ~ \cons{h}{s} \in\compl{\resem{r}} \right\}&&\text{By Fig~\ref{fig.def.rte}}\nonumber\\
  &= \left\{ s\in\SigmaStar~ \middle |~ \exists h\in\tysem{\typevar} ~ \cons{h}{s} \not\in\resem{r} \right\}\label{re.not.1}\\
  \resem{\renot{\deriv{\typevar}{r}}} &=   \compl{\resem{\deriv{\typevar}{r}}}&&\text{By Fig~\ref{fig.def.rte}}\nonumber\\
  &= \compl{ \left\{ s\in\SigmaStar~ \middle |~ \exists h\in\tysem{\typevar} ~ \cons{h}{s} \in\resem{r} \right\}}&&\text{By Def~\ref{def.deriv}}\nonumber\\
  &= \left\{ s\in\SigmaStar~ \middle |~ \forall h\in\tysem{\typevar} ~ \cons{h}{s} \not\in\resem{r} \right\}&&\text{De Morgan}\label{re.not.2}
\end{align}

Keil and Thiemann~\cite{keil_et_al:LIPIcs.FSTTCS.2014.175} meet the same
obstruction in their symbolic derivatives (their Section~5): the
derivative with respect to an arbitrary set of symbols is inconsistent at complement.
They resolve it by restricting to disjoint \emph{next literals}, on
which all symbols yield the same derivative (their Theorem~12),
analogously to the partition of
Proposition~\pref{prop.deriv.complement}.  Their proof is by structural
induction, whereas ours uses the right-automaton.

In~\cite{newton.padl.2025} we sketched a proof of
Equation~\eqref{eq.neg}, which we complete here; it needs the
Correspondence Theorem (Theorem~\prefc{prop.classical.correspondence}), which gives a
\scdfa for every RTE.

\begin{prop}[derivative of complement]\label{prop.deriv.complement}
  Let $r$ be an RTE whose labels are among $\typevart_1, \ldots, \typevart_m$,
  and let $\typevar_1, \ldots, \typevar_n\in\types$ be designators whose
  types $\sem{\typevar_1}, \ldots, \sem{\typevar_n}$ partition $\Sigma$ (so each is non-empty) and
  refine every $\typevart_j$; that is, for all $i,j$ either
  $\sem{\typevar_i}\subseteq\sem{\typevart_j}$ or
  $\sem{\typevar_i}\subseteq\compl{\sem{\typevart_j}}$.
  Then for each $i\in\{1,\ldots,n\}$,
  \[
    \sem{\deriv{\typevar_i}{\!\renot{r}}} = \sem{\renot{\deriv{\typevar_i}{r}}}\,.
  \]
\end{prop}

The requirement that the $\typevar_i$ refine every $\typevart_j$ is stronger than the construction needs.
The derivative of $r$ by a value depends only on which members of $\firsttypes{r}$ contain it,
as with the derivative classes of Owens \etal~\cite{owens.2009.jfp}
(Section~4.2, Lemma~4.1 and Theorem~4.2), whose rules $C(r\cdot s)=C(r)$ for non-nullable $r$ and
$C(\neg r)=C(r)$ consult first positions only.  It therefore suffices that the $\typevar_i$ refine $\firsttypes{r}$,
and a finer partition only splits one transition into parallel transitions with the same target.

Let $S=\{\typevar_1,\ldots,\typevar_n\}$.  The blocks $\sem{\typevar_i}$ partition $\Sigma$,
so they are the label classes of $S$, and each $\sem{\typevart_j}$ is a union of them.  Hence
$r$ read as a classical regular expression over these classes has a complete deterministic
finite automaton.  By part~\ref{corr.fa.to.sfa} of the Correspondence Theorem
(Theorem~\pref{prop.classical.correspondence}), which holds for any finite set of labels, this
automaton relabels to a \scdfa, $A$, with $\lang{A}=\resem{r}$ whose initial state has, for each~$i$,
a transition whose label designates the same type as $\typevar_i$.  We relabel it $\typevar_i$, which changes
neither the language nor any derivative, since both depend only on $\sem{\typevar_i}$.  A reader who accepts that such an automaton exists can skip the
theorem and go directly to the argument below.

\begin{figure}
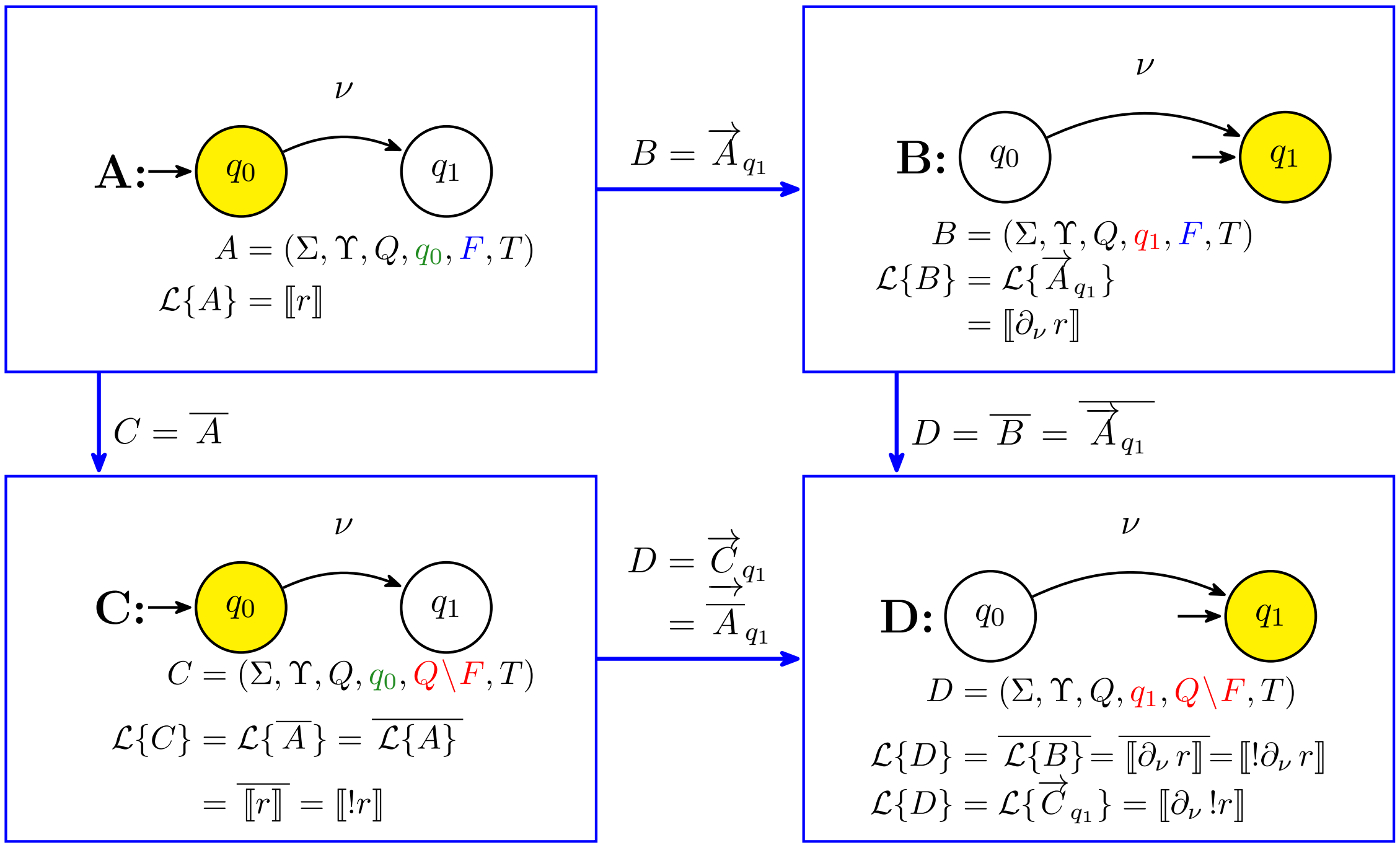

\newcommand{\abcdbox}[1]{\begin{minipage}[c][37mm][c]{61mm}\centering #1\end{minipage}}
\begin{tikzpicture}[automaton, auto, thick,
    box/.style={state, rectangle, draw=blue, inner sep=1mm},
    map/.style={->, very thick, draw=blue}]
  \node[box] (A) {\abcdbox{\newsavebox\boxfaA
\begin{lrbox}{\boxfaA}
  \begin{minipage}{\dimexpr0.3\textwidth+62.57pt\relax}\small
\begin{align*}
A &= (\Sigma, \types, Q, \textcolor{forrest}{q_0}, \textcolor{blue}{F}, T)\\
\lang{A} &= \sem{r}
\end{align*}
  \end{minipage}
\end{lrbox}

\begin{tikzpicture}[automaton, auto, thick]
  \node[state,initial,rounded rectangle,fill=yellow] (a0) {$q_0$};
  \node[state,rounded rectangle] (a1) [right=12mm of a0] {$q_1$};
  \path[->] (a0) edge[bend left=25] node {$\typevar$} (a1);

  \node[anchor=west] at ([xshift=-10mm, yshift=-5mm]a0.south west) {\usebox\boxfaA};

  \node[anchor=east] at ([xshift=-3mm]a0.west) {\Large \textbf{A:}};

\end{tikzpicture}}};
  \node[box] (B) [right=22mm of A] {\abcdbox{\input{simple-transition-B}}};
  \node[box] (C) [below=11mm of A] {\abcdbox{\input{simple-transition-C}}};
  \node[box] (D) [right=22mm of C] {\abcdbox{\input{simple-transition-D}}};
  \draw[map] (A.east) -- node[above] {$B = \rightfa{A}{q_1}$} (B.west);
  \draw[map] ([xshift=10mm]A.south west) -- node[right] {$C = \compl{A}$} ([xshift=10mm]C.north west);
  \draw[map] (C.east) -- node[above, align=left] {$D = \rightfa{C}{q_1}$\\[-1pt] $\phantom{D}= \rightfa{\compl{A}}{q_1}$} (D.west);
  \draw[map] ([xshift=10mm]B.south west) -- node[right] {$D = \compl{B} = \compl{\rightfa{A}{q_1}}$} ([xshift=10mm]D.north west);
\end{tikzpicture}  
\caption{Transformations of \scdfa: $A$ is transformed to produce $B$
  and $C$.  $D$ is constructed by transforming either $B$ or $C$
  illustrating that
  $\rightfa{\compl{A}}{q_1} = \compl{\rightfa{A}{q_1}}$.  In each box the
  parts which differ from $A$ are red: the initial state, the accepting states, or both. }
  \label{fig.sdfa.transforms}
\end{figure}

\begin{proof}
  Fix $i$ and write $\typevar=\typevar_i$.  Because the $\typevar_j$
  partition $\Sigma$ and refine every label of $r$, the initial state
  of the \scdfa $A$ above has a transition
  $\transition{q_0}{\typevar}{q_1}$.  As illustrated in
  Figure~\ref{fig.sdfa.transforms}, we build \scdfas $B$ and $C$ from
  $A$ with $B=\rightfa{A}{q_1}$ and $C=\compl{A}$, then compute
  $\lang{D}$ for $D=\compl{B}=\rightfa{C}{q_1}$ in two ways.
  \begin{enumerate}
  \item Since $A$ is deterministic and $\tysem{\typevar}\neq\emptyset$,
    Proposition~\pref{prop.right.deriv.identity}
    gives $\lang{\rightfa{A}{q_1}}=\sem{\deriv{\typevar}{r}}$.
  We follow how this transition is transformed in constructing $B$, $C$, and~$D$.

  \item \textbf{The right-automaton of $A$ at $q_1$:} Let
    $B=\rightfa{A}{q_1}=\jparen{\Sigma, \types, Q, q_1, F, T}$.  $B$~is
    complete, because it has the same transitions as the complete~$A$.
    $\lang{B} =    \lang{\rightfa{A}{q_1}} = \sem{\deriv{\typevar}{r}}$.

  State $q_0$ may be non-accessible in $B$, which is harmless for our purposes.
  State $q_0$ is preserved so that $A$ and $B$ have
  the same states and transitions, differing only by the
  initial state: $q_1$ vs~$q_0$, thus assuring
  Equation~\eqref{eq.bcd}.  See Figure~\ref{fig.sdfa.transforms}
  (upper-right).

 \item \textbf{The complement automaton of $A$:}  Let
  ${C=\compl{A} =  \jparen{\Sigma, \types, Q, q_0, Q\setminus F, T}}$.
  Hence, ${\lang{C}=\lang{\compl{A}} = \compl{\lang{A}}} = \compl{\sem{r}} =\sem{\renot{r}}$, (by Figure~\ref{fig.def.rte}).  $A$ and
  $C$ have the exact same states and transitions and differ only by
  the designation of final (accepting) states: $Q\setminus F$ vs~$F$.
  See Figure~\ref{fig.sdfa.transforms} (lower-left).
  
  \item \textbf{$\rightfa{\compl{A}}{q_1}$ vs $\compl{\rightfa{A}{q_1}}$:} Finally, we remark that
    \begin{equation}\label{eq.bcd}
      \compl{B} = \jparen{\Sigma, \types, Q, q_1, Q\setminus F, T} = \rightfa{C}{q_1}\,.
    \end{equation}

    Thus $\compl{B} = \rightfa{C}{q_1}$.
  So let $D=\jparen{\Sigma, \types, Q, q_1, Q\setminus F, T}$ and ask what $\lang{D}$ is.
  See Figure~\ref{fig.sdfa.transforms} (lower-right).
  \end{enumerate}
  Since $D$ is the right-automaton of $C$ at $q_1$, then $\lang{D}=\lang{\rightfa{C}{q_1}}=\sem{\deriv{\typevar}{\renot{r}}}$.  However, $D$ is simultaneously the complement of $B$,
  so $\lang{D} = \compl{\lang{B}} = \compl{\sem{\deriv{\typevar}{r}}}$. But by Figure~\ref{fig.def.rte},
  $\compl{\sem{\deriv{\typevar}{r}}} = \sem{\renot{\deriv{\typevar}{r}}}$.
  Therefore,
  $\sem{\deriv{\typevar}{\renot{r}}} = \sem{\renot{\deriv{\typevar}{r}}}$.
\end{proof}

Equation~\eqref{eq.and}, the intersection rule, follows from Proposition~\pref{prop.deriv.complement} at no extra cost: it is not itself primitive, since Figure~\ref{fig.def.rte} already gives $r\reand s$ and $\renot(\renot r\reor\renot s)$ the same language by De Morgan.

\begin{cor}[derivative of intersection]\label{cor.deriv.and}
  Let $r$ and $s$ be RTEs whose labels are among $\typevart_1, \ldots,
  \typevart_m$, and let $\typevar_1, \ldots, \typevar_n\in\types$ be as
  in Proposition~\pref{prop.deriv.complement}.  Then for each
  $i\in\{1,\ldots,n\}$,
  \[
    \sem{\deriv{\typevar_i}{(r\reand s)}} = \sem{\deriv{\typevar_i}{r}\reand\deriv{\typevar_i}{s}}\,.
  \]
\end{cor}
\begin{proof}
  Write $\typevar=\typevar_i$ and $u=\renot r\reor\renot s$.  By
  Figure~\ref{fig.def.rte}, $\resem{r\reand s}=\resem{\renot u}$, so by
  Definition~\pref{def.deriv}, $\sem{\deriv{\typevar}{(r\reand s)}} =
  \sem{\deriv{\typevar}{\renot u}}$.  Since $\renot$ introduces no
  labels, the labels of $u$ are exactly those of $r$ and $s$ combined,
  so $\typevar$ refines every label of $u$, and of $r$ and $s$
  individually.  Applying Proposition~\pref{prop.deriv.complement} to
  $u$,
  \[
    \sem{\deriv{\typevar}{\renot u}} = \sem{\renot{\deriv{\typevar}{u}}}\,.
  \]
  By Equation~\eqref{eq.or}, which holds for any $\typevar$,
  $\deriv{\typevar}{u} = \deriv{\typevar}{\renot r}\reor\deriv{\typevar}{\renot s}$;
  applying Proposition~\pref{prop.deriv.complement} once more, to $r$
  and to $s$ separately,
  \[
    \sem{\deriv{\typevar}{u}} = \sem{\renot{\deriv{\typevar}{r}}\reor\renot{\deriv{\typevar}{s}}}\,.
  \]
  Combining the last two displays and applying Figure~\ref{fig.def.rte}'s
  De Morgan identity once more,
  \[
    \sem{\deriv{\typevar}{\renot u}} = \sem{\renot\big(\renot{\deriv{\typevar}{r}}\reor\renot{\deriv{\typevar}{s}}\big)} = \sem{\deriv{\typevar}{r}\reand\deriv{\typevar}{s}}\,.
  \]
  Therefore $\sem{\deriv{\typevar}{(r\reand s)}} = \sem{\deriv{\typevar}{r}\reand\deriv{\typevar}{s}}$.
\end{proof}

\section{Deciding Vacuity by Shortest-Path Search}
\label{sec.habitation}

Section~\ref{sec.symbolic.finite.automata} developed two threads: the type layer, where subtype
and inhabitation questions may yield \code{dont-know} (Sections~\ref{sec.sets},
\ref{sec.semi.boolean.predicates}, and~\ref{sec.sources.indeterminacy}), and symbolic automata
whose transition labels are drawn from it.  This section is where the threads meet.  In
classical finite automata theory, vacuity and habitation are routine two-valued questions.
When the satisfiability of a label can be indeterminate they become three-valued: is the
language inhabited, vacuous, or can we not tell?  We show that the question reduces to a single
shortest-path search, which also returns an accepting computation.

The reduction rests on one idea.  A human looking at a drawn \scdfa can often tell, from what an
indeterminate label means, that it is really satisfiable, even when the subtype procedure cannot
prove it.  A machine has no such insight: real satisfiability is exactly what the procedure could
not decide, so it must treat every indeterminate transition alike.  Giving each such transition
the same large weight turns the verdict into a path-length threshold, and yields a shortest
determined accepting computation at no extra cost.

\subsection{The vacuity problem, and why it is not routine}
\label{sec.habitation.problem}

Recall (Definition~\prefc{def.unsat.trans}) that a transition
$\transition{q}{\typevar}{r}$ is \emph{satisfiable} exactly when
$\sem{\typevar}\neq\emptyset$.  Under a semi-Boolean subtype procedure
this property is not decidable, so we distinguish what the procedure
\emph{reports} from what is \emph{true}.

\begin{defi}[determined / indeterminate transition]\label{def.determined.trans}
  Fix a \scdfa, $A$, and its sound subtype procedure (a label is satisfiable when it is not a subtype of the empty type).  A
  transition $t=\transition{q}{\typevar}{r}$ is
  \begin{itemize}
  \item \emph{determined-satisfiable} if the procedure proves $\sem{\typevar}\neq\emptyset$;
  \item \emph{determined-unsatisfiable} if the procedure proves $\sem{\typevar}=\emptyset$;
  \item \emph{indeterminate} otherwise.
  \end{itemize}
  A computation is \emph{determined}
  if all its transitions are determined-satisfiable.
\end{defi}

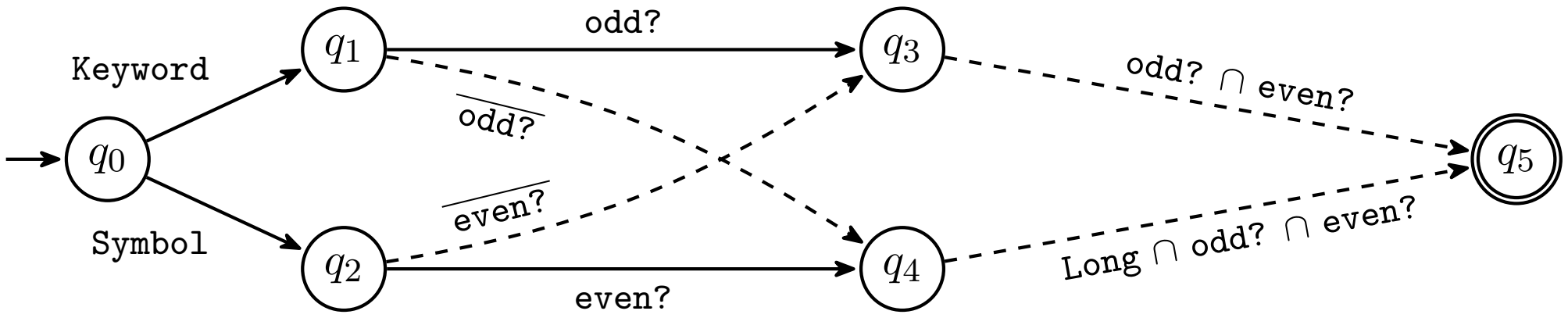
\begin{figure}[ht]
  \centering
  \begin{tikzpicture}[automaton, auto, thick, node distance=2.3cm, baseline=(current bounding box.center),
    every state/.style={rounded rectangle, minimum size=7mm, inner sep=2pt}]
  \node[state, initial]   (q0)                        {$q_0$};
  \node[state]            (q1) [above right=0.2cm and 2cm of q0]   {$q_1$};
  \node[state]            (q2) [below right=0.2cm and 2cm of q0]   {$q_2$};
  \node[state]            (q3) [right=4cm of q1]   {$q_3$};
  \node[state]            (q4) [right=4cm of q2]   {$q_4$};
  \node[state, accepting] (q5) at (q3 |- q0) [xshift=5.2cm]  {$q_5$};
  \path[->, font=\footnotesize]
    (q0) edge node {\code{Keyword}} (q1)
    (q0) edge node[swap] {\code{Symbol}} (q2)
    (q1) edge node {\code{odd?}} (q3)
    (q2) edge node[swap] {\code{even?}} (q4)
    (q1) edge[bend left=12, dashed] node[pos=.22, sloped, below] {$\tynot{\code{odd?}}$} (q4)
    (q2) edge[bend right=12, dashed] node[swap, pos=.22, sloped, above] {$\tynot{\code{even?}}$} (q3)
    (q3) edge[dashed] node[pos=.55, sloped, above] {\code{odd?} $\tyand$ \code{even?}} (q5)
    (q4) edge[dashed] node[swap, pos=.55, sloped, below] {\code{Long} $\tyand$ \code{odd?} $\tyand$ \code{even?}} (q5);
\end{tikzpicture}
  \caption{$q_1$ and $q_2$ cannot be proven mergeable, and $q_5$ cannot be proven
    inaccessible.  A label \code{p} stands for the type \code{(satisfies p)}; $\tyand$ and the
    bar are the intersection and the complement of types.}
  \label{fig.odd.even}
\end{figure}

We omit determined-unsatisfiable transitions, which never affect $\lang{A}$,
but we retain indeterminate transitions,
as the transitions into $q_5$ in Figure~\ref{fig.odd.even} show.
``Transition'' below means determined-satisfiable or indeterminate, and a computation uses only such transitions.  We seek a procedure that,
given $A$, returns~one~of
\begin{itemize}
\item \textsc{inhabited}: a proof that $\lang{A}\neq\emptyset$, \emph{together with a determined accepting computation}, which shows that a witness, $s\in\lang{A}$, exists;
\item \textsc{vacuous}: a proof that $\lang{A}=\emptyset$;
\item \textsc{indeterminate}: the available evidence about the individual transitions proves neither.
\end{itemize}
and, because the procedure drives property-based testing
(Section~\ref{sec.library.testing}), we want that computation to be as
\emph{short} as possible: a minimal failing sequence is what a
developer debugs.

Three routine attacks fall short.

\emph{Classical minimization.}  The textbook non-emptiness test for a
finite automaton~\cite{Hopcroft:2006:IAT:1196416} first prunes
non-accessible and non-co-accessible states, after which the language
is empty iff no accepting state remains.  Pruning requires deciding
which transitions are satisfiable; under semi-Boolean predicates we
cannot, so we cannot reliably identify the states to prune (the transitions
into $q_5$ in Figure~\ref{fig.odd.even} are an example).  Our
\code{minimize} function\footnote{Named optimistically: under semi-Boolean
  predicates \code{minimize} cannot always reach, or certify that it
  has reached, the minimum, for the reasons given in this paragraph.} (Section~\ref{sec.library.testing}) still
removes states it can \emph{prove} dead and merges states whose
outgoing labels simplify to identical designators (it shrinks the
graph and speeds the search
below without affecting any verdict), but it cannot reduce the question
to ``are there accepting states?''.

Internally, \code{minimize} is
ordinary partition refinement: it refines the partition of states
until it is stable.  This refinement is Moore's
algorithm~\cite{Moore56}, not Hopcroft's asymptotically faster
worklist algorithm~\cite{Hopcroft:1971:NLN:891883}, although our
implementations name the function after Hopcroft; both compute the
same partition.  The one symbolic adjustment is that, at each state,
the labels of the transitions into the same class are first
combined into one designator, and two states stay in the same
class only if their (designator, class) pairs coincide.

The
designators are compared by their simplified form, not by testing
whether their difference is empty, so two states whose labels are
equivalent, even provably so, but simplify differently are not merged:
\code{minimize} is sound but not maximal.  Newton and
Verna~\cite{newton.19.els} first noted this limitation for the
original \cl\ version of the algorithm: a state whose transitions
into one class are labeled $T'$ and $T''$ was not merged with a state
with a single transition into that class labeled $T'\cup T''$.
Combining the labels before comparing, as above, resolves that example,
but only when the combined labels simplify to the same designator.
The library can also
compare two designators by proving them equivalent instead of by their
simplified form (\code{:semantic}, off by default).  On \lmcsMinGainN\ random
automata from \lmcsMinGainGenerators\ generators it merged nothing beyond what the syntactic
comparison merges (\lmcsMinGainShrunk\ automata were smaller), at about \lmcsMinGainTimeRatio\ times the running time, so on random
automata the cheap comparison loses little.
\lmcsassert{\lmcsMinGainShrunk == 0 && \lmcsMinGainTimeRatio > 1.5}{gain and cost of the semantic comparison of labels}
The
measurement concerns our generators only, whose leaf designators
come from a small fixed pool; a designator such as
\code{(satisfies integer?)} against the explicit union of the integer
classes is merged by the semantic comparison and not by the syntactic one.
Whether real programs contain such pairs, and whether their automata
repay the cost, is not yet known.  The Scala and Python implementations
do not have the semantic option.
No comparison can be complete, however: Figure~\ref{fig.odd.even} gives an
automaton for which an omniscient observer would remove every state but
the initial one, and no procedure can~always~find~it.

An example shows that the obstacle is not merely a weak
simplifier.  Let the automaton of Figure~\ref{fig.odd.even} read a
\code{Keyword}, which leads to $q_1$, or a \code{Symbol}, which leads
to $q_2$, and then an integer.  At $q_1$ the integers are split on
\code{odd?}, at $q_2$ on \code{even?}; both send the odd integers to
$q_3$ and the even integers to $q_4$.  The only transition leaving $q_3$ and
the only one leaving $q_4$ lead to the accepting
state $q_5$; they are labeled
$\code{odd?}\tyand\code{even?}$ and the same intersection
with \code{Long}, and no value belongs to either.
So the language is empty, and an observer who knows what \code{odd?} and
\code{even?} do would reduce the automaton to its initial state.  The states
$q_1$ and $q_2$ are equivalent, each is a well-formed partition of the type
\code{Long}, but their labels, \code{odd?} against $\tynot{\code{even?}}$,
differ.  And \code{satisfies} is opaque:
deciding whether $\code{(satisfies p)}$ and the complement of
$\code{(satisfies q)}$ designate the same set is deciding whether two
arbitrary predicates agree on every value, which is undecidable by
Rice's theorem.  Hence no sound procedure which terminates
can always return the smallest automaton, whatever its simplifier.  Even
without \code{satisfies}, the type language is open: each new class or type
definition adds identities among labels, so a canonicalizer is never final.

The transitions into $q_5$ in Figure~\ref{fig.odd.even} show what cannot be pruned.
No value is both odd and even, so neither can be taken, and $q_3$, $q_4$, and
$q_5$ are dead or unreachable, which classical trimming would remove.
But the predicates are opaque, so the emptiness of those labels cannot be proven,
and neither the transitions nor the states can be removed: we cannot distinguish
the states to prune from those which merely appear reachable.  Nor are
$q_3$ and $q_4$ merged, though both are dead, because their labels are written
differently.

\emph{Enumerating assumptions.}  One can branch on the true/false value
of each indeterminate transition and test the $2^k$ resulting classical
automata.  This enumeration is exponential in the number of indeterminate
transitions and produces no single accepting computation.

\emph{Two independent searches.}  Search once using only
determined-satisfiable transitions; if an accepting state is reached
the language is \textsc{inhabited}.  Otherwise search again using all
transitions; if an accepting state is now reached, every accepting
computation must use an indeterminate transition, so the verdict is
\textsc{indeterminate}; if not, the language is \textsc{vacuous}.  Read
naively, taking whatever accepting state a traversal happens to reach
first, the search need not deliver a shortest determined computation.
Restricted to a breadth-first search of the determined subgraph, it does,
in $O(n+m)$ (Remark~\prefc{rem.two.pass.linear}).  Even that correction
leaves three problems.  The method is still two traversals.  It treats the
inhabited/indeterminate boundary as a control-flow case split, not as a
property of a single quantity.  And it stops working
once indeterminate transitions carry non-uniform cost
(Section~\ref{sec.habitation.consequences}), where a weighted
search is needed and two passes no longer suffice.  The reduction
below collapses the two searches into one standard shortest-path search, whose weights are a
parameter, at the price of the tighter two-pass bound below.

\subsection{A weighted-reachability reduction}
\label{sec.habitation.reduction}

\looseness=-1 By \emph{reduction} we mean an encoding of vacuity as a
shortest-path instance, together with a rule that recovers the verdict and an accepting computation
from the answer; the encoding alone is only half of it;
the other half is \vacthm, below.

Let $A=\jparen{\Sigma,\types,Q,q_0,F,T}$ be a \scdfa with $n=\abs{Q}$
states and $m=\abs{T}$ transitions.  Assign to each transition the
weight
\[
  \weight(t) \;=\;
  \begin{cases}
    1 & \text{if $t$ is determined-satisfiable,}\\
    n & \text{if $t$ is indeterminate.}
  \end{cases}
\]
Adjoin a fresh \emph{goal} vertex $\qgoal\notin Q$ and a
weight-$0$ edge $\transition{f}{}{\qgoal}$ for every $f\in F$.  The
weight of a computation is the sum of its transition weights; let
$W^\ast$ be the least weight of any walk from $q_0$ to $\qgoal$ (a
$q_0\!\rightsquigarrow\!\qgoal$ walk), with
$W^\ast=\infty$ if no such walk exists.

\begin{lem}[length bound]\label{lem.length.bound}
  If $A$ has a determined accepting computation, then it has one with
  at most $n-1$ transitions, hence of weight less than~$n$.
\end{lem}
\begin{proof}
  Take a determined accepting computation.  While some state $q$ occurs
  twice in it, remove a loop from one occurrence of $q$ to the next; the
  result is again a computation (consecutive transitions still meet),
  still ends in the same accepting state, and uses a subset of the
  original transitions, so is still determined.  When no state repeats,
  the computation visits at most $n$ distinct states, hence uses at most
  $n-1$ transitions, each of weight $1$ since the computation is determined.  This shortening of a computation is the familiar pumping-lemma argument for
  DFAs~\cite{Hopcroft:2006:IAT:1196416,10.5555/1629683}, adapted to
  additionally track determinedness: pumping only ever removes
  transitions, never introduces an indeterminate one.
\end{proof}

\begin{lem}[order of weights]\label{lem.weight.order}
  Let $P$ and $P'$ be computations from $q_0$ in which no state repeats, with $k$ and $k'$ indeterminate
  transitions, respectively.  If $k<k'$, then $P$ weighs less than $P'$; if $k=k'$, the shorter one weighs less.
\end{lem}
\begin{proof}
  A computation of length $L$ with $k$ indeterminate transitions weighs $(L-k)+kn=L+k(n-1)$.  No state repeats,
  so $k\leq L\leq n-1$.  If $k<k'$, then $P$ weighs at most $(n-1)+k(n-1)\leq k'(n-1)<L'+k'(n-1)$, which is the
  weight of $P'$, since $L'\geq k'\geq 1$.  If $k=k'$, the weights differ by $L-L'$.
\end{proof}

The key idea is that indeterminacy can be represented by the weighting
of transitions. The reduction assigns weight $1$ to
determined-satisfiable transitions and weight $n$ to indeterminate
ones. Lemma~\pref{lem.length.bound} establishes that every
determined accepting computation lies below a natural
threshold. \Vacthm, below, shows that
comparing a shortest-path weight against it is enough to
distinguish inhabited, vacuous, and indeterminate languages.

The search returns an accepting computation, which, $A$ being deterministic, we designate by
its sequence of labels (Definition~\prefc{def.satisfiable}).  Such a sequence of type
designators is not yet a \emph{witness}, meaning a sequence of values in $\lang{A}$ (it is a
sort of witness of types); but if the computation is determined, a witness exists.  The theorem concerns existence: no general method
dependably constructs a member of a Boolean combination of types.

\begin{thm}[Habitation Theorem]\label{thm.habitation.reduction}
  Let $A$ be a \scdfa, and let $W^\ast$ be as above.  Computations are those of the graph above, which
  omits the determined-unsatisfiable transitions:
  \begin{enumerate}
  \item $W^\ast=\infty$ \;iff\; $A$ has no accepting computation; then
    $\lang{A}=\emptyset$ \;(\textsc{vacuous}).
  \item If $W^\ast < n$ then $\lang{A}\neq\emptyset$
    \;(\textsc{inhabited}).  A least-weight $q_0\!\rightsquigarrow\!\qgoal$ walk is a determined accepting computation, and among all
    determined accepting computations it uses the fewest transitions.
    Choosing one value from each of its labels yields a shortest certified witness.
  \item If $n\leq W^\ast<\infty$ then $A$ has an accepting computation
    but no determined one: every accepting computation traverses at
    least one indeterminate transition.  The verdict is
    \textsc{indeterminate}.  A least-weight walk has the fewest indeterminate transitions, then the fewest transitions.
  \end{enumerate}
  The three cases are exhaustive and mutually exclusive, and $W^\ast$
  is computable by one shortest-path search in
  $O(m + n\log n)$ time, not counting the $m$ calls to the subtype procedure.
\end{thm}
\begin{proof}
  A $q_0\!\rightsquigarrow\!\qgoal$ walk is a computation from $q_0$ to
  some $f\in F$ followed by the $0$-weight goal edge; such walks
  correspond exactly to accepting computations of $A$.  This correspondence gives (1):
  $W^\ast=\infty$ iff there is no accepting computation, and with no
  accepting computation no sequence is accepted, so $\lang{A}=\emptyset$.
  The converse of the last implication fails: the language of Figure~\ref{fig.odd.even} is empty, yet the automaton has accepting computations
  through indeterminate transitions, so $W^\ast<\infty$ and the verdict is \textsc{indeterminate}.
  The proof uses neither determinism nor completeness, so the theorem holds for every \sfa; we state it for \scdfas,
  the setting of the oracles of Section~\ref{sec.library.testing}.

  For (2) and (3), note every transition weight is $1$ or $n$, so a
  walk of weight less than~$n$ contains no indeterminate transition and is
  therefore determined.  If $W^\ast < n$, a least-weight walk is a
  determined accepting computation $(\typevar_1,\dots,\typevar_k)$;
  each $\sem{\typevar_i}\neq\emptyset$, so picking $s_i\in\sem{\typevar_i}$
  gives $(s_1,\dots,s_k)\in\lang{A}$.  By Lemma~\pref{lem.length.bound},
  if any determined accepting computation exists then $W^\ast < n$;
  conversely we just saw $W^\ast < n$ forces one to exist.  Hence
  case~(2) holds \emph{exactly} when a determined accepting computation
  exists, and then $W^\ast$ equals the minimum number of transitions
  over all such computations, so any witness chosen from the labels
  of the recovered computation is a shortest \emph{certified} witness:
  shortest among those which a determined accepting computation provides.
  A shorter sequence of $\lang{A}$ may exist, accepted only through a
  satisfiable indeterminate transition, but it cannot be certified.

  Case (3) is the complement within $W^\ast<\infty$: an accepting
  computation exists, but no
  determined one does (by the equivalence just shown), so every accepting computation uses an indeterminate
  transition.  We cannot certify inhabitation (no determined accepting
  computation, and an indeterminate transition may be unsatisfiable)
  and cannot certify vacuity (an accepting computation exists, and its
  indeterminate transitions may all be satisfiable); the verdict is
  \textsc{indeterminate}.  Transition weights are positive, so no state repeats in a least-weight walk; by Lemma~\pref{lem.weight.order}, such a walk has the fewest indeterminate
  transitions, then the fewest transitions, although it need not be the shortest.
  The verdict reports the available evidence, not
  the language: with transitions labeled $P$ and $\compl{P}$ from the initial state to two accepting
  states, each indeterminate, the language is inhabited because the two labels cover $\Sigma$,
  yet the search returns \textsc{indeterminate}.  Recognizing every such case would mean reasoning over the Boolean
  combinations of the indeterminate labels, which takes time exponential in their number; the search does not attempt it,
  and reports only what the individual transitions certify.

  Exhaustiveness and exclusivity are immediate, because the three
  predicates~$W^\ast=\infty$,~$W^\ast < n$,~$n\leq W^\ast<\infty$
  partition the possible values of~$W^\ast$.
  Dijkstra's algorithm~\cite{dijkstra1959note} computes
  $W^\ast$ (and the path) in $O(m+n\log n)$ time with Fibonacci heaps~\cite{fredman.tarjan.1987.jacm}.
\end{proof}

The significance of \vacthm is that it
reduces the entire three-valued vacuity question to the computation of
a single quantity, the shortest-path weight $W^*$. The three possible
verdicts (inhabited, vacuous, and indeterminate) arise from
comparing that quantity against a threshold determined by the size of
the automaton. The theorem also yields a shortest determined accepting computation whenever
inhabitation can be certified, making the result useful both for
decision procedures and for the testing applications of
Section~\ref{sec.library.testing}.

Algorithm~\pref{algo.dfa.inhabited} states the procedure of the proof
step by step; it calls the subtype procedure once
per transition.  Our \code{dfa-inhabited?} is built on the same
shortest-path search and returns the three-way verdict; the computation is
read from the path found.

\begin{algorithm}
  \caption{Three-valued vacuity check by shortest path (Habitation Theorem)}
  \label{algo.dfa.inhabited}
  \KwIn{a \scdfa, $A=\jparen{\Sigma,\types,Q,q_0,F,T}$, with $n=\abs{Q}$}
  \KwOut{\textsc{vacuous}; \textsc{inhabited} or \textsc{indeterminate}, with an accepting computation}
  \Begin{
    $E \gets \{(p,q,1) \mid (p,\typevar,q)\in T,\ \code{satisfiable}(\typevar)=\true\}$
    \hspace*{1.2em}$\cup\ \{(p,q,n) \mid (p,\typevar,q)\in T,\ \code{satisfiable}(\typevar)=\code{dont-know}\}$
    \hspace*{1.2em}$\cup\ \{(f,\qgoal,0) \mid f\in F\}$ \css{fresh goal vertex $\qgoal$; $\false$: no edge}
    $(W^\ast, \mathit{path}) \gets \mathit{Dijkstra}(E, q_0, \qgoal)$ \css{$W^\ast=\infty$ if $\qgoal$ is unreachable}
    \uIf{$W^\ast = \infty$}{
      \Return \textsc{vacuous}
    }
    \uElseIf{$W^\ast < n$}{
      \css{$\mathit{path}$ uses only weight-$1$ transitions}
      \Return \textsc{inhabited}, the labels $(\typevar_1,\dots,\typevar_k)$ of $\mathit{path}$
    }
    \Else{
      \Return \textsc{indeterminate}, the labels $(\typevar_1,\dots,\typevar_k)$ of $\mathit{path}$
    }
  }
\end{algorithm}

\begin{rem}[a strong-Kleene reading of the three cases]
  \Vacthm's case split is not merely
  analogous to strong-Kleene three-valued logic~\cite{kleene.1952.metamathematics}; it is that logic,
  restated.  Each transition, $t$, of the search graph has a value,
  $\mathit{status}(t)$, which is \true\ if its weight is $1$ and
  \code{dont-know} if its weight is $n$.  Determined-unsatisfiable
  transitions are not in this graph
  (Remark~\prefc{rem.unsat.harmless}), which fits assigning them
  \false\ and letting \false\ mean ``not an edge here.''  Under
  strong-Kleene semantics, where conjunction is the minimum and disjunction
  the maximum under the order $\false<\code{dont-know}<\true$ (so that
  $\true\vee\code{dont-know}=\true$), let
  $\mathcal{C}$ be the set of walks $c$ from $q_0$ to $\qgoal$ in that
  graph, each $c$ viewed as the set of transitions it uses.  The
  three cases of the theorem are exactly the three possible values of
  $\bigvee\limits_{c\in\mathcal{C}}\bigwedge\limits_{t\in c}\mathit{status}(t)$:
  an outer disjunction over the walks in $\mathcal{C}$ of inner conjunctions,
  each over one walk's own transitions.  A walk's conjunction is
  \true\ exactly when every transition is determined-satisfiable (a
  determined accepting computation), and \code{dont-know} as soon as
  one transition is, since no transition in this graph is ever
  \false.  The outer disjunction is then \true\ if some determined
  accepting computation exists (case~2), \code{dont-know} if an
  accepting computation exists but none is determined (case~3), and
  \false, the empty disjunction, if no accepting computation exists
  at all (case~1).

  The weighting has a reading in the same terms.  Weight $1$ for a
  \true\ transition and $n$ for a \code{dont-know} one makes a shortest
  all-\true\ accepting computation, of weight less than~$n$ by
  Lemma~\pref{lem.length.bound}, strictly cheaper than any computation using even one
  \code{dont-know}\ transition.  A shortest-path search therefore
  always returns a \true-valued computation when one exists, and only
  reports weight $\geq n$ once it must fall back to a
  \code{dont-know}-valued one.  That order is exactly Kleene disjunction's own
  priority, \true\ before \code{dont-know}\ before absence, encoded as
  a minimization objective.  This correspondence is why the reduction works, not
  merely that it does.
\end{rem}

\begin{rem}[the decision engine, not the reduction, is the bottleneck]
  \Vacthm's $O(m+n\log n)$ is the cost of
  the graph search alone.  Classifying each of the $m$ transitions as
  determined-satisfiable or indeterminate costs one call to the host's
  decision engine, its subtype procedure, at some cost $C$ per call that this paper
  leaves unspecified: cheap for a hosted-type test, potentially
  expensive for an opaque predicate (Section~\ref{sec.sets}).
  The reduction adds only $O(m+n\log n)$ on top of the $m$ calls to the decision engine
  any approach, ours included, must pay regardless; it is not itself
  the bottleneck.
\end{rem}

\begin{rem}[a linear two-pass alternative for the binary case]\label{rem.two.pass.linear}
  The two-pass search of Section~\ref{sec.habitation.problem} \emph{can}
  be made to return a shortest determined computation, in $O(n+m)$ (strictly better
  than \vacthm's $O(m+n\log n)$) if its
  first pass is a plain, unweighted breadth-first search restricted to
  the determined-satisfiable subgraph.  By Lemma~\pref{lem.length.bound},
  every all-determined accepting computation lies entirely inside that
  subgraph, so the shortest one this restricted search finds to any
  accepting state is the global minimum over all determined accepting
  computations, exactly what \vacthm
  case~(2) returns, with no weights needed.  A second, plain
  reachability pass over the full graph, run only if the first finds
  nothing, then distinguishes \textsc{indeterminate} from
  \textsc{vacuous}, also in $O(n+m)$.  If that pass is also a breadth-first
  search, it returns the shortest accepting computation, certified or not, which the weighted search does not:
  the weighted search returns a computation with the fewest indeterminate transitions and, among those, the fewest
  transitions (Lemma~\pref{lem.weight.order}).  When the verdict is \textsc{indeterminate}, one more breadth-first search of the
  full graph recovers the shortest candidate in $O(n+m)$.  We nonetheless prefer the single
  weighted search, for two reasons.  First, the treatment of indeterminacy is a choice of weights, made in the one
  function that builds the graph, so the search algorithm is standard, with no knowledge of automata: it can be tested
  on arbitrary graphs, and it is unaffected when the policy changes, for instance to graded costs
  (Section~\ref{sec.habitation.consequences}).  Second, with the weights of \vacthm, it also ranks candidates by
  uncertainty.  By Lemma~\pref{lem.weight.order}, it returns a candidate with the fewest indeterminate transitions and,
  among those, the fewest transitions.  A reader who wants to know whether a real witness exists then has at most one
  satisfiability question to settle per indeterminate transition, and no accepting computation gives a smaller such
  bound.  The second pass of the two-pass search ranks by length alone; a breadth-first search organized in layers
  could rank as ours does, but it would be custom-built.  The linear bound also matters little when subtype
  questions, which can take exponential time (Section~\ref{sec.timeouts}), dominate the cost of the search: the
  $\log n$ factor is then inconsequential.
\end{rem}

\subsection{What the weighted-reachability reduction provides}
\label{sec.habitation.consequences}

Beyond its correctness proof, the reduction in
\vacthm yields structural advantages that
matter in practice, for witness generation, testing, and extensions of
the basic model.

\paragraph{One quantity, one search.}
The entire three-valued decision is the comparison of a single number,
$W^\ast$, against the single threshold, $n$.  There is no case analysis
over which transitions ``really'' exist and no second traversal.

\paragraph{A shortest determined computation at no extra cost.}
Because determined transitions have unit weight, a least-weight
accepting path is a fewest-transition accepting path: what Dijkstra
returns is already a shortest determined accepting computation.  It need not give a shortest
sequence of the language: a shorter
sequence may pass through a transition the subtype procedure cannot certify.  Turning it into concrete values would mean
choosing an inhabitant of each label, a separate step which the search
does not perform and which no general method performs dependably
(Section~\ref{sec.habitation.reduction}).  Such a computation
nevertheless gives the shape of the short failing input that
property-based testing aims to report to a developer
(Section~\ref{sec.library.testing}).

\paragraph{Soundness is robust to a weak subtype procedure.}
A more conservative subtype procedure reclassifies determined transitions as
indeterminate, which can only move a verdict toward \textsc{indeterminate}
and never to the opposite definite verdict.  A satisfiable transition
becoming indeterminate keeps its edge and raises its weight, so
\textsc{inhabited} can become \textsc{indeterminate} but never
\textsc{vacuous}; an unsatisfiable one becoming indeterminate adds an edge
of weight $n$, so \textsc{vacuous} can become \textsc{indeterminate} but
never \textsc{inhabited}.  Such a procedure never makes the
habitation check unsound, only less informative.

\paragraph{The binary case is cheap; the weights are a choice.}
With only two weight classes, $W^\ast<n$ versus $W^\ast\geq n$ can be
decided by one breadth-first search of the determined subgraph
(returning a shortest determined computation) and, on failure, one of the full
graph: $O(m+n)$, as stated in Remark~\pref{rem.two.pass.linear}, which also gives the reasons for the
weighted search.  The weights can be graded: give each indeterminate
transition $t$ its own cost $c(t)\geq n$, for instance $n$ times the number of distinct opaque predicates in its
label, so that \code{(and (satisfies f) (satisfies g))} costs more than \code{(satisfies f)}.  The same test
and the same proof still hold, because by
Lemma~\pref{lem.length.bound} a single indeterminate transition still
outweighs any determined computation.  Costs must be additive per transition, as Dijkstra's algorithm
requires; a cost on the whole path, such as the number of distinct predicates it uses, is outside its scope.

\paragraph{An under-/over-approximation reading.}
Let $\Astar$ keep only the determined-satisfiable transitions of $A$
and $\Aover$ keep the determined-satisfiable and indeterminate ones.
Then $\lang{\Astar}\subseteq\lang{A}\subseteq\lang{\Aover}$: $\Astar$
under-approximates and $\Aover$ over-approximates the language.
\Vacthm is exactly the simultaneous
evaluation of both bounds by one search:~$W^\ast < n$ witnesses
$\lang{\Astar}\neq\emptyset$, $W^\ast=\infty$ witnesses
$\lang{\Aover}=\emptyset$, and the gap between the two,
$n\leq W^\ast<\infty$, is the region where the semi-Boolean predicate's
third value propagates to the language.  Both bounds are relative to the subtype procedure: a more precise
procedure proves more transitions satisfiable or unsatisfiable, and the gap shrinks.

The pair $\Astar$ and $\Aover$ are the \emph{must} and \emph{may}
approximations familiar from three-valued abstract interpretation, in which
Kleene's three-valued logic abstracts the Booleans, as in
TVLA~\cite{sagiv-reps-wilhelm-toplas-2002}; since determined-unsatisfiable
transitions are pruned, $\Aover$ has the same language as $A$.
The same pair appears in the \emph{modal transition systems} of
Larsen and Thomsen~\cite{larsen-thomsen-1988-modal}, whose transitions are
either \emph{must} or \emph{may}, and in the three-valued model checking
built on them~\cite{bruns-godefroid-1999,godefroid-huth-jagadeesan-2001}:
reachability is \emph{true} if a path of must transitions exists, \emph{false}
if no path of may transitions exists, and \emph{maybe} otherwise.  Read
that way, \vacthm is this familiar three-valued reachability verdict,
computed by one weighted search instead of two.  The difference lies in where the
distinction comes from.  In a modal transition system, each transition is
declared must or may by whoever builds it.  Here the status of a
transition is not stored but derived: it is the three-valued answer of the subtype procedure to
the satisfiability of its label, and it can change when the program's types change
(Section~\ref{sec.sources.indeterminacy}), or when the subtype procedure is changed.  We therefore claim no new three-valued reachability
result, but only that it applies to symbolic automata whose labels are
types, together with the weights and the cost analysis above.

\paragraph{A well-known algorithm is easier to trust, and to understand, than a custom-built one.}
The weighted-reachability idea itself predates this theorem.  Both our Scala and our Clojure implementations
first searched with ad hoc code: Scala with a hand-written Bellman--Ford~\cite{bellman.1958.routing}, which assumes
nothing about the sign of a weight although every weight here is non-negative, and Clojure with a hand-written path
enumerator called twice, once disallowing and once allowing indeterminate labels, exactly the two-pass attack above.
Replacing each by a single standard Dijkstra search removed defects of the ad hoc versions, and left a search which is
independently unit-tested and decoupled from any automaton-specific code.  Reducing the problem to a well-known,
independently specifiable algorithm made the search verifiable in a way neither custom-built version had been.  A
reader who knows Dijkstra's algorithm need only check the encoding (the weights and the goal vertex), rather than
verify an ad hoc procedure.

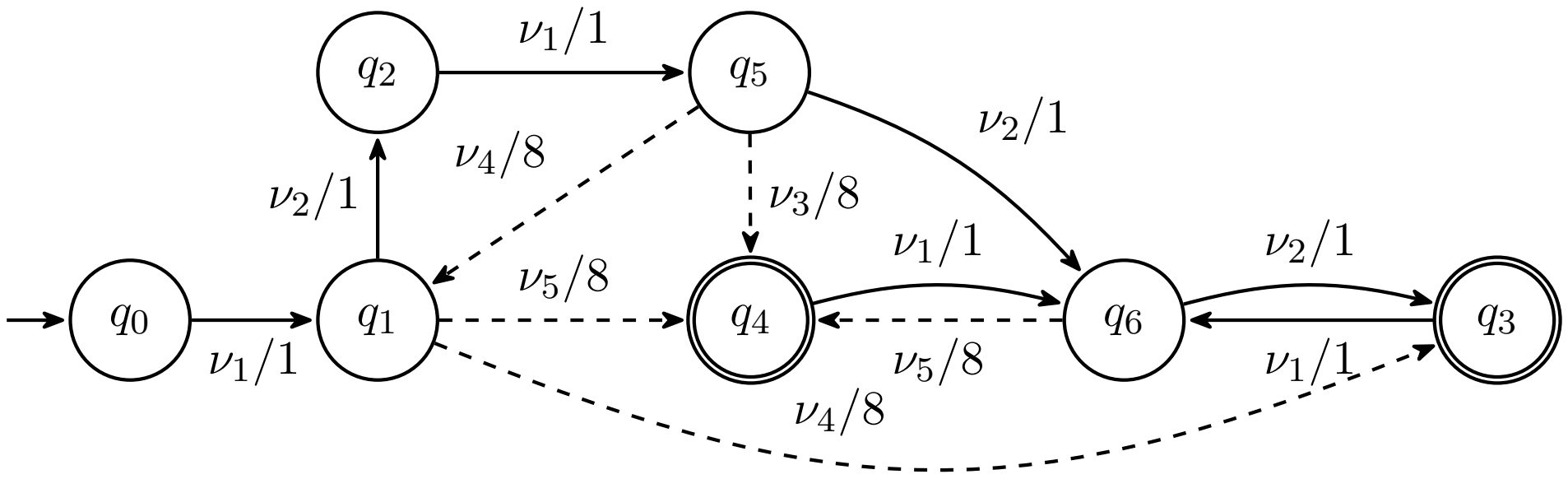
\begin{figure}
\begin{tikzpicture}[automaton, auto, thick]
  \node[state,initial,rounded rectangle] (0) {$q_0$};
  \node[state,rounded rectangle] (1) [right=10mm of 0] {$q_1$};
  \node[state,accepting,rounded rectangle] (4) [right=20mm of 1] {$q_4$};
  \node[state,rounded rectangle] (6) [right=20mm of 4] {$q_6$};
  \node[state,accepting,rounded rectangle] (3) [right=20mm of 6] {$q_3$};
  \node[state,rounded rectangle] (2) [above=10mm of 1] {$q_2$};
  \node[state,rounded rectangle] (5) [right=20mm of 2] {$q_5$};
  \path[->] (0) edge[swap] node {$\typevar_1/1$} (1);
  \path[->] (1) edge[out=-22,in=-158,looseness=1.15,dashed] node[pos=.32] {$\typevar_4/8$} (3);
  \path[->] (1) edge[dashed] node {$\typevar_5/8$} (4);
  \path[->] (1) edge node {$\typevar_2/1$} (2);
  \path[->] (2) edge node {$\typevar_1/1$} (5);
  \path[->] (3) edge node {$\typevar_1/1$} (6);
  \path[->] (4) edge[bend left=15] node {$\typevar_1/1$} (6);
  \path[->] (5) edge[swap, dashed] node {$\typevar_4/8$} (1);
  \path[->] (5) edge[bend left=15] node {$\typevar_2/1$} (6);
  \path[->] (5) edge[dashed] node {$\typevar_3/8$} (4);
  \path[->] (6) edge[bend left=15] node {$\typevar_2/1$} (3);
  \path[->] (6) edge[dashed] node {$\typevar_5/8$} (4);
  \path[use as bounding box] (0.west)++(-6mm,0) (3.east) (2.north)++(0,5mm) (1.south)++(0,-8mm);
\end{tikzpicture}
\vspace*{-3mm}
\caption{A \scdfa as a Dijkstra-compatible weighted graph.  Solid edges
  (weight $1$) are determined-satisfiable; dashed edges (weight $n=8$)
  are indeterminate.  The sink state and its incoming edges are omitted, but the sink is counted in $n$.}
\label{fig.sdfa.dijkstra}
\end{figure}

\begin{exa}[verdicts of the Habitation Theorem on a weighted graph]\label{exa.habitation}
Consider the \scdfa of Figure~\ref{fig.sdfa.dijkstra} ($n=8$, counting the sink state, which the figure omits).  Solid arrows are
determined-satisfiable (weight $1$), dashed arrows are indeterminate
(weight $8$); $\typevar_3,\typevar_4,\typevar_5$ are indeterminate.

The accepting state $q_3$ is reached by the determined computation
$(\typevar_1,\typevar_2,\typevar_1,\typevar_2,\typevar_2)$ of weight
$5 < n$, so $W^\ast=5$ and the language is \textsc{inhabited} with a
witness of length $5$.  Now consider the same graph with $q_4$ as the
only accepting state.  Every edge into $q_4$ is indeterminate, so no
determined computation reaches it.
The two cheapest routes are $(\typevar_1,\typevar_5)$, of weight
$9\geq n$, and $(\typevar_1,\typevar_2,\typevar_1,\typevar_3)$, of
weight $11$, so $W^\ast=9$ and the verdict is \textsc{indeterminate}.  The weight-$9$
computation may in fact be unsatisfiable (by Definition~\pref{def.determined.trans}
we cannot tell), which is precisely why the verdict is
\textsc{indeterminate} rather than \textsc{inhabited}.
\end{exa}

\section{Testing Symbolic Automata Libraries by Differential Oracles}
\label{sec.library.testing}

Sections~\ref{sec.symbolic.finite.automata} and~\ref{sec.habitation} developed the
symbolic-automata theory behind this paper's three-valued vacuity check; we now return to the
practical setting that motivated it.  Every testing oracle in this section reduces a
language-equivalence question to a vacuity question, and so depends on \vacthm.  We explain
how, and what kinds of defects the resulting oracles can and cannot detect.  The section also
describes how the random automata that feed the oracles are generated, and compares generators
(Sections~\ref{sec.rand.sdfa} to~\ref{sec.rand.comparison}).

The three implementations of the same theory (Section~\ref{sec.motivation}) are redundant by design, and the
testing question is how to turn that redundancy into evidence of correctness.

A test \emph{oracle} is the part of a test that decides whether an
observed output is correct.  It can be the expected value in a hand-written
assertion, a trusted reference implementation, or an invariant that the
output must satisfy~\cite{barr.2015.oracle}.  For randomly generated
input, an expected value can in general not be written down in advance, so the
oracle is typically an invariant, as in property-based
testing~\cite{10.1145/263244.263267}, of which
QuickCheck~\cite{10.1145/351240.351266} is the best-known tool.  This
section describes two
oracles of increasing power.  The weaker, Oracle~R, a round-trip equivalence
check on a single implementation, is a smoke test;
we describe what it can and cannot tell us, and
show that the bugs it misses are found by pinning each operation to its
specification (Oracle~S).  Comparing the three implementations against one
another is a third, stronger check that we have so far performed only
by inspection; Section~\ref{sec.conclusion} proposes automating it.

\subsection{Equivalence through the difference automaton}
\label{sec.diff.automaton}

The testing methodology developed in this section is concerned with
language equivalence: whether two independently constructed symbolic
automata accept the same language.
\Vacthm, however, answers a vacuity
question rather than an equivalence question.
The XOR Criterion (Proposition~\pref{prop.xor}) links those two
viewpoints.  It reduces equivalence to vacuity and therefore allows
every oracle in this section to reuse the machinery developed in
Section~\ref{sec.habitation}.

Every oracle below rests on the same identity.

\begin{prop}[XOR Criterion]\label{prop.xor}
  Let $A$ and $B$ be \scdfas.  Then
  $\lang{A}=\lang{B} \iff \lang{A}\oplus\lang{B}=\emptyset$.
\end{prop}
\begin{proof}
  \begin{align*}
    &\lang{A}=\lang{B}\\
    &\iff \jparen{\lang{A}\subseteq\lang{B}} \wedge \jparen{\lang{B}\subseteq\lang{A}}\\
    &\iff \jparen{\lang{A}\cap\compl{\lang{B}}=\emptyset} \wedge \jparen{\lang{B}\cap\compl{\lang{A}}=\emptyset}\\
    &\iff \jparen{\lang{A}\cap\compl{\lang{B}}} \cup \jparen{\lang{B}\cap\compl{\lang{A}}} = \emptyset
      &&\text{a union is empty iff both parts are}\\
    &\iff \lang{A}\oplus\lang{B}=\emptyset \qquad\qedhere
  \end{align*}
\end{proof}

\begin{exa}
  Let $A$ and $B$ be the \scdfas\ of the RTEs, $r_A=\singleton{\code{Long}}^{*}$ and
  $r_B=\singleton{\code{Long}\cup\code{Double}}^{*}$.  Then $\lang{A}$ is the set
  of sequences of \code{Long} values, and $\lang{B}$ is the set of sequences in which every element
  belongs to the type $\code{Long}\cup\code{Double}$.  The difference automaton, $A\oplus B$, accepts
  the language of
  $\jparen{r_A\reand\renot{r_B}}\reor\jparen{r_B\reand\renot{r_A}}$.  Because $\lang{A}\subseteq\lang{B}$,
  the language of $r_A\reand\renot{r_B}$ is empty, and thus the difference automaton accepts the language of
  $r_B\reand\renot{r_A}$: the set of sequences in $\lang{B}$ that contain at least one \code{Double}.
  This set is not empty, so $\lang{A}\neq\lang{B}$ by
  the XOR Criterion (Proposition~\pref{prop.xor}).  A shortest sequence in it has a single \code{Double}, for example
  $(1.0)$: it is a witness chosen from the computation which the habitation check of \vacthm\
  returns for the difference automaton, and it is a counterexample to the claimed equality, since $B$ accepts it and $A$
  does not.
\end{exa}

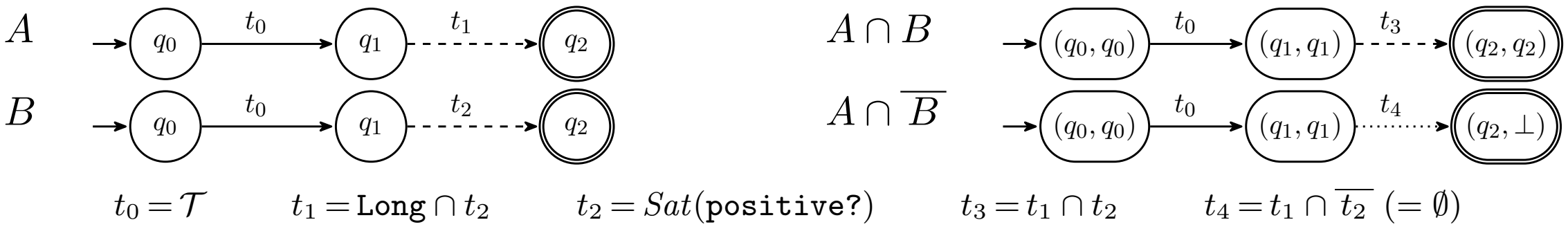
\begin{figure}[t]
  \centering
  \begin{tabular}{@{}ll@{\hspace{5em}}ll@{}}
  $A$ & \scalebox{0.7}{\begin{tikzpicture}[>=latex,line join=bevel,automaton, auto, thick, baseline=(current bounding box.center)]
\node (q1) at (99.4bp,14.4bp) [draw,rectangle,state,rounded rectangle] {$q_{1}$};
  \node (q2) at (179.0bp,14.4bp) [draw,rectangle,state,rounded rectangle,accepting] {$q_{2}$};
  \node (q0) at (19.8bp,14.4bp) [draw,rectangle,state,rounded rectangle,initial] {$q_{0}$};
  \draw [->,dashed] (q1) ..controls (127.98bp,14.4bp) and (138.03bp,14.4bp)  .. node {$t_{1}$} (q2);
  \draw [->] (q0) ..controls (48.376bp,14.4bp) and (58.433bp,14.4bp)  .. node {$t_{0}$} (q1);
\end{tikzpicture}} &
  $A\cap B$ & \scalebox{0.7}{\begin{tikzpicture}[>=latex,line join=bevel,automaton, auto, thick, baseline=(current bounding box.center)]
\node (q8) at (179.0bp,14.4bp) [draw,rectangle,state,rounded rectangle,accepting] {$(q_{2},q_{2})$};
  \node (q4) at (99.4bp,14.4bp) [draw,rectangle,state,rounded rectangle] {$(q_{1},q_{1})$};
  \node (q0) at (19.8bp,14.4bp) [draw,rectangle,state,rounded rectangle,initial] {$(q_{0},q_{0})$};
  \draw [->,dashed] (q4) ..controls (127.98bp,14.4bp) and (138.03bp,14.4bp)  .. node {$t_{3}$} (q8);
  \draw [->] (q0) ..controls (48.376bp,14.4bp) and (58.433bp,14.4bp)  .. node {$t_{0}$} (q4);
\end{tikzpicture}}\\[1mm]
  $B$ & \scalebox{0.7}{\begin{tikzpicture}[>=latex,line join=bevel,automaton, auto, thick, baseline=(current bounding box.center)]
\node (q1) at (99.4bp,14.4bp) [draw,rectangle,state,rounded rectangle] {$q_{1}$};
  \node (q2) at (179.0bp,14.4bp) [draw,rectangle,state,rounded rectangle,accepting] {$q_{2}$};
  \node (q0) at (19.8bp,14.4bp) [draw,rectangle,state,rounded rectangle,initial] {$q_{0}$};
  \draw [->,dashed] (q1) ..controls (127.98bp,14.4bp) and (138.03bp,14.4bp)  .. node {$t_{2}$} (q2);
  \draw [->] (q0) ..controls (48.376bp,14.4bp) and (58.433bp,14.4bp)  .. node {$t_{0}$} (q1);
\end{tikzpicture}} &
  $A\cap \compl{B}$ & \scalebox{0.7}{\begin{tikzpicture}[>=latex,line join=bevel,automaton, auto, thick, baseline=(current bounding box.center)]
\node (q8) at (179.0bp,14.4bp) [draw,rectangle,state,rounded rectangle,accepting] {$(q_{2},\bot)$};
  \node (q4) at (99.4bp,14.4bp) [draw,rectangle,state,rounded rectangle] {$(q_{1},q_{1})$};
  \node (q0) at (19.8bp,14.4bp) [draw,rectangle,state,rounded rectangle,initial] {$(q_{0},q_{0})$};
  \draw [->,dotted] (q4) ..controls (127.98bp,14.4bp) and (138.03bp,14.4bp)  .. node {$t_{4}$} (q8);
  \draw [->] (q0) ..controls (48.376bp,14.4bp) and (58.433bp,14.4bp)  .. node {$t_{0}$} (q4);
\end{tikzpicture}}
  \end{tabular}
{\footnotesize
\[
\begin{array}{r@{\,=\,}l@{\hspace{2.5em}}r@{\,=\,}l@{\hspace{2.5em}}r@{\,=\,}l@{\hspace{2.5em}}r@{\,=\,}l@{\hspace{2.5em}}r@{\,=\,}l}
  t_0 & \tyuniv & t_1 & \code{Long}\cap t_2 & t_2 & \Sat{\code{positive?}} & t_3 & t_1\cap t_2 & t_4 & t_1\cap\compl{t_2}\;(=\emptyset)
\end{array}
\]}
\vspace*{-4mm}
  \caption{\scdfas $A$ and $B$, with $A\cap B$ and $A\cap\compl{B}$.  The
    habitation of $\lang{A\cap B}$ is indeterminate (its only accepting
    computation uses $t_3$, which is indeterminate), while $\lang{A\cap\compl{B}}$
    is empty: the only transition into its accepting state, $t_4$ (dotted), designates the empty type.}
  \label{fig.strange.overlap}
\end{figure}

Given a \scdfa for $\lang{A}\oplus\lang{B}$, its vacuity is decided
(or found indeterminate) by \vacthm.  Under
semi-Boolean predicates ``$\lang{A}\oplus\lang{B}$ is empty'' is
itself sometimes only \textsc{indeterminate}; an oracle may then
conclude nothing, but it must never report a spurious disagreement.
Figure~\ref{fig.strange.overlap} shows such a pair.

\subsection{Oracle R: round-trip equivalence}
\label{sec.oracle.roundtrip}

Oracle~R exercises one implementation end to end, using property-based
testing~\cite{10.1145/263244.263267,10.1145/351240.351266}: rather than
hard-coded cases it asserts an invariant on randomly generated input.
The invariant is that a round trip between an RTE and a \scdfa
preserves the language.  The scheme is the same in all three
libraries, but the tests instantiate it differently, and the
differences matter for what each can find (Table~\ref{tab.oracle.a.variants}).

The Clojure test starts from a generated \scdfa, and has five steps.

\begin{enumerate}
\item Generate a \scdfa, $A$, with \code{path-seeded} and \code{minimize} (Section~\ref{sec.rand.sdfa}).
\item Extract an RTE, $r$, from $A$ with \code{dfa-to-rte}~\cite[Sec~2.4.2]{10.5555/1629683}, eliminating at each
  step the state of least weight (the heuristic of Delgado and Morais~\cite{10.1007/978-3-540-30500-2_31}).
\item Rebuild a \scdfa, $B$, from $r$ with \code{rte-to-dfa} (Section~\ref{sec.brzozowski.construction}).
\item Form the difference \scdfa, $A\oplus B$, with \code{synchronized-xor}~\cite{newton.19.els}, the product
  construction~\cite{Hopcroft:2006:IAT:1196416} whose states are pairs and whose accepting pairs have~exactly~one~\mbox{accepting}~component.
  Since $A$ and $B$ are complete, each sequence has exactly one run in each, so the product has language $\lang{A}\oplus\lang{B}$.
\item Assert $\lang{A\oplus B}=\emptyset$, with \code{dfa-vacuous?}, which uses \code{dfa-inhabited?} (Section~\ref{sec.habitation}).
\end{enumerate}

The Scala and Python tests start from a generated RTE, $r_1$, instead.
They build a \scdfa, $A$, from $r_1$ with \code{rte-to-dfa} and extract an
RTE, $r_2$, from $A$ with \code{dfa-to-rte}.  They form the difference as the
RTE $r_1\oplus r_2$, not with \code{synchronized-xor}, and check its vacuity
(of its \scdfa) as in step~5.

\begin{table}
  \centering
  \caption{The three instances of Oracle~R.  ``Size'' is the number of
    generated inputs in one run of the test.  An indeterminate final verdict
    is treated as a pass in all three, since it establishes no disagreement.}
  \label{tab.oracle.a.variants}
  \small
  \begin{tabular}{lllll}
    \hline
    library & starts from (generator) & difference & indeterminate & size \\
    \hline
    Clojure & \scdfa (\code{path-seeded}, minimized) & \code{synchronized-xor} & pass & $44$ \\
    Scala   & RTE (totally balanced, depth $1$--$3$) & RTE \code{Xor} & pass & $78$ \\
    Python  & RTE (uniform, depth $3$) & RTE \code{Xor} & pass & $100$ \\
    \hline
  \end{tabular}
\end{table}

If the final check reports the difference \emph{inhabited}, some function in
the pipeline is wrong, and the computation which the habitation check returns
(\vacthm) describes a failing input.  The
Scala and Python tests print the path found; the Clojure test reports
the extracted RTE.  The Scala and Python variants do not exercise \code{minimize}.

Oracle~R is a smoke\footnote{The term
\emph{smoke test} may be unfamiliar jargon.  Some call such tests
\emph{pipe-cleaning} tests, evoking the image of pushing water through all
the pipes of a system to find blockages and leaks.} test~\cite{mcconnell.1996.rapid}: automatic, usually cheap (a few samples are not, see
Section~\ref{sec.timeouts}), and exercising the whole
pipeline at once.  A pass shows only that the pipeline is self-consistent.  Its inputs are
limited to what the generator can reach (see \code{path-seeded} in
Section~\ref{sec.rand.sdfa}), and the automaton products it uses are tested
separately, by Oracle~S.

\subsection{Oracle S: operations against their specification}
\label{sec.oracle.spec}

Oracle~S tests each Boolean operation of the library directly against its definition,
without a round trip.  Unlike a round trip, it reveals an operation whose product automaton is missing
accepting computations, and it does not depend on \code{dfa-to-rte}.  For a fixed, deliberately adversarial
corpus of RTEs, $r_1,\ldots,r_m$, and a fixed corpus, $\mathscr{C}$, of sequences, and for each
Boolean operation $\mathit{op}\in\{\cup,\cap,\oplus,\setminus,\ldots\}$, it checks the pointwise
identity
\begin{equation}\label{eq.oracle.b}
  \mathit{simulate}\jparen{\mathit{op}(A_i,A_j),\,s}
  \;=\;
  \mathit{op_{\mathbb B}}\jparen{\mathit{simulate}(A_i,s),\,\mathit{simulate}(A_j,s)}
\end{equation}
for all $i$, $j$, and $s\in\mathscr{C}$, where
$A_i=\code{rte-to-dfa}(r_i)$ and $\mathit{op_{\mathbb B}}$ is the
corresponding Boolean connective on the two membership verdicts.
For example, let $r_1=\singleton{\code{Long}}^{*}$, $r_2=\singleton{\code{Long}}$, and
$\mathit{op}=\setminus$ (and-not).  The sequence $s=(2,3)$ is in $\lang{r_1}$ and not
in $\lang{r_2}$, so $\mathit{simulate}(A_1,s)=\true$,
$\mathit{simulate}(A_2,s)=\false$, so that $\mathit{op_{\mathbb B}}(\true,\false)=\true$.
Hence the product automaton for $A_1\setminus A_2$ must accept $s$, otherwise the oracle
reports the disagreement.

All three libraries run Oracle~S on six operations (union, intersection, XOR, and-not, nand,
and nor), over all ordered pairs of expressions and all sequences of the corpora.  The Scala
and Clojure tests share corpora of $20$ distinct expressions and $25$ sequences, up to the
names of the host types; the Python test has $19$ expressions and $17$ sequences.  Each test
trims the operands before applying the operation, which therefore has to complete them.

\subsection{Findings}
\label{sec.findings}

The two oracles differ not only in how they test the implementations
but also in the kinds of defects they are capable of exposing.
Oracle~R primarily tests the internal consistency of a single
implementation, whereas Oracle~S ties each operation directly to its
specification.  The findings below show the consequences of
that difference: some defects are visible to both
oracles, while others stay hidden until the stronger oracle runs.

\paragraph{Nondeterminism from \code{path-seeded} (Oracle~R)}
Oracle~R found one defect by itself, in the generator and not in a library:
\code{path-seeded} generated transitions without guaranteeing disjointness, violating
determinism.  It was a property-based-testing catch, and it is why
Algorithm~\pref{algo.rand.dfa} enforces local determinism at each state by construction.

\paragraph{The \code{complete} function in one implementation of three (found by Oracle~S)}
\code{complete} makes a \scdfa complete by adding a sink state transition
to each state, labeled by the complement of the union of
that state's existing outgoing labels (Proposition~\prefc{def.sink}).
The Scala implementation enumerated the states to repair by grouping
the \emph{transition} relation by source~\cite{scala-rte.complete.bug};
a state with no outgoing
transition is absent from that grouping, is never repaired, and remains
incomplete.  Clojure and Python enumerate the
\emph{state set} and are unaffected
(Table~\ref{tab.complete.bug}; Clojure
\cite[\code{src/xym/xymbolyco.clj}, lines 581--617]{clojure-rte.lmcs}, Python
\cite[\code{pyrte/rte/xymbolyco.py}, lines 258--302]{python-rte.lmcs}).

\begin{table}
  \centering
  \caption{The \code{complete} defect across implementations.}
  \label{tab.complete.bug}
  \begin{tabular}{lll}
    \hline
    implementation & states to repair enumerated by & out-degree-$0$ state \\
    \hline
    Clojure    & state set        & repaired \\
    Python     & state set        & repaired \\
    Scala      & transitions grouped by source & \textbf{missed} \\
    \hline
  \end{tabular}
\end{table}

On a \scdfa considered alone the omission is harmless: an out-degree-0
non-accepting state behaves as a non-accepting sink.  However,
\code{synchronized-xor} assumes both operands are complete; for a
product state $\jparen{q_1,q_2}$ it intersects the outgoing labels of
$q_1$ and $q_2$, so if $q_1$ has none, every product state
$\jparen{q_1,\cdot}$ is a dead end and whole families of computations
vanish from the difference automaton.  This loss is exactly the kind of
bug Oracle~R cannot see: the difference automaton only \emph{shrinks},
and for two equal languages the correct difference is already empty.
Oracle~S caught it, with the minimal counterexample
$r_1=\singleton{\code{Int}}^{*}$, $r_2=\renot{\singleton{\code{(=\,1)}}}\reand\singleton{\code{Int}}$,
$s=(2,3,4)$: here $s\in\lang{r_1}$, $s\notin\lang{r_2}$, so
$\mathit{simulate}(A_1\cup A_2,s)$ must be true, but the
union returned false.  The \code{complete} function had left both
operands, $A_1$ and~$A_2$, incomplete.  Having found this bug, we
compared the three \code{complete} routines by reading them side by
side, which is what Table~\ref{tab.complete.bug} records; that
comparison was done by hand, not by an automated oracle, and
Section~\ref{sec.conclusion} proposes automating it.  A companion defect
in the same construction, exit-value arbitration reading the state
identifiers of the \emph{pre}-completion operands, was found and fixed
at the same time.

\paragraph{A confidence result, not a bug count.}
Run on the mature libraries, Oracle~R discovered no further
discrepancy.  The large run of
Table~\ref{tab.oracle.a.by.generator}, with up to $49$ states and seven generators, passed the round trip in
every one of its \lmcsOracleCompleted\ completed samples.  A longer run is costly, because a rare sample takes
minutes or never finishes (Section~\ref{sec.timeouts}); each stage therefore runs under a time limit, and a
sample which exceeds it is recorded as such, never as a pass.  Each run of the Clojure test round-trips $44$ freshly
generated \scdfas, of $2$ to $9$ states, and the test has been run many
times during routine development testing without a new issue.  We read the
absence of a discrepancy as
what it is: evidence, but not proof, that the round trip is self-consistent on the
inputs the generator can reach, bounded by what a smoke test can
see.  It is weaker evidence that the libraries are correct, since the library
defects that did surface required an oracle that bypasses the round
trip (Oracle~S).

\paragraph{A limit of both oracles: the meaning of a type.}
Everything above assumes that the subtype procedure, which decides whether two
labels designate the same set of values, is itself sound; a verdict is only as
trustworthy as the answers of that procedure.  Oracles~R and~S cannot test the assumption.
Both compare two constructions which share the same reading of a type
designator, so a mistake in that reading is made on both sides of the comparison
and cancels.  The type layer is tested separately: by comparing the canonical form of a
type with the proof that two types are equivalent, and by asking whether a random value
belongs to a type and to its canonical form.  Neither check is a proof.  We therefore
claim our results relative to a subtype procedure which has been tested in part, not proven.

\subsection{A second application: dead-code detection}
\label{sec.dead.code}

\Vacthm\ also arises outside testing.  Dead-code detection in pattern-dispatch macros
reduces to the same three-valued vacuity question, and so relies on the same
shortest-path construction.  The example below is purely structural;
Section~\ref{sec.dead.code.types} reintroduces types, which make the three-way verdict
essential, because reachability then depends on subtype questions that may yield
\code{dont-know}.

The dispatch-macro scenario that opened this paper
(Section~\ref{sec.motivation}) is real, working code, not a hypothetical: our
Clojure implementation's \code{dsdefn} macro~\cite[\textcolor{code}{\texttt{src/rte/case.clj}}]{newton.reclojure.2025,clojure-rte.lmcs} (one
of several variants in the same family, all sharing this
mechanism) takes several \code{(pattern, body)} clauses and warns, at
macro-expansion time, about any clause no call can ever reach.  The
mechanism is \vacthm\ itself, not an independent reimplementation of the
idea.  First, at macro-expansion time, \ie\ at compile time, the patterns of the clauses are unioned into one \scdfa, and each
accepting state is tagged with the clause it belongs to (\code{clauses-to-dfa}).
Second, one Dijkstra search runs from the initial state, with exactly the
weights of this paper, $1$ for determined-satisfiable transitions and $n$ for
indeterminate ones, and finds for every tag the shortest accepting
computation that reaches it (\code{find-spanning-map}).  A clause with no entry
in the resulting map has no accepting computation at all: it is case~(1) of
\vacthm, and only such clauses are flagged.  A clause reachable only through an indeterminate
transition is not flagged: the macro cannot tell whether it is dead.  For example, Figure~\ref{fig.dsdefn.classify} (upper) shows a \code{dsdefn} with four clauses.
\begin{figure}[t]
\begin{lstlisting}[style=lisp,numbers=none,upquote=false,basicstyle=\footnotesize\ttfamily,aboveskip=0pt,belowskip=0pt]
(dsdefn f
  ([[a b] c d] 12)
  ([a [b c] d] 13)
  ([a b [c d]] 14)
  ([[a b] c [d]] (println "4th clause") 15))
;; Throws no exception, but prints to *err*: Unreachable code: ((println "4th clause") 15)
\end{lstlisting}
\vspace*{2mm}
\begin{lstlisting}[style=lisp,numbers=none,upquote=false,basicstyle=\footnotesize\ttfamily,aboveskip=0pt,belowskip=0pt]
(defn classify [& args]
  (destructuring-case args
    [[a b]      {a Long, b Long}]               :two-integers
    [[a [b]]    {a Long, b String}]             :integer-then-string
    [[a b]      {a (satisfies even?), b Long}]  :even-then-integer
    [[a b]      {a (and Long String)}]          :impossible
    [[a & more] {a String}]                     :string-first))
;; Throws no exception, but prints to *err*: Unreachable code: :impossible
\end{lstlisting}
\vspace*{-2mm}
\caption{(Upper) A \code{dsdefn} with four clauses; the 4th cannot be reached.  (Lower) The function \code{classify} extended with a clause which is dead by type reasoning (the 4th) and one which only looks dead (the 3rd).}
\label{fig.dsdefn.classify}
\end{figure}
The fourth clause's pattern is syntactically distinct from the three
before it, yet it can never be reached.  Its third position, \code{[d]}, matches
only a one-element sequence, while the first clause leaves its own third
position, \code{d}, unconstrained.  Every call that the fourth clause could
match is therefore matched by the first clause already.  The fourth clause
is subsumed by the first, not merely repeated by it, which is a
different question from syntactic equality and one only the
automaton answers correctly.  We confirmed this against
\code{find-spanning-map}, not by inspection: of the four
clauses, exactly the fourth is unreachable.

\subsection{Dead-code detection with types}
\label{sec.dead.code.types}

The \code{dsdefn} example of Section~\ref{sec.dead.code} is purely structural: its patterns
declare no types, and its dead clause is dead because of pattern shape alone.  Types bring in
the subtype procedure.  Reachability may now depend on subtype and inhabitation
questions that may yield \code{dont-know}, and the theorem's three-way verdict distinguishes
provably unreachable code from code whose reachability remains indeterminate.

We extend the \code{classify} function of Section~\ref{sec.motivation}
with two more clauses, as in Figure~\ref{fig.dsdefn.classify} (lower); at
macro-expansion time the macro then prints only the warning
\code{Unreachable code: :impossible}.

\emph{A clause dead by type reasoning.}  The \code{:impossible} clause, the fourth of \code{classify}, requires
\code{a} to be both a \code{Long} and a \code{String}.  These classes
are disjoint, so the procedure proves the label unsatisfiable, the clause has
no accepting computation (case~1 of
\vacthm), and the macro warns.

\emph{A clause that looks dead but is not.}  The \code{:even-then-integer} clause, the third, appears
to be shadowed by the first: \code{(classify 4 5)} returns
\code{:two-integers}, since every \code{Long} is caught by the first
clause.  But \code{even?} also accepts Clojure's arbitrary-precision
integers, which are not \code{Long}, and \code{(classify 4N 5)}
returns \code{:even-then-integer}.  The procedure cannot see into
\code{even?}, so every computation reaching the third clause passes
through an indeterminate transition (case~3), and the macro says
nothing.  This silence is the sound-for-warnings policy of
Section~\ref{sec.dead.code} at work: a two-valued checker, which treats
``no witness found'' as ``dead'', warns that the third clause is dead
although it is live.

Our Scala implementation offers the identical check, computed by the same
underlying machinery, but delivered differently.  Figure~\ref{fig.classify.scala} shows \code{classify}
again, with \code{rteIfThenElse}.
\begin{figure}[t]
\begin{lstlisting}[style=myScalastyle,numbers=none,frame=single,basicstyle={\fontsize{8.1}{9.7}\selectfont\ttfamily},aboveskip=0pt,belowskip=0pt]
val int    = SAtomic(classOf[Int])
val str    = SAtomic(classOf[String])
val even   = SSatisfies(isEven, "even")
val oneStr = SSatisfies(isOneString, "one-string-seq")
val classify = rteIfThenElse(Seq(
    Cat(int, int)              -> (() => "two-integers"),
    Cat(int, oneStr)           -> (() => "integer-then-string"),
    Cat(even, int)             -> (() => "even-then-integer"),
    Cat(SAnd(int, str), Sigma) -> (() => "impossible"),
    Cat(str, Star(Sigma))      -> (() => "string-first")),
  () => "no match",
  handleUnreachable = rte => println(s"Unreachable: $rte"))
\end{lstlisting}
\vspace*{-2mm}
\caption{The function \code{classify} in Scala, with \code{rteIfThenElse}.}
\label{fig.classify.scala}
\end{figure}
The Scala version differs from the Clojure version in four ways.  First,
patterns are built from constructors rather than written as lambda lists, so
no variables are bound and a clause body cannot refer to \code{a} or
\code{b}.  Second, the nested \code{[b]} of the second clause has no pattern
syntax and must be written as a hand-coded predicate, \code{isOneString}.
Third, the diagnostic appears when \code{rteIfThenElse} builds the dispatcher, at
ordinary run time, and only if the caller supplies a callback.  Fourth, the
diagnostic names the RTE the library built, a representation the user did not write, instead of a
source position.  The verdicts are the same, as explained above for the
Clojure version: only the fourth clause
is reported, and \code{List(BigInt(4), 5)} reaches the third.

In contrast with the corresponding Clojure macro, which reports the warning with file,
line, and column of its call, the Scala version has
no compile-time diagnostic, because
\code{rteIfThenElse} is a plain library function rather than a Scala
macro.  We have not written such a macro: our team lacks expertise in Scala
metaprogramming, and the Scala macro interface changed drastically, from Scala~2 to
Scala~3, while \code{scala-rte} was being developed.

Whichever host delivers it, the diagnostic is a warning, never an error.
Raising an exception would abort compilation of the whole file over what is
meant to be advisory.  And, given a sound subtype procedure, the check never accuses reachable code
of being dead.  Should the procedure be wrong, a false positive would cost only a nuisance warning, not a
broken build.  Finding a second, independent, already-implemented
use for the same three-way reduction is stronger evidence that it matters
than either application on its own.

\subsection{Generating non-trivial random \scdfas}
\label{sec.rand.sdfa}

The set of all \scdfas, like the set of all RTEs, is infinite, so a test run examines a sample of it.
A generator determines which automata can occur and how likely each is, and Oracles~R and~S can find only the
defects which the sampled automata exercise.  The naive way to
generate a random \scdfa is to build a random RTE abstract syntax tree (each
internal node a uniformly chosen operator among concatenation, union,
intersection, and Kleene star) and to construct the \scdfa from it.  The
syntax is uniform but the \emph{languages} are not: in our experiments, after
minimization most \scdfas had at most two states.  Koechlin, Nicaud, and
Rotondo~\cite{koechlin_et_al:LIPIcs.MFCS.2019.51} explain why: with
absorbing patterns such as $r\cup\SigmaStar=\SigmaStar$ (and likewise
$r\cap\emptyset=\emptyset$), a uniformly random expression simplifies to an
equivalent expression of constant expected size, so uniformity of syntax is not
uniformity of semantics.  Koechlin and
Rotondo~\cite{koechlin_et_al:LIPIcs.STACS.2021.48} suggest a biased selection
of structure, called \emph{BST-like},
which avoids the problem caused by these annihilators.  Our generators
are instead controlled by numerical parameters that we choose by hand,
and we have not analyzed how uniform their selection of \scdfas is, or
whether it is surjective; adapting the BST-like approach might make that
analysis tractable.

\begin{algorithm}
  \caption{Construct path-seeded \sdfa, randomly compute states and transitions}
  \label{algo.rand.dfa}
  \KwIn{$n$: number of states; $m$: number of transitions requested}
  \KwOut{the transitions $T$ of a deterministic \sfa on $q_0,\ldots,q_{n-1}$; accepting: $q_{n-1}$}
  \Begin{
    $T \gets [(q_{i-1}, \code{random-type-designator}(), q_i) \mid i = 1 \ldots n-1]$ \css{simple path}
    \For{$i \gets 1 \ldots m-n$}{
      $(q,p) \gets (\mathit{rand}(n-1), \mathit{rand}(n-1))$ \css{extra edge}
      $\typevar \gets \code{random-type-designator}() \cap \compl{\smashoperator{\bigcup_{\typevart \in \exiting_A(q)}} \typevart}$ \css{local determinism}
      \lIf{$\typevar$ is not provably vacuous}{$T \gets \cons{(q, \typevar, p)}{T}$}
    }
    \Return $T$ \;
  }
\end{algorithm}

To avoid that collapse we generate the automaton \emph{directly}, as a random
graph, instead of making random RTE trees yield interesting languages.
That generator is \code{path-seeded},
given by Algorithm~\pref{algo.rand.dfa}, and it is the one behind the
Clojure round-trip test of Oracle~R (Section~\ref{sec.oracle.roundtrip}).
The creation of this automaton does not involve an RTE.

We compare it in Section~\ref{sec.rand.comparison} with six RTE-first generators of the
companion talks~\cite{newton.conj.2025,newton.scalaio.2025}, each of which builds the \scdfa from an RTE by the construction of Section~\ref{sec.brzozowski.construction}.

The parameters are \textbf{num-states} ($n$), \textbf{num-transitions}
($m$, attempted; a transition proven unsatisfiable is dropped),
\textbf{type-size} $s$ (a generated label has between $2^s$ and $2^{s+1}-1$ type names), and
\textbf{probability-indeterminate} $p$.  On each call, \code{random-type-designator}
returns, with probability $p$, a designator of a predicate type whose subtype questions
are indeterminate by construction, and otherwise a designator of a type it can prove
inhabited.  Two deliberate structural restrictions follow from
Algorithm~\pref{algo.rand.dfa}: the initial simple path forces a connected structure
in which every state other than $q_{n-1}$ has out-degree $\ge 1$, and
the only accepting state is $q_{n-1}$, the far end of that path, which
has out-degree $0$.  Both limit the inputs that Oracle~R~(Section~\ref{sec.oracle.roundtrip})~sees.  It is not complete; \code{minimize} completes it.  Extra edges never touch $q_{n-1}$, and $m-1$ transitions are attempted.  The out-degree-$0$ state $q_{n-1}$ is the kind of state that the \code{complete} defect of Table~\ref{tab.complete.bug} failed to repair.

Combining several \code{path-seeded} outputs with the Boolean operators of
Section~\ref{sec.symbolic.finite.automata} would not escape these restrictions: two
independently generated paths have no reason to survive an intersection, so it risks the
absorbing-operator collapse of Koechlin, Nicaud, and
Rotondo~\cite{koechlin_et_al:LIPIcs.MFCS.2019.51}, one level up, over automata
instead of syntax trees, and chaining segments by concatenation only lengthens the
single path.  A more promising direction, which we have not implemented, is to vary
the base topology instead.  Besides the I-shaped spine of \code{path-seeded}, the
initial graph could be O-shaped (a loop), Y-shaped (a branching), or X-shaped (two
paths crossing), or a combination of these chosen so that an accepting path likely
survives.  That avoids the empty-intersection danger of combining independently
generated automata.  Section~\ref{sec.rand.comparison} instead compares \code{path-seeded} with six existing generators.

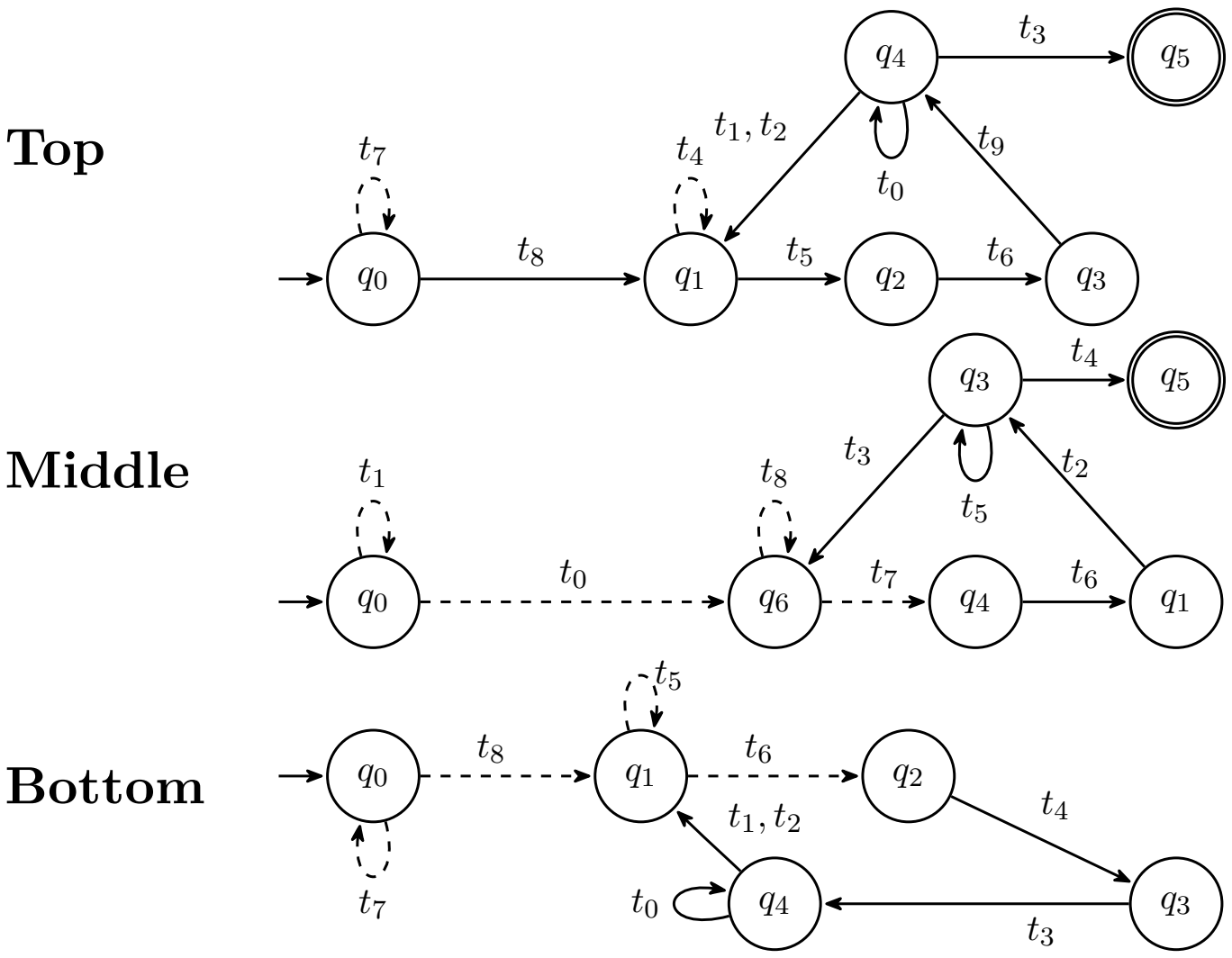
\begin{figure}[t]
  \centering
  \begin{tabular}{@{}ll@{}}
  \textbf{Top} & \scalebox{0.7}{\begin{tikzpicture}[>=latex,line join=bevel,automaton, auto, thick, baseline=(current bounding box.center)]
\node (q5) at (258.6bp,80.4bp) [draw,rectangle,state,rounded rectangle,accepting] {$q_{5}$};
  \node (q0) at (19.8bp,14.4bp) [draw,rectangle,state,rounded rectangle,initial] {$q_{0}$};
  \node (q1) at (114.2bp,14.4bp) [draw,rectangle,state,rounded rectangle] {$q_{1}$};
  \node (q2) at (173.9bp,14.4bp) [draw,rectangle,state,rounded rectangle] {$q_{2}$};
  \node (q3) at (233.6bp,14.4bp) [draw,rectangle,state,rounded rectangle] {$q_{3}$};
  \node (q4) at (173.9bp,80.4bp) [draw,rectangle,state,rounded rectangle] {$q_{4}$};
  \path [->,dashed] (q0) edge[loop above] node {$t_{7}$} (q0);
  \draw [->] (q0) ..controls (59.6bp,14.4bp) and (74.2bp,14.4bp)  .. node {$t_{8}$} (q1);
  \path [->,dashed] (q1) edge[loop above] node {$t_{4}$} (q1);
  \draw [->] (q1) ..controls (142.8bp,14.4bp) and (152.8bp,14.4bp)  .. node {$t_{5}$} (q2);
  \draw [->] (q3) -- node[above] {$t_{9}$} (q4);
  \draw [->] (q4) ..controls (202.1bp,80.4bp) and (230.0bp,80.4bp)  .. node {$t_{3}$} (q5);
  \draw [->] (q4) ..controls (152.4bp,56.6bp) and (144.6bp,48.1bp)  .. node[swap] {$t_{1},t_{2}$} (q1);
  \path [->] (q4) edge[loop below] node {$t_{0}$} (q4);
  \draw [->] (q2) ..controls (202.5bp,14.4bp) and (212.5bp,14.4bp)  .. node {$t_{6}$} (q3);
\end{tikzpicture}}\\[1mm]
  \textbf{Middle} & \scalebox{0.7}{\begin{tikzpicture}[>=latex,line join=bevel,automaton, auto, thick, baseline=(current bounding box.center)]
\node (q5) at (258.6bp,80.4bp) [draw,rectangle,state,rounded rectangle,accepting] {$q_{5}$};
  \node (q0) at (19.8bp,14.4bp) [draw,rectangle,state,rounded rectangle,initial] {$q_{0}$};
  \node (q6) at (139.2bp,14.4bp) [draw,rectangle,state,rounded rectangle] {$q_{6}$};
  \node (q4) at (198.9bp,14.4bp) [draw,rectangle,state,rounded rectangle] {$q_{4}$};
  \node (q1) at (258.6bp,14.4bp) [draw,rectangle,state,rounded rectangle] {$q_{1}$};
  \node (q3) at (198.9bp,80.4bp) [draw,rectangle,state,rounded rectangle] {$q_{3}$};
  \path [->,dashed] (q0) edge[loop above] node {$t_{1}$} (q0);
  \draw [->,dashed] (q0) ..controls (59.6bp,14.4bp) and (99.4bp,14.4bp)  .. node {$t_{0}$} (q6);
  \path [->,dashed] (q6) edge[loop above] node {$t_{8}$} (q6);
  \draw [->,dashed] (q6) ..controls (167.8bp,14.4bp) and (177.8bp,14.4bp)  .. node {$t_{7}$} (q4);
  \draw [->] (q1) -- node[above] {$t_{2}$} (q3);
  \draw [->] (q3) ..controls (227.5bp,80.4bp) and (237.5bp,80.4bp)  .. node {$t_{4}$} (q5);
  \draw [->] (q3) ..controls (177.4bp,56.6bp) and (169.6bp,48.1bp)  .. node[swap] {$t_{3}$} (q6);
  \path [->] (q3) edge[loop below] node {$t_{5}$} (q3);
  \draw [->] (q4) ..controls (227.5bp,14.4bp) and (237.5bp,14.4bp)  .. node {$t_{6}$} (q1);
\end{tikzpicture}}\\[1mm]
  \textbf{Bottom} & \scalebox{0.7}{\begin{tikzpicture}[>=latex,line join=bevel,automaton, auto, thick, baseline=(current bounding box.center)]
\node (q4) at (139.2bp,28.4bp) [draw,rectangle,state,rounded rectangle] {$q_{4}$};
  \node (q1) at (99.4bp,66.4bp) [draw,rectangle,state,rounded rectangle] {$q_{1}$};
  \node (q2) at (179.0bp,66.4bp) [draw,rectangle,state,rounded rectangle] {$q_{2}$};
  \node (q3) at (258.6bp,28.4bp) [draw,rectangle,state,rounded rectangle] {$q_{3}$};
  \node (q0) at (19.8bp,66.4bp) [draw,rectangle,state,rounded rectangle,initial] {$q_{0}$};
  \path [->] (q4) edge[loop left] node {$t_{0}$} (q4);
  \draw [->] (q4) ..controls (124.67bp,42.26bp) and (119.3bp,47.0bp)  .. node[swap] {$t_{1},t_{2}$} (q1);
  \path [->,dashed] (q1) edge[loop above] node[right] {$t_{5}$} (q1);
  \draw [->,dashed] (q1) ..controls (127.98bp,66.4bp) and (138.03bp,66.4bp)  .. node {$t_{6}$} (q2);
  \draw [->] (q3) ..controls (230.0bp,28.4bp) and (220.0bp,28.4bp)  .. node {$t_{3}$} (q4);
  \draw [->] (q2) ..controls (207.65bp,52.72bp) and (218.0bp,47.8bp)  .. node {$t_{4}$} (q3);
  \draw [->,dashed] (q0) ..controls (48.38bp,66.4bp) and (58.43bp,66.4bp)  .. node {$t_{8}$} (q1);
  \path [->,dashed] (q0) edge[loop below] node {$t_{7}$} (q0);
\end{tikzpicture}}
  \end{tabular}
  \caption{(Top) \scdfa generated by \code{path-seeded},
    (Middle) generated from the extracted RTE,
    (Bottom) difference XOR of Top and Middle.  Labels $t_1, t_2, \ldots$ among
    different \scdfas are unrelated.}
  \label{fig.scdfa.rand}
\end{figure}

\begin{table}[t]
  \centering
  \begin{tabular}{@{}lrrrr@{}}
    \hline
    & mean & median & min & max\\
    \hline
        states requested & 25.8 & 26 & 2 & 49 \\
    transitions generated & 42.4 & 41 & 1 & 115 \\
    transitions after minimization & 41.4 & 39 & 1 & 110 \\
    indeterminate transitions after minimization & 15.4 & 12 & 0 & 66 \\
    shortest accepted word (transitions) & 7.6 & 6 & 1 & 43 \\
    probability of an indeterminate label & 0.33 & 0.33 & 0.02 & 0.64
    \\
    \hline
  \end{tabular}
  \caption{Structure of \lmcsDivN\ \scdfas generated by \code{path-seeded}.}
  \label{tab.statistics}
\end{table}

\subsection{Results of random generation}
\label{sec.rand.results}

This section shows that the automata of Section~\ref{sec.rand.sdfa} are non-trivial, neither
empty nor tiny, and that they exercise the three-valued case, in which the library can decide
neither habitation nor the relation between two languages; the statistics below support both claims.
How often the three-valued case arises follows from the parameters of the generator, and is not a measure of real
code.  We make no claim of uniform sampling.

The variables of this section, with the parameters~of~Section~\ref{sec.rand.sdfa}:
\begin{center}\small
\begin{tabular}{@{}c@{\hspace{1em}}p{0.84\linewidth}@{}}
$n$ & states requested: \lmcsminsize--\lmcsmaxsize, mean $\mu_n=\lmcssizemu$, standard deviation $\sigma_n=\lmcssizesigma$\\
$m$ & transitions requested: \lmcsmintransitions--\lmcsmaxtransitions, mean $\mu_m=\lmcstransitionsmu$\\
$s$ & label size, $0\le s\le 2$: a label has between $2^s$ and $2^{s+1}-1$ type names\\
$p$ & probability that a label is indeterminate by construction: $(u+v)/3$, where $u$ and $v$ are drawn independently and uniformly from $[0,1)$;
      \lmcsDivPMin--\lmcsDivPMax, mean $\mu_p=\lmcsDivPMean$\\
$(A,B)$ & the \scdfas of a pair, both built with the same $n$, $m$, $s$, $p$, drawn once per pair
\end{tabular}
\end{center}
We generated \lmcsnumsamples\ \emph{pairs} $(A,B)$ of \scdfas.  The parameters $n$ and $m$ are the
\emph{requested} values: the
generated automata have fewer transitions, because \code{path-seeded}
drops transitions it proves unsatisfiable and minimization merges parallel
ones.  A further \lmcsnumtimeouts\ pairs are not in these numbers because their
intersection did not finish within the time limit, so that
large intersections are under-represented among the pairs; Section~\ref{sec.timeouts} describes the limit and
reports how the time-out rate depends on it.
Figure~\ref{fig.scdfa.rand} shows one sample, its extracted-RTE
rebuild, and their (empty) difference automaton: language equivalence
is verified despite indeterminate transitions in both operands.

\emph{Non-trivial.}  Table~\ref{tab.statistics} describes the structure of the generated automata themselves
(a separate sample of \lmcsDivN, drawn like those of the pairs).
These automata are not trivial (empty, or finite and tiny), as the following numbers show.
Minimization merged states in \lmcsDivMergedStates\ of them: the initial simple path already
makes the automaton minimal in states, and the only reduction is the merging of parallel
transitions (\lmcsDivMergedTransitions\ samples).
\lmcsassert{\lmcsDivMergedStates == 0}{minimization merged states of path-seeded samples}
Of the \lmcsDivN\ samples, \lmcsDivHabited\ have a
provably inhabited language and \lmcsDivHabitedIndeterminate\ an indeterminate one, because the only
accepting computations pass through an indeterminate label; \lmcsDivWithIndeterminate\ contain at least one
indeterminate transition, and \lmcsDivInfinite\ have a cycle on a path from $q_0$ to an accepting state, which makes the language infinite when the labels on that path are inhabited.  The shortest path from the initial state to an accepting state has a
median of \lmcsDivShortestMedian\ transitions.  The share of inhabited languages falls as $p$ grows:
\lmcsDivBandLowPercent\% of the \lmcsDivBandLowN\ samples with $p<0.2$, \lmcsDivBandMidPercent\% of the
\lmcsDivBandMidN\ with $0.2\le p<0.4$ and \lmcsDivBandHighPercent\% of the \lmcsDivBandHighN\ with $p\ge 0.4$.
\lmcsassert{\lmcsDivBandLowPercent > \lmcsDivBandMidPercent && \lmcsDivBandMidPercent > \lmcsDivBandHighPercent && \lmcsDivBandLowPercent < 70}{inhabited share by probability of indeterminate labels}
\lmcsassert{\lmcsDivHabitedIndeterminate / \lmcsDivN > 0.5 && \lmcsDivHabitedIndeterminate / \lmcsDivN < 0.9}{share of path-seeded samples with indeterminate habitation}
\lmcsassert{\lmcsDivInfinite / \lmcsDivN > 0.7}{share of path-seeded samples with an infinite language}
Section~\ref{sec.rand.comparison} compares them with the structure-first generators.  No two extracted RTEs are equal
(\lmcsDivDistinctRte\ distinct among \lmcsDivExtractedRte), which with random labels says only that they differ syntactically.

\pgfmathsetmacro\lmcspercentnotsubset{100-\lmcspercentsubset-\lmcspercentdontknowsubset}
\pgfmathsetmacro\lmcspercentoverlap{100-\lmcspercentdisjoint-\lmcspercentdontknowdisjoint}
\emph{Three-valued case.}  On the pairs $(A,B)$, the test of $\lang{A}\subseteq\lang{B}$ returned \true, \false, and
\code{dont-know} for
\pgfmathprintnumber[fixed,precision=1]{\lmcspercentsubset}\%,
\pgfmathprintnumber[fixed,precision=1]{\lmcspercentnotsubset}\%, and
\pgfmathprintnumber[fixed,precision=1]{\lmcspercentdontknowsubset}\% of the pairs, respectively;
the test of $\lang{A}\cap\lang{B}=\emptyset$ returned them for
\pgfmathprintnumber[fixed,precision=1]{\lmcspercentdisjoint}\%,
\pgfmathprintnumber[fixed,precision=1]{\lmcspercentoverlap}\%, and
\pgfmathprintnumber[fixed,precision=1]{\lmcspercentdontknowdisjoint}\%.
\lmcsassert{\lmcspercentdontknowsubset > 50 && \lmcspercentdontknowdisjoint > 25 && \lmcspercentdontknowdisjoint < 40}{share of pairs with an undecided relation}
So \code{dont-know} is frequent in these samples: for most pairs for subsetness, for about a third for disjointness, and for most
of the generated \scdfas\ (\lmcsDivHabitedIndeterminate\ of \lmcsDivN) for habitation.  That is what the generator is
designed to produce, and it exercises the \textsc{indeterminate} verdict of \vacthm.

Figure~\ref{fig.strange.overlap} is one instructive pair: $\lang{A\cap B}$
has indeterminate habitation (its only accepting computation uses the
indeterminate label $t_3$), yet $\lang{A}\subseteq\lang{B}$ is
\emph{provable} because the only transition of $A\cap\compl{B}$ into an accepting state, $t_4=t_1\cap\compl{t_2}$,
designates the empty type, so no accepting state is reachable.  The
raw data and the code which makes it are in the directory
\code{resources/lmcs-2027} of the \code{clojure-rte} repository~\cite{clojure-rte.lmcs}.

\subsection{Comparing \code{path-seeded} with structure-first generation}
\label{sec.rand.comparison}

This section shows three things about \code{path-seeded}, and the statistics below support each.  Only
\code{path-seeded} and \code{root-averse} produce mostly automata with at least $10$ states.  Only \code{path-seeded}
produces automata whose habitation is indeterminate, so it alone exercises the three-valued case.  And with no
generator, including \code{path-seeded}, did the round trip of Oracle~R find a discrepancy.  The section does not show that \code{path-seeded} samples more kinds of automata.

Algorithm~\pref{algo.rand.dfa} seeds every \scdfa with an initial simple path,
which excludes a large class of possible \scdfas.  Table~\ref{tab.generator.comparison} compares \code{path-seeded}
with the six RTE-first generators of the companion
talks~\cite{newton.conj.2025,newton.scalaio.2025}: \code{flajolet}, a Flajolet-style random
binary-search-tree skeleton~\cite{Flajolet:2009:AC}; \code{root-averse}, the \code{flajolet} skeleton
with the annihilating \code{And} operator made rare near the root and common near the
leaves, so that an accidental disjointness collapses only a small subtree;
\code{comb}, a deliberately adversarial worst case; and \code{tree-split},
which splits a leaf count recursively, as in the analysis of Quicksort~\cite{Knuth:1998:ACP:3},
in three variants (linear, Gaussian, and inverse-Gaussian).  Every row is aggregated from the minimized state counts
recorded by Oracle~R (Table~\ref{tab.oracle.a.by.generator}), so both tables
describe the same runs.

\begin{table}[t]
  \centering
  \caption{Minimized \scdfa state count by generator: sample size $n$, mean $\mu$,
    standard deviation $\sigma$, median, and the percentage of samples with~at~least~$10$~states.}
  \label{tab.generator.comparison}
  \begin{tabular}{lr|rrr|r}
    \hline
    & & \multicolumn{3}{|c|}{minimized state count} & \\
    \cline{3-5}
    generator & $n$ & $\mu$ & $\sigma$ & med. & $\ge 10$ states \\
    \hline
        \code{path-seeded} & 610 & 24.6 & 13.8 & 25 & 82.0\% \\
    \code{tree-split-linear} & 507 & 4.5 & 7.0 & 3 & 7.5\% \\
    \code{tree-split-gauss} & 509 & 5.2 & 10.7 & 3 & 9.8\% \\
    \code{tree-split-inv-gauss} & 503 & 4.1 & 3.9 & 3 & 8.3\% \\
    \code{flajolet} & 509 & 7.2 & 19.8 & 3 & 17.1\% \\
    \code{root-averse} & 663 & 85.0 & 257.4 & 26 & 75.7\% \\
    \code{comb} & 503 & 4.7 & 8.8 & 3 & 5.8\%
    \\
    \hline
  \end{tabular}
\end{table}

\emph{Size.}  Only \code{path-seeded} ($\lmcsPathSeededSizePercentGE\%$) and \code{root-averse} ($\lmcsRootAverseSizePercentGE\%$)
have most samples with at least $10$ states; each of the other five generators has less than $20\%$.
\lmcsassert{\lmcsPathSeededSizePercentGE > 60 && \lmcsRootAverseSizePercentGE > 60 && \lmcsTreeSplitLinearSizePercentGE < 20 && \lmcsTreeSplitGaussSizePercentGE < 20 && \lmcsTreeSplitInvGaussSizePercentGE < 20 && \lmcsFlajoletSizePercentGE < 20 && \lmcsCombSizePercentGE < 20}{path-seeded and root-averse against the other generators}
For \code{path-seeded} the percentage largely reflects the requested size range, uniform from
$2$ to $49$ states, $83\%$ of which are at least $10$, and minimization merges no state
(Table~\ref{tab.statistics}); the row shows that nothing is lost, not that the generator is better.
For \code{root-averse} the median ($\lmcsRootAverseSizeMedian$) is more representative than the mean
($\lmcsRootAverseSizeMean$), which a few very large automata dominate, and it is several times the
median of \code{flajolet} ($\lmcsFlajoletSizeMedian$), whose skeleton is the same: the depth grading of the
\code{And} probability is the only difference between them.
\lmcsassert{\lmcsRootAverseSizeMedian > 4 * \lmcsFlajoletSizeMedian}{root-averse against Flajolet}
Its sizes are biased downward, because the \lmcsRootAverseSizeNotMeasured\ samples which failed before their
size was known are the largest; it exists only in Clojure.

The table measures only size.  Whether the single-path topology of \code{path-seeded} under-samples some
class of interesting \scdfas\ is open here (Section~\ref{sec.rand.sdfa}).

Table~\ref{tab.oracle.a.by.generator} runs the round trip of Oracle~R
(Section~\ref{sec.oracle.roundtrip}) on samples from every generator, in the Clojure
library, until \lmcsPathSeededPass\ samples of each generator had completed.

\begin{table}[t]
  \centering
  \caption{Oracle~R by generator (Clojure): $n$ samples drawn; t/o: timeout or error;
    the habitation verdict of the minimized \scdfa, computed before the round trip, so a
    sample that timed out or failed before it has no verdict and the three verdict columns
    need not add up to $n$.}
  \label{tab.oracle.a.by.generator}
  \begin{tabular}{lrr|rrr}
    \hline
    & & & \multicolumn{3}{c}{habitation} \\
    \cline{4-6}
    generator & $n$ & t/o & $\mathit{true}$ & $\mathit{false}$ & $\mathit{?}$ \\
    \hline
        \code{path-seeded} & 611 & 111 & 282 & 0 & 328 \\
    \code{tree-split-linear} & 507 & 7 & 363 & 144 & 0 \\
    \code{tree-split-gauss} & 509 & 9 & 352 & 157 & 0 \\
    \code{tree-split-inv-gauss} & 503 & 3 & 378 & 125 & 0 \\
    \code{flajolet} & 509 & 9 & 344 & 165 & 0 \\
    \code{root-averse} & 690 & 190 & 648 & 15 & 0 \\
    \code{comb} & 504 & 4 & 391 & 112 & 0
    \\
    \hline
  \end{tabular}
\end{table}

\emph{No discrepancy.}  Over the \lmcsOracleAttempts\ samples drawn, \lmcsOracleCompleted\ completed, and the round trip never
disagreed and never ended indeterminate: for every completed sample the vacuity check proved the difference empty.
\lmcsassert{\lmcsPathSeededDisagreement + \lmcsTreeSplitLinearDisagreement + \lmcsTreeSplitGaussDisagreement + \lmcsTreeSplitInvGaussDisagreement + \lmcsFlajoletDisagreement + \lmcsRootAverseDisagreement + \lmcsCombDisagreement + \lmcsPathSeededIndeterminate + \lmcsTreeSplitLinearIndeterminate + \lmcsTreeSplitGaussIndeterminate + \lmcsTreeSplitInvGaussIndeterminate + \lmcsFlajoletIndeterminate + \lmcsRootAverseIndeterminate + \lmcsCombIndeterminate == 0}{Oracle R disagreed or was indeterminate}

\emph{Three-valued case.}  Only \code{path-seeded} has automata whose habitation is itself indeterminate
(\lmcsPathSeededHabDontKnow\ of its samples), because the RTE-first generators draw
their leaf designators from a small fixed pool of designators which the prover can show inhabited, and so exclude the opaque predicates.
The round trip holds on these samples too.
\lmcsassert{\lmcsPathSeededHabDontKnow > 0 && \lmcsTreeSplitLinearHabDontKnow + \lmcsTreeSplitGaussHabDontKnow + \lmcsTreeSplitInvGaussHabDontKnow + \lmcsFlajoletHabDontKnow + \lmcsRootAverseHabDontKnow + \lmcsCombHabDontKnow == 0}{indeterminate habitation outside path-seeded}
The habitation columns show a second difference.  Every RTE-first generator except \code{root-averse}
has an empty language (\emph{false}) in more than a fifth of its samples, for example \lmcsFlajoletHabFalse\ of
\lmcsFlajoletAttempts\ for \code{flajolet}; \code{root-averse} has \lmcsRootAverseHabFalse\ of
\lmcsRootAverseAttempts, and \code{path-seeded} none.  That pattern is consistent with the collapse caused by the
annihilating \code{And}, which \code{root-averse} is built to avoid.
\lmcsassert{\lmcsTreeSplitLinearHabFalse / \lmcsTreeSplitLinearAttempts > 0.2 && \lmcsTreeSplitGaussHabFalse / \lmcsTreeSplitGaussAttempts > 0.2 && \lmcsTreeSplitInvGaussHabFalse / \lmcsTreeSplitInvGaussAttempts > 0.2 && \lmcsFlajoletHabFalse / \lmcsFlajoletAttempts > 0.2 && \lmcsCombHabFalse / \lmcsCombAttempts > 0.2 && \lmcsRootAverseHabFalse / \lmcsRootAverseAttempts < 0.05 && \lmcsPathSeededHabFalse == 0}{empty languages by generator}

The samples which did not complete (column t/o) are time-outs and errors, which are statements about the tool
and not verdicts (Section~\ref{sec.timeouts} below).  Those of \code{path-seeded} are almost all in the product
construction of the difference, and those of \code{root-averse} most often in the extraction of an RTE from a
large automaton.  The labels of \code{path-seeded} have size $2$ in this table, and each is indeterminate by
construction with probability $p=0.15$.

\subsection{Time-outs, and reproducing these results}
\label{sec.timeouts}

Random inputs expose the cost of these algorithms: subtype questions can take exponential
time, the products behind Oracles~R and~S are at least quadratic in the number of states,
and an RTE extracted from an automaton can be much larger than the automaton.  Most
samples finish in milliseconds, but a few take minutes, never finish, or exhaust memory.
Anyone who reproduces or tries to falsify these results must therefore decide when to stop
a computation, and the decision changes the numbers.

Ours is this.  Each stage of a sample (generation, minimization, the habitation check,
extraction of an RTE, conversion of the RTE back to an automaton, and the product) runs
under a time limit which grows with the size of the generated RTE, from a base of $60$
seconds to a cap of $300$ seconds in Table~\ref{tab.oracle.a.by.generator}, and which is a
fixed $60$ seconds for \code{path-seeded}, which has no RTE; in the pairs of
Section~\ref{sec.rand.results} each step has $120$ seconds.  Each process has a
$1$~GB heap limit.  A sample which exceeds a limit is recorded, with the stage, as an outcome
of its own: never an indeterminate verdict and never a pass.  An indeterminate verdict is a
statement about the types and automata, whereas a time-out or an error is a statement about the tool.

\pgfmathsetmacro\lmcsattemptedpairs{\lmcsnumsamples+\lmcsnumtimeouts}
\pgfmathsetmacro\lmcstimeoutpairpercent{\lmcsnumtimeouts/\lmcsattemptedpairs*100}
\pgfmathsetmacro\lmcspathseededtopercent{\lmcsPathSeededTimeoutOrError/\lmcsPathSeededAttempts*100}
\pgfmathsetmacro\lmcsrootaversetopercent{\lmcsRootAverseTimeoutOrError/\lmcsRootAverseAttempts*100}
How often a sample times out depends on the generator and on the limit.  At $120$ seconds,
\lmcsnumtimeouts\ of the \pgfmathprintnumber[fixed,precision=0]{\lmcsattemptedpairs} attempted pairs
(\pgfmathprintnumber[fixed,precision=0]{\lmcstimeoutpairpercent}\%) of Section~\ref{sec.rand.results} timed out, all
in the intersection; in a control run of $100$ pairs, raising the limit to $240$ and to $480$ seconds
lowered the rate from $10.7\%$ to $3.8\%$ and to $2.9\%$.  In Table~\ref{tab.oracle.a.by.generator},
\pgfmathprintnumber[fixed,precision=0]{\lmcspathseededtopercent}\% of the \code{path-seeded} attempts
and \pgfmathprintnumber[fixed,precision=0]{\lmcsrootaversetopercent}\% of the \code{root-averse}
attempts timed out or failed.

All other statistics in this section are taken over the samples which
completed, and so under-represent large automata;
Table~\ref{tab.oracle.a.by.generator} reports how many timed out or failed (column
t/o).  A reimplementation needs a deadline which long-running loops can check, a bound
on memory, and a way to discard abandoned work, for example by running each sample in
a separate process.  The mechanism we use is described in the repository~\cite{clojure-rte.lmcs}.

\section{Conclusion and Perspectives}
\label{sec.conclusion}

Semi-Boolean predicates are not exotic.  Of the $71$ unary predicates of \code{clojure.core}
(Clojure version 1.12) whose names end in~\code{?}, $32$ remain opaque to the library, and each can leave
the satisfiability of a label undecided.  We have shown that this does not break the theory of
symbolic automata.  The correspondence with classical automata, completion, determinization,
complementation, and the XOR criterion for equivalence hold without a decidability assumption.
What is lost is the ability always to compute the label classes and the minimal automaton, and a
two-valued answer to habitation and equivalence.

The central theme of this paper has been the interaction between two
layers of reasoning.  At the type level, subtype and inhabitation
questions may yield the answer \code{dont-know}.  At the automata
level, those same type designators serve as transition labels.  The
main result of the paper is that the resulting three-valued vacuity
question nevertheless admits a precise automata-theoretic treatment:
\vacthmref reduces it to a shortest-path
problem that also returns an accepting computation.  The applications to
differential testing and dead-code detection show two settings where this reduction is useful.

Contrary to what one might expect at first glance, semi-Boolean
predicates do not make the habitation question hopeless: our method
decides it in many cases, and answers \code{dont-know} only when there
are accepting computations, but each uses an indeterminate transition.  A limit
remains in the testing: the testing oracles can only find defects that the generated
inputs reach, so a pass is evidence of self-consistency, not of
correctness.

A variant could also take its base labels from the host's static union and intersection types, as
in Scala~3 or Python's \code{typing} module, adding complement and \code{dont-know} in the library.

A third, cross-implementation oracle would extend the testing
methodology of Section~\ref{sec.library.testing}.  The cause of the \code{complete} defect of
Table~\pref{tab.complete.bug}, which Oracle~S had detected, was located by reading the three
implementations of one operation side by side; the same idea can be
made systematic.  Such an oracle would parse one surface RTE in each
host language and compare the implementations on a shared corpus of
sequences (membership verdicts), on the state counts of the minimized
automata, and on the equivalence (Proposition~\prefc{prop.xor}) of the
RTEs extracted from them.  A disagreement shows that at least one
implementation is defective and, if the defects are independent,
points to the odd one out.  Until the three test suites are audited, Oracle~R is in effect three
different tests (Section~\ref{sec.oracle.roundtrip}).

\section{Acknowledgments}

Thanks to Ghiles Ziat and Antoine Genitrini
for helpful discussions and advice, while developing this paper, on
random generation of tree structures.  Thanks to Loris D'Antoni
for a careful reading of an earlier version, which found errors in an
example and in a definition, and an unsound case in the implementation of the subtype procedure.

This paper was prepared with extensive assistance from Claude
(Anthropic).  At the author's request, Claude drafted some passages and
examples; checked proofs through many intermediate versions; wrote and
ran scripts that generate data, and analyzed the results; searched the
revision history of the paper and of the code; compared the three
implementations for semantic differences; suggested corrections; and
helped with formatting and the bibliography.  The author reviewed,
edited, and approved all text, and takes full responsibility for the
content of this paper.

The author also used ChatGPT, Microsoft Copilot, Mistral, and Math-GPT
for proofreading, for checking the consistency of notation, and for
simulated reviewer feedback.  The author chose the wording of this
paper deliberately with readers whose primary language is not English in
mind, and used these tools to find passages that such readers might
find difficult: idioms, dense sentences, passive constructions, and
terminology from type theory or automata theory that needed
translation.  The contributions of these four tools were editorial, not
technical.

This research received no specific grant from any funding agency in
the public, commercial, or not-for-profit sectors.  The author declares
no competing interests.

\begin{table}[!t]
\section*{Table of Notation}
\label{sec.notation}
{\footnotesize
\setlength{\tabcolsep}{3pt}
\renewcommand{\arraystretch}{1.0}
\noindent Each symbol is introduced in the definition (D), proposition (P), figure (F), or section (\S) cited.\\[2pt]
\noindent
\begin{minipage}[t]{0.47\textwidth}
\begin{tabularx}{\linewidth}[t]{@{}>{$}l<{$}Xr@{}}
\multicolumn{3}{@{}l}{\textbf{Types and designators}}\\
\Sigma & universal set of values & D~\ref{def.complemented.type.space}\\
\types & set of type designators & D~\ref{def.complemented.type.space}\\
\typevar,\typevart & type designators & D~\ref{def.complemented.type.space}\\
\sem{\typevar} & the type designated by $\typevar$ & D~\ref{def.complemented.type.space}\\
\tyuniv,\tyempty & designators of $\Sigma$ and $\emptyset$ & D~\ref{def.complemented.type.space}\\
\compl{\typevar} & complement designator & D~\ref{def.complemented.type.space}\\
\typevar\cap\typevart,\ \typevar\cup\typevart & intersection, union & D~\ref{def.complemented.type.space}\\
\DD & default decomposition & D~\ref{def.default.decomposition}\\
\powerset{S} & power set of $S$ & D~\ref{def.default.decomposition}\\
\abs{S} & number of elements of $S$ & D~\ref{def.label.classes}\\
\Sat{f} & designator $(\code{satisfies}\ f)$ & \S\ref{sec.sets}\\
\multicolumn{3}{@{}p{\linewidth}@{}}{$\true,\ \false,\ \code{dont-know}$: values of a predicate \hfill\S\ref{sec.semi.boolean.predicates}}\\[16pt]
\multicolumn{3}{@{}l}{\textbf{Rational type expressions}}\\
r\cdot s,\ r\reor s & concatenation, union & F~\ref{fig.def.rte}\\
r\reand s,\ \renot{r} & intersection, complement & F~\ref{fig.def.rte}\\
r^{*},\ \varepsilon,\ \emptyset & star, empty sequence, empty language & F~\ref{fig.def.rte}\\
\singleton{\typevar} & one-element sequences of type $\typevar$ & F~\ref{fig.def.rte}\\
\resem{r} & language of the expression $r$ & F~\ref{fig.def.rte}\\
\deriv{\typevar}{r} & derivative of $r$ by $\typevar$ & D~\ref{def.deriv}\\
\end{tabularx}
\end{minipage}\hfill
\begin{minipage}[t]{0.47\textwidth}
\begin{tabularx}{\linewidth}[t]{@{}>{$}l<{$}Xr@{}}
\multicolumn{3}{@{}l}{\textbf{Automata}}\\
\multicolumn{3}{@{}p{\linewidth}@{}}{$\jparen{\Sigma,\types,Q,q_0,F,T}$: alphabet, labels, states, initial state, final states, transitions \hfill D~\ref{def.sfa}}\\
q_0,\ldots,q_n & states, $q_0$ initial & D~\ref{def.sfa}\\
\transition{q}{\typevar}{p} & transition labeled $\typevar$ & D~\ref{def.sfa}\\
\exiting_A(q) & labels leaving $q$ & D~\ref{def.exiting}\\
\mbox{\sfa,\ \sdfa,\ \scdfa} & symbolic, deterministic, complete & D~\ref{def.sdfa}\\
\bot & sink state & P~\ref{def.sink}\\
(),\ (s_1,\ldots,s_n) & empty sequence, sequence & D~\ref{def.sequence}\\
\SigmaStar & sequences over $\Sigma$ & D~\ref{def.sequence}\\
\cons{h}{s} & sequence $s$ with $h$ prepended & \S\ref{sec.brzozowski.construction}\\
\mathcal{L} & language & D~\ref{def.satisfiable}\\
\Pi_S,\ [a]_S,\ \sim_S & label classes & D~\ref{def.label.classes}\\
\compl{A} & complement & P~\ref{prop.2.504}\\
\rightfa{A}{q} & right-automaton & D~\ref{def.right.automaton}\\
\qgoal & goal vertex & \S\ref{sec.habitation.reduction}\\
q\!\rightsquigarrow\!p & walk from $q$ to $p$ & \S\ref{sec.habitation.reduction}\\
W^{\ast} & least walk weight & \S\ref{sec.habitation.reduction}\\
\Astar,\ \Aover & under-, over-approximation & \S\ref{sec.habitation.consequences}\\
A\oplus B & difference & \S\ref{sec.diff.automaton}\\
\end{tabularx}
\end{minipage}
}
\end{table}

\bibliography{refs}

\end{document}